\documentclass[12pt,
aps,prd,
onecolumn,
superscriptaddress,nofootinbib,longbibliography]{revtex4-2}

\usepackage{cmap}
\usepackage[utf8]{inputenc}
\usepackage[T1]{fontenc}
\usepackage[english]{babel}
\usepackage{amsmath,amsfonts,amssymb,mathtools}
\usepackage{nccmath}
\usepackage[width=18cm,height=24cm]{geometry}
\usepackage[dvipsnames]{xcolor}
\usepackage{hyperref}
\usepackage{enumitem}
\hypersetup{
	colorlinks,%
	citecolor=RoyalPurple,%
	filecolor=blue,%
	linkcolor=ForestGreen,%
	urlcolor=WildStrawberry
}
\usepackage{indentfirst}

\makeatletter
\def\l@subsubsection#1#2{}
\makeatother

\numberwithin{equation}{section}

\newcommand{\nabb}{\bar{\nabla}}
\newcommand{\gb}{\bar{g}}
\newcommand{\hb}{\bar{h}}
\newcommand{\la}{\langle}
\newcommand{\ra}{\rangle}

\DeclareMathOperator{\Tr}{Tr}

\DeclareMathOperator{\Li}{Li}

\newcommand{\Delb}{{\bar{\Delta}}}
\newcommand{\bn}{{\boldsymbol{n}}}
\newcommand{\tdt}{\tau\partial_\tau}

\begin{document}
	
	\title{Heat kernel and effective action on perturbed sphere}

	\author{Nikita Kolganov}
	\email{nikita.kolganov@phystech.edu}
	\affiliation{Theory Department, Lebedev Physics Institute, Leninsky Prospect 53, Moscow 119991, Russia}
	\affiliation{Moscow Institute of Physics and Technology, 141700, Institutskiy pereulok, 9, Dolgoprudny, Russia}
	
	\begin{abstract}
		We compute the heat trace and the one-loop effective action of a
		scalar Laplace-type operator through quadratic order in perturbations
		of the round metric and a constant potential on $S^d$. We construct
		the eigenspace projectors for transverse vector and transverse-traceless
		tensor harmonics and use them to evaluate the mixed harmonic coupling
		invariants. In both odd and even dimensions, the heat trace takes a
		generally covariant form, with form factors that reduce to two basic
		spectral sums and their proper-time derivatives. On odd spheres, we
		evaluate the zeta-regularized effective action form factors explicitly
		in terms of spectral parameter polynomials, polylogarithms, and digamma functions. At
		conformal coupling, only the transverse-traceless metric perturbations
		contribute to the quadratic effective action in odd dimensions. The
		action is quadratic in the Weyl tensor for odd $d\geq 5$ and in the
		Cotton tensor for $d=3$. In the harmonic basis, it agrees mode by mode
		with the quadratic response predicted by conformal field theory.
	\end{abstract}
	
	\maketitle
	
	\nocite{klimyk1995representations,rubin1984eigenvalues,higuchi1987symmetric,Hamada:2003jc,junker1993explicit,avery2017hyperspherical,camporesi1990harmonic,hawking2001trace,law2021compendium,barvinsky1990covariant,Parmentier:2026aqh,Shi:2025amq,Law:2025yec,Allen:1994yb}
	
\section{Introduction}
	The heat kernel is an efficient tool for calculating one-loop effective	actions in quantum field theory on curved backgrounds. 
	For a free field, the functional integral is expressed in terms of a determinant of thecorresponding differential operator. 
	The heat trace provides a spectral representation of this determinant and a convenient way to separate its ultraviolet contributions from its finite part \cite{Vassilevich2003HeatKernel}. 
	Symmetric spaces arise as backgrounds	in problems of direct physical interest. 
	For example, the round sphere is the Euclidean continuation of de Sitter space, and one-loop determinants on the sphere enter the calculation of corrections to the	de Sitter horizon entropy \cite{law2021compendium}. The isometries of symmetric spaces organize the eigenfunctions into representations and often allow explicit calculations of heat kernels and propagators \cite{camporesi1990harmonic}.
	
	In this work we consider a deformation of this problem. We take a scalar Laplace-type operator $F=-\Delta+P$ on a manifold whose metric	is close to the round metric on $S^d$. The round sphere provides a reference spectrum and a basis for expanding the perturbations. 
	We calculate the heat trace and the one-loop effective action to quadratic order in the metric perturbation and in the deviation of the potential from its constant background value. The main goal is to express the	answer in a generally covariant form and to obtain explicit expressions	for the form factors that multiply the covariant structures.
	
	One application of this setup concerns the Hartle-Hawking state of a free scalar field coupled to gravity \cite{Hartle:1983ai}. 
	The	wave functional is defined by a Euclidean path integral with fields fixed on the boundary. To obtain the reduced density matrix for the	metric, we take the trace over the scalar field. This identifies the scalar boundary values in the bra and ket and integrates over their	common value. When the two Euclidean metric histories join smoothly	to form a nearly spherical configuration, the Gaussian scalar integral gives $(\det F)^{-1/2}=e^{-W}$ on that geometry \cite{Barvinsky:1993ne}. The remaining metric path integral is thus weighted by the classical gravitational action plus the scalar effective action $W$ calculated here.
	
	A second motivation comes from conformal field theory and the AdS/CFT correspondence. A deformation of the background metric acts as a source for the stress tensor. The first and second variations of the sphere free energy then probe the stress-tensor one- and two-point functions \cite{BobevBuenoVreys2017}. 
	In the holographic description the same metric deformation changes the boundary data of the bulk gravitational problem \cite{FischettiWiseman2017}. In our case, the	determinant of the conformally coupled scalar gives a direct calculation of the quadratic response, which can be compared with the result of conformal perturbation theory \cite{Parmentier:2026aqh}.
	
	Our approach extends the covariant perturbation theory of Barvinsky-Vilkovisky \cite{barvinsky1990covariant,CodelloZanusso2013} to a spherical reference background. The expansion is organized in $R-\bar R$, $P-\bar P$, and curvature tensors that vanish on the round sphere, namely the Weyl tensor for $d\ge4$ and the Cotton tensor for $d=3$. The background also changes the perturbative vertices. In flat space, the integral of three plane waves gives	the momentum-conserving delta function. On the sphere, the corresponding overlap of three harmonics gives a coupling coefficient. Products of these coefficients, summed over the degeneracy labels, give the coupling invariants that enter the heat trace. The scalar invariant follows from the known integral of three Gegenbauer polynomials	\cite{klimyk1995representations,junker1993explicit}. The metric	perturbation also requires the vector-scalar-scalar and	tensor-scalar-scalar coupling invariants.
	
	To calculate these coupling invariants on $S^d$, we develop a method based on the eigenspace projectors. We construct the projectors onto the transverse vector and transverse-traceless tensor eigenspaces of the Laplacian and use them to obtain explicit expressions for both mixed invariants. Using the coupling invariants, we compute the	perturbative heat trace and write the result in terms of covariant curvature structures. The form factors in the scalar and tensor	sectors reduce to two basic spectral sums, called the heat kernel form factors, and their proper-time derivatives.
		
	We then obtain the one-loop effective action by taking the zeta-regularized Mellin transform of the heat trace \cite{Hawking1977Zeta} and evaluate its form factors explicitly on odd spheres. At conformal coupling, only the transverse-traceless sector contributes to the quadratic action. Its covariant expression is quadratic in the Weyl tensor for odd $d\ge5$ and in the Cotton tensor for $d=3$. In the harmonic basis, the result agrees mode by mode with the general odd-dimensional response \cite{Parmentier:2026aqh}, including the normalization fixed by the stress-tensor two-point coefficient of one real conformal scalar \cite{Osborn:1993cr}.
	
	Our heat-trace results apply in both odd and even dimensions. We evaluate the effective-action form factors explicitly in odd dimensions. The reason for this is twofold. In even dimensions,	the proper-time integrals contain logarithmic ultraviolet terms, which give rise to dependence on the renormalization scale. The second complication concerns the spectral sums. Their weights are given by ratios of gamma functions. In odd dimensions, these ratios reduce to finite products that are polynomial in the spectral parameters. In even dimensions, $\alpha=(d-1)/2$, which enters the arguments of the gamma functions, is half-integer. This prevents the same reduction to polynomial form, so the ratios require a different treatment before the proper-time	integration. We leave the explicit evaluation of the even-dimensional effective-action form factors for future work.
	
\section{Main results} \label{sec:main}
	
	In this work, we consider the scalar Laplace-type operator
	\begin{equation}
		F=-\Delta+P(\bn),
		\qquad
		\Delta=g^{ij}\nabla_i\nabla_j,
	\end{equation}
	on a compact manifold diffeomorphic to $S^d$. We expand the metric
	and the potential about the round metric $\bar g_{ij}$ and a constant
	background potential $\bar P$,
	\begin{equation}
		g_{ij} = \bar{g}_{ij}+h_{ij},
		\qquad
		P = \bar{P} + \delta P.
	\end{equation}
	Then, we calculate the heat trace $\Tr K(\tau) = \Tr e^{-\tau F}$ and the one-loop effective action, up to quadratic order in $h_{ij}$ and $\delta P$, expressing the result in terms of curvature invariants.
	
	Throughout the this work, we use the unit-sphere background, $\varkappa = 1$. To recover the results for a background of curvature $\varkappa = 1/r^2$, one should factor $\varkappa^{-1}$ out of the metric and use the unit-sphere answers with the proper time multiplied by $\varkappa$ and the potential divided by $\varkappa$. In the zeta regularization prescription the scale $\mu$ is divided by $\varkappa^{1/2}$ to keep the correct dimension.
	
	We use the perturbation theory in $h_{ij}$ to obtain and obtain the answer for the heat trace $\Tr K(\tau) = \Tr e^{-\tau F}$ up to quadratic order in metric perturbation. The heat trace is diffeomorphism invariant, so it can be expressed in terms of the manifestly covariant objects. These objects are chosen to be deviations $\delta R = R - \bar{R}$ and $\delta P = P - \bar{P}$, where $\bar R = d(d-1)$, and the Weyl tensor $C_{ijkl}$ (we use the Cotton tensor in $d=3$ instead), which vanish on the round sphere background. For $d \ge 4$, the invariant expansion
	derived in Sec.~\ref{sec:heat_trace_invariant} reads
	\begin{align}
		\Tr K(\tau)-\Tr\bar K(\tau)
		={}&
		e^{-\tau\bar P}\int_{S^d}d\Omega_d[g]\,
		\biggl[
		\theta_1(\tau)\,\delta R
		+\theta_2(\tau)\,\delta P
		\nonumber\\
		&\quad
		+\delta R\,\varTheta_1(\tau,-\Delta)\,\delta R
		+\delta R\,\varTheta_2(\tau,-\Delta)\,\delta P
		\nonumber\\
		&\quad
		+\delta P\,\varTheta_3(\tau,-\Delta)\,\delta P
		+C^{ijkl}\,
		\varTheta_4(\tau,-\Delta_{\mathrm{dR}})\,C_{ijkl}
		\biggr]
	\end{align}
	through quadratic order in $h$. Here $d\Omega_d[g]=d^dx\,\sqrt{g}$ and	$-\Delta_{\mathrm{dR}}$ is the covariant de Rham Laplacian acting on the first index pair of the Weyl tensor. The round-sphere contribution is
	$\Tr\bar K(\tau)=e^{-\tau\bar P}\Omega_d\,\theta(\tau)$, where $\Omega_d$ is the volume of the unit sphere.
	
	The coefficients in both the scalar and tensor sectors reduce to two spectral sums called heat kernel form factors, along with their proper time derivatives
	\begin{equation}
		\theta(\tau) =
		\frac{1}{\Omega_d}\sum_{\lambda=0}^{\infty}
		d_\lambda\,e^{-\tau\varLambda_\lambda},
		\qquad
		\varTheta(\tau,\varLambda_\lambda) = \frac{1}{\Omega_d}\sum_{\lambda',\lambda''}
		d_{\lambda'}d_{\lambda''}
		\mathcal T_{\lambda\lambda'\lambda''}^{(sss)}
		\int_0^1 dx\,
		e^{-\tau[(1-x)\varLambda_{\lambda'}+x\varLambda_{\lambda''}]}.
	\end{equation}
	Here $\varLambda_\lambda=\lambda(\lambda+d-1)$ is the eigenvalue of the negative scalar Laplacian on the round sphere, $d_\lambda$	is its degeneracy, and $\mathcal T^{(sss)}$ is the scalar coupling invariant constructed in Section~\ref{sec:sphere_harmonics}. The linear coefficients are $\theta_1(\tau)=\tau\partial_\tau\theta(\tau)/[d(d-1)]$ and
	$\theta_2(\tau)=-\tau\theta(\tau)$. The quadratic form factors	$\varTheta_a$ are given in (\ref{eq:vartheta_ans}).
	
	For a positive background operator, the zeta regularization prescription gives the effective action as
	\begin{equation}
		W=-\frac12\left.
		\frac{\partial}{\partial s}
		\left[
		\frac{\mu^{2s}}{\Gamma(s)}
		\int_0^\infty d\tau\,
		\tau^{s-1}\Tr K(\tau)
		\right]\right|_{s=0}.
	\end{equation}
	For $d\ge4$, the effective action through quadratic order has the
	same invariant structures as the heat trace,
	\begin{align}
		W-\bar W
		={}&-\frac12\int_{S^d}d\Omega_d[g]\,
		\biggl[
		\phi_1\,\delta R+\phi_2\,\delta P
		\nonumber\\
		&\quad
		+\delta R\,\varPhi_1(-\Delta)\,\delta R
		+\delta R\,\varPhi_2(-\Delta)\,\delta P
		\nonumber\\
		&\quad
		+\delta P\,\varPhi_3(-\Delta)\,\delta P
		+C^{ijkl}\,\varPhi_4(-\Delta_{\mathrm{dR}})\,C_{ijkl}
		\biggr].
		\label{eq:main_effective_action}
	\end{align}
	Here the dependence of $\phi_a$ and $\varPhi_a$ on $\bar P$ is
	suppressed. Section~\ref{sec:effective_action} gives these
	coefficients in terms of proper-time integrals of $\theta$ and
	$\varTheta$.
	
	On odd spheres $S^{2\alpha+1}$, the effective action through
	quadratic order is determined by three fundamental form factors,
	$\phi^{(0)}$, $\phi^{(1)}$, and $\varPhi^{(2)}$. The first gives
	the round-sphere action
	$\bar W=-\tfrac12\Omega_d\,\phi^{(0)}(\bar P)$.
	The nonlocal form factor is
	\begin{align}
		\varPhi^{(2)}(\varLambda,\bar P)
		={}&
		-\frac{\pi^2}{2M^2}\,Q_\lambda^{(\alpha)}(-M^2,0)
		\nonumber\\
		&\hspace{-1em}+\frac{\pi}{2M}\coth(\pi M)
		\biggl[
		\varSigma_\lambda^{(\alpha)}(M^2)
		+\frac{1}{iM} Q_\lambda^{(\alpha)}(-M^2,0)
		\Bigl(
		\psi\bigl(\tfrac{\lambda}{2}+1+iM\bigr)
		-\psi\bigl(\tfrac{\lambda}{2}+1-iM\bigr)
		\Bigr)
		\biggr],
		\label{eq:main_Phi2_odd}
	\end{align}
	where $M^2=\bar P-\alpha^2$, $\varLambda=\lambda(\lambda+2\alpha)$,
	and $\psi$ is the digamma function. In terms of the polynomial
	$Q_\lambda^{(\alpha)}$ defined in \eqref{eq:Q_polynomial}, the
	polynomial contribution is
	\begin{equation}
		\varSigma_\lambda^{(\alpha)}(M^2)
		=
		\sum_{r=-\lambda/2}^{\lambda/2}\sum_{\pm}
		\frac{
			Q_\lambda^{(\alpha)}\bigl(r^2+(r\pm iM)^2,r^2\bigr)
			+Q_\lambda^{(\alpha)}(-M^2,0)
		}{
			2r(r\pm iM)
		}.
	\end{equation}
	The sum over $r$ runs in unit steps. When it contains $r=0$,
	the corresponding term is defined by taking the limit after
	summing over the two signs. Equation~\eqref{eq:main_Phi2_odd}
	is obtained for $M>0$ and extends by analytic continuation to
	$\bar P>0$. The local form factors are given in
	Sec.~\ref{sec:effective_action_odd}, and the proper-time integrals
	are evaluated in Appendix~\ref{sec:app_ea_ff}.
	
	For a conformally coupled scalar, $P^{\mathrm c}=\xi R$ with $\xi=(d-2)/[4(d-1)]$, so that on $S^{2\alpha+1}$ one has $\bar P^{\mathrm c}=\alpha^2-\tfrac14$.	As shown in Sec.~\ref{sec:heat_trace_conformal}, the terms linear
	and quadratic in $\delta R$ combine into a proper-time total
	derivative. Their contribution vanishes after zeta regularization in odd dimensions, leaving only the transverse-traceless sector	in the quadratic effective action.
	
	In $d=3$, the tensor part of the conformal heat trace is expressed in terms of the Cotton tensor $C_{ijk}$. Its form factor is related to the Weyl form factor by
	\begin{equation}
		\varTheta_{\mathrm{Cott}^2}^{\mathrm c}(\tau,\varLambda)
		=
		\frac{2}{\varLambda}
		\lim_{d\to3}(d-3)\,
		\varTheta_{C^2}^{\mathrm c}(\tau,\varLambda).
	\end{equation}
	In the Cotton invariant \eqref{eq:TrK_Cotton}, the argument is
	$-\Delta_{\mathrm{dR}}-1$, since $-\bar\Delta_{\mathrm{dR}}$
	has eigenvalue $\varLambda+1$ on a linearized Cotton mode
	\eqref{eq:Cotton_harmonic}.
	
	At $\bar P=\bar P^{\mathrm c}$, the form factor $\phi^{(1)}$
	vanishes, and \eqref{eq:main_Phi2_odd} reduces to
	\begin{equation}
		\varPhi^{(2)}(\varLambda,\bar P^{\mathrm c})
		=
		2\pi^2Q_\lambda^{(\alpha)}\Bigl(\frac14,0\Bigr)
		=
		\frac{(-)^{\alpha-1}}
		{8(16\pi)^{\alpha-1}(\alpha-1)!}\,
		\frac{1}
		{\sqrt{\varLambda+\alpha^2}} \prod_{k=0}^{\alpha-2}
		(\varLambda+\alpha^2-k^2),
	\end{equation}
	with an empty product for $\alpha=1$. For odd $d\geq5$, we obtain
	the conformal effective action from \eqref{eq:main_effective_action}
	by setting $\delta P=\xi\,\delta R$ and $\bar P=\bar P^{\mathrm c}$.
	The scalar coefficients $\phi_1+\xi\phi_2$ and
	$\varPhi_1+\xi\varPhi_2+\xi^2\varPhi_3$ vanish at this value of
	$\bar P$. The remaining Weyl term has the form factor
	$\varPhi_4(\varLambda,\bar P^{\mathrm c})
	=\frac{d-2}{16(d-3)(d^2-1)}
	\varPhi^{(2)}(\varLambda,\bar P^{\mathrm c})$.
	
	On $S^3$, integrating the Cotton contribution (\ref{eq:TrK_Cotton}) gives
	\begin{equation}
		W^{\mathrm c}-\bar W^{\mathrm c} =
		-\frac{1}{1024}\int_{S^3}d\Omega_3[g]\,
		C^{ijk}\,
		\frac{1}{(-\Delta_{\mathrm{dR}}-1)
			\sqrt{-\Delta_{\mathrm{dR}}}}\,
		C_{ijk} 	+\mathcal O(h^3).
	\end{equation}
	The derivation of the conformal form factors and the evaluation	of $\bar W^{\mathrm c}$ are given in Sec.~\ref{sec:effective_action_conformal}.
	
	The rest of the paper is organized as follows. In Sec.~\ref{sec:sphere_harmonics}, we construct the harmonic projectors and calculate the coupling invariants. In Sec.~\ref{sec:heat_trace}, we use them to obtain the covariant heat trace to quadratic order.
	In Sec.~\ref{sec:effective_action}, we derive the one-loop effective action and evaluate its form factors on odd spheres, including the case of conformal coupling. We discuss the results in Sec.~\ref{sec:discussion}. The Appendices give details of the calculations.

\section{Harmonic analysis on sphere} \label{sec:sphere_harmonics}

\subsection{Tensor harmonics}
	We review the properties of symmetric transverse traceless rank-$r$ tensor hyperspherical harmonics $Y_{\lambda \nu, i_1\ldots i_r}(\bn)$, mostly following \cite{higuchi1987symmetric}. For the eigenvalues and the rank-one and rank-two degeneracies, see also \cite{rubin1984eigenvalues}. The symmetry, transversality and tracelessness conditions are
	\begin{equation}
		Y_{\lambda \nu, i_1\ldots i_r}(\bn) = Y_{\lambda \nu, (i_1\ldots i_r)}(\bn), \qquad
		\nabla^{i_1}Y_{\lambda \nu, i_1\ldots i_r}(\bn) = 0, \qquad
		g^{i_1i_2} Y_{\lambda \nu, i_1\ldots i_r}(\bn) = 0,
	\end{equation}
	whereas the tensor Laplacian $\Delta = \nabla^i\nabla_i$ acts as
	\begin{equation} \label{eq:harm_eigen}
		\Delta Y_{\lambda \nu, i_1\ldots i_r}(\bn) = -(\varLambda - r) \, Y_{\lambda \nu, i_1\ldots i_r}(\bn).
	\end{equation}
	Here $\varLambda = \lambda(\lambda + d - 1)$ is the scalar Laplacian eigenvalue parameter, $\lambda = r, \ldots \infty$. Label $\nu$ enumerates the degeneracy
	\begin{align}
		&\nu = 1, \ldots , d_\lambda^{(r)}, \nonumber\\
		&d_\lambda^{(r)} = g^{(r)} (2\lambda+d-1) \frac{(\lambda+d-2)!}{\lambda! \, (d-1)!} \frac{\lambda-r+1}{\lambda+1} \frac{\lambda+r+d-2}{\lambda + d - 2}, \label{eq:deg_r}
	\end{align}
	where $g^{(r)}$ denotes the local number of symmetric transverse traceless tensors
	\begin{equation}
		g^{(r)} = \binom{d+r-2}{r} - \binom{d+r-4}{r-2}, 
	\end{equation}
	with $g^{(0)} = 1$ and $g^{(1)} = d-1$.
	In the scalar (rank-0) case the degeneracy label $\nu$ can be replaced by the multi-index
	\begin{equation} \label{eq:scalar_mi}
	\begin{gathered}
		\mu = (\mu_{d-1}, \dots ,\mu_2, \mu_1), \\[1ex]
		\lambda \ge \mu_{d-1} \ge \mu_{d-2} \ge \ldots \ge \mu_{2} \ge |\mu_1|.
	\end{gathered}
	\end{equation}	
	The scalar degeneracy $d_\lambda \equiv d_\lambda^{(0)}$ denotes the number of allowed multi-indices $\mu$, i.e.\ the dimension of the corresponding scalar $SO(d+1)$ irrep of degree $\lambda$, namely
	\begin{equation}
		d_\lambda = \sum_{\mu} 1 = (2\lambda+d-1)\frac{(\lambda+d-2)!}{\lambda! (d-1)!}.
	\end{equation}
	The total degeneracy is therefore not simply the product of $g^{(r)}$ and the scalar degeneracy $d_\lambda$. Compared with that product (\ref{eq:deg_r}) contains the additional correction factor, which is convenient to express in terms of $\varLambda$ rather than $\lambda$ as
	\begin{equation} \label{eq:deg_ration}
		\frac{d_\lambda^{(r)}}{g^{(r)}d_\lambda} = \frac{\varLambda - (r - 1)(r + d - 2)}{\varLambda + d - 2},
	\end{equation}
	and reduces to unity for $r=0$.
	
	We will use a real basis for the symmetric transverse traceless spherical harmonics. Although the standard scalar basis is complex (complex conjugation flips the sign of $\mu_1$ in (\ref{eq:scalar_mi})), a simple linear transformation yields a real basis.
	In this bases the harmonics $Y_{\lambda\nu,i_1\ldots i_r}$ form a complete orthonormal basis in the space of symmetric transverse traceless rank-$r$ tensor fields on $S^d$, any such tensor can be expanded in them. Adopting the normalization
	\begin{equation} \label{eq:Y_orth}
			\int_{S^d} d\Omega_d(\bn)\; g^{i_1 j_1}(\bn)\cdots g^{i_r j_r}(\bn)\,
			Y_{\lambda_1\nu_1,i_1\ldots i_r}(\bn)\,
			Y_{\lambda_2\nu_2,j_1\ldots j_r}(\bn) 
			= \delta_{\lambda_1\lambda_2}\,\delta_{\nu_1\nu_2},
	\end{equation}
	the decomposition of an arbitrary symmetric transverse traceless tensor $T_{i_1\ldots i_r}(\bn)$ reads
	\begin{equation}
		T_{i_1\ldots i_r}(\bn)
		=
		\sum_{\lambda \nu}
		\tilde{T}_{\lambda\nu}\,
		Y_{\lambda\nu,i_1\ldots i_r}(\bn),
	\end{equation}
	with ranges for $\lambda$ and $\nu$ described above, which depend on the rank $r$. The expansion coefficients are given by the overlaps
	\begin{equation}
		\tilde{T}_{\lambda\nu} = \int_{S^d} d\Omega_d(\bn)\;
		g^{i_1 j_1}(\bn)\cdots g^{i_r j_r}(\bn)\,
		Y_{\lambda\nu,i_1\ldots i_r}(\bn)\,
		T_{j_1\ldots j_r}(\bn).
	\end{equation}
	The completeness of the harmonics guarantees that this expansion is unique within each symmetric transverse traceless sector.
	
\subsection{Coupling coefficients}
	
	Now, let us introduce the condensed notation, namely pack $\lambda$ and $\nu$ into a multi-index $A = (\lambda, \nu)$, and pack the tensor indices into $\mathbf{i}_r = (i_1, \dots, i_r)$. Thus, in condensed notation
	\begin{equation}
		Y_{A,\mathbf{i}_r}(\bn) \equiv Y_{\lambda \nu, i_1\ldots i_r}(\bn).
	\end{equation}
	Introduce the ordered covariant derivative of the tensor harmonics as
	\begin{equation} \label{eq:Y_der_def}
		Y^{;\mathbf{l}_{s}}_{A,\mathbf{i}_r}(\bn) \equiv \nabla^{l_{s}} \ldots \nabla^{l_1} Y_{\lambda \nu, i_1\ldots i_r}(\bn), \qquad
		\mathbf{l}_{s} = (l_1, \dots, l_s),
	\end{equation}
	where the order of indices in multi-index $\mathbf{l}_s$ is important, unlike its symmetric counterpart $\mathbf{i}_r$.

	Along with the bilinear integrals (\ref{eq:Y_orth}), which express the orthonormality of the harmonics, one can define the trilinear integrals, which give the coupling coefficients.
	Given three covariant derivatives of hyperspherical harmonics, we define their coupling coefficients as
	\begin{equation} \label{eq:cpl_def}
		\mathcal{C}_{A B C}\bigl[	\begin{smallmatrix}
			\mathbf{i}_r & \mathbf{j}_p & \mathbf{k}_q\\ \mathbf{l}_s & \mathbf{m}_t & \mathbf{o}_u
		\end{smallmatrix}\bigr] = \int_{S^d} d\Omega_d(\bn) \; \mathcal{G}{}^{\mathbf{i}_r\mathbf{j}_p\mathbf{k}_q }_{\mathbf{l}_s \mathbf{m}_t \mathbf{o}_u}(\bn) \,
		Y^{;\mathbf{l}_s}_{A,\mathbf{i}_r}(\bn) \, Y^{;\mathbf{m}_t}_{B,\mathbf{j}_p}(\bn) \,  Y^{;\mathbf{o}_u}_{C,\mathbf{k}_q}(\bn).
	\end{equation}
	On $S^3$, explicit integrals of products of scalar, vector, and tensor harmonics can be obtained using the Clebsch-Gordan construction of \cite{Hamada:2003jc}.
	
	The two-row argument pattern now specifies which tensor indices of the three harmonics, both original and derivative, are contracted with each other. The top row groups the original tensor indices, and the bottom row groups their derivative indices. Each index symbol appears exactly twice in the pattern, and the two occurrences identify the two tensor indices of the harmonics that are contracted. For each such pair, the invariant tensor
	$\mathcal{G}{}^{\mathbf{i}_r\mathbf{j}_p\mathbf{k}_q }_{\mathbf{l}_s \mathbf{m}_t \mathbf{o}_u}$ contains one factor:
	\begin{itemize}[itemsep=0pt,parsep=0pt]
		\item if both occurrences are original indices (lower on the harmonics, hence upper on $\mathcal{G}$), the factor is $g^{ij}$, with $\mathcal{G}$ carrying the two corresponding upper indices;
		\item if both occurrences are derivative indices (upper on the harmonics, hence lower on $\mathcal{G}$), the factor is $g_{ij}$, with $\mathcal{G}$ carrying the two corresponding lower indices;
		\item if one occurrence is an original index and the other a derivative index, the factor is $\delta^i_j$, i.e. a direct contraction, with $\mathcal{G}$ carrying one upper and one lower index.
	\end{itemize}
	Thus the invariant tensor $\mathcal{G}$ is the product of the metric factors determined by the pairing encoded in the argument pattern.

	In this work we will only need several specific coupling coefficients, namely
	\begin{equation} \label{eq:Cs_involved}
		\begin{aligned}
		&\mathcal{C}_{A B C}\bigl[	\begin{smallmatrix}
			- & - & - \\ - & - & -
		\end{smallmatrix}\bigr], &
		&\mathcal{C}_{A B C}\bigl[	\begin{smallmatrix}
			- & - & - \\ l & l & -
		\end{smallmatrix}\bigr], &
		&\mathcal{C}_{A B C}\bigl[	\begin{smallmatrix}
			- & - & - \\ ij & i & j
		\end{smallmatrix}\bigr], \\
		&\mathcal{C}_{A B C}\bigl[	\begin{smallmatrix}
			i & - & - \\ - & i & -
		\end{smallmatrix}\bigr], &
		&\mathcal{C}_{A B C}\bigl[	\begin{smallmatrix}
			\hspace{0.17em}i\hspace{0.17em} & - & - \\ j & i & j
		\end{smallmatrix}\bigr], &
		&\mathcal{C}_{A B C}\bigl[	\begin{smallmatrix}
			i j & - & - \\ - & i & j
		\end{smallmatrix}\bigr].
		\end{aligned}
	\end{equation}
	As an illustrative example, we provide the explicit expression for the fifth quantity
	\begin{equation}
		\mathcal{C}_{A B C}\bigl[	\begin{smallmatrix}
			i & - & - \\ j & i & j
		\end{smallmatrix}\bigr] = \int_{S^d} d\Omega_d(\bn) \; 
		 g_{lo}(\bn) \delta_m^i \, Y^{;l}_{A,i}(\bn) \, Y^{;m}_{B}(\bn) \,  Y^{;o}_{C}(\bn).
	\end{equation}
	In this pattern the symbol $i$ occurs once in the top row, in the group of $A$, and once in the bottom row, in the group of $B$. Thus, by the third rule it contributes a direct contraction via $\delta_m^i$. The symbol $j$ occurs twice in the bottom row, in the groups of $A$ and $C$. This is a pair of derivative indices, so by the second rule it contributes the metric factor $g_{lo}$. The invariant tensor is therefore $\mathcal{G}_{lmo}^{i} = \delta_m^i g_{lo}$.

	There are no known closed-form expressions for these quantities for general dimension $d$, rank $r$ and weight $\lambda$. Nevertheless, these quantities will enter only intermediate steps of our calculations, and we will need only their specific properties.
	For our purposes, the most important property of the coupling coefficients follows from the integration by parts
	\begin{equation} \label{eq:ibp_id}
		\mathcal{C}_{A B C}\bigl[	\begin{smallmatrix}
			\mathbf{i}_r  & \mathbf{j}_p & \mathbf{k}_q\\ \mathbf{l}_s & \mathbf{m}_t & \mathbf{o}_u
		\end{smallmatrix}\bigr] = - \mathcal{C}_{A B C}\bigl[	\begin{smallmatrix}
		\mathbf{i}_r  & \mathbf{j}_p & \mathbf{k}_q\\ \mathbf{l}_{s-1} & \mathbf{m}_{t+1} & \mathbf{o}_u
	\end{smallmatrix}\bigr] -
		\mathcal{C}_{A B C}\bigl[	\begin{smallmatrix}
			\mathbf{i}_r  & \mathbf{j}_p & \mathbf{k}_q\\ \mathbf{l}_{s-1} & \mathbf{m}_{t} & \mathbf{o}_{u+1}
		\end{smallmatrix}\bigr]
	\end{equation}
	where 
	\begin{equation}
		\mathbf{l}_{s-1} = (l_1, \ldots, l_{s-1}),\qquad
		\mathbf{m}_{t+1} = (m_1, \ldots, m_{t}, l_s),\qquad
		\mathbf{o}_{u+1} = (o_1, \ldots, o_u, l_s).
	\end{equation}
	This identity moves the outermost derivative $\nabla^{l_s}$ from the harmonic $Y_A$ onto either $Y_B$ or $Y_C$. It follows by integrating the total covariant divergence
	\begin{equation}
		\int_{S^d} d\Omega_d(\bn) \; \nabla^{l_s} \bigl( \mathcal{G}{}^{\mathbf{i}_r\mathbf{j}_p\mathbf{k}_q }_{\mathbf{l}_s \mathbf{m}_t \mathbf{o}_u}(\bn) \,
		Y^{;\mathbf{l}_{s-1}}_{A,\mathbf{i}_r}(\bn) \, Y^{;\mathbf{m}_t}_{B,\mathbf{j}_p}(\bn) \,  Y^{;\mathbf{o}_u}_{C,\mathbf{k}_q}(\bn) \bigr) = 0
	\end{equation}
	and taking into account that $\nabla^{l_s} \mathcal{G} \equiv 0$ because $\mathcal{G}$ is built from the metric and is therefore covariantly constant. The same identity holds with the roles of $A$, $B$, $C$ permuted.
	
	The integration-by-parts identity allows one to eliminate contracted derivative indices completely. Suppose there is a pair of contracted derivative indices $\ell$. First commute the covariant derivatives so that both $\ell$'s are outermost. The commutators produce Riemann curvature terms, which are algebraic and have fewer derivatives. Then use the pair-removal identity
	\begin{equation}
		\mathcal{C}_{A B C}\bigl[	\begin{smallmatrix}
		\mathbf{i}_r & \mathbf{j}_p & \mathbf{k}_q\\ 
		\mathbf{l}_s \ell & \mathbf{m}_t \ell & \mathbf{o}_u
		\end{smallmatrix}\bigr] = \frac12 \Bigl(\mathcal{C}_{A B C}\bigl[	\begin{smallmatrix}
		\mathbf{i}_r & \mathbf{j}_p & \mathbf{k}_q\\ \mathbf{l}_s & \mathbf{m}_t & \mathbf{o}_u\ell\ell
		\end{smallmatrix}\bigr] - \mathcal{C}_{A B C}\bigl[	\begin{smallmatrix}
		\mathbf{i}_r & \mathbf{j}_p & \mathbf{k}_q\\ \mathbf{l}_s\ell\ell & \mathbf{m}_t & \mathbf{o}_u
		\end{smallmatrix}\bigr] - \mathcal{C}_{A B C}\bigl[	\begin{smallmatrix}
		\mathbf{i}_r & \mathbf{j}_p & \mathbf{k}_q\\ \mathbf{l}_s & \mathbf{m}_t\ell\ell & \mathbf{o}_u
		\end{smallmatrix}\bigr] \Bigr)
	\end{equation}
	which follows from integration by parts applied twice. The double-$\ell$ terms are Laplacians $\Delta = \nabla^\ell \nabla_\ell$ acting on the corresponding harmonic. Commuting these Laplacians inward produces further curvature terms, and once a Laplacian acts directly on a harmonic it is replaced by the eigenvalue, according to (\ref{eq:harm_eigen}). Repeating this procedure removes all contracted derivative indices.
		
	This procedure is directly applicable to the particular cases of our interest. Introducing for brevity
	\begin{equation} \label{eq:C_svt}
		\mathcal{C}_{A B C}^{(sss)} \equiv \mathcal{C}_{A B C}\bigl[	\begin{smallmatrix}
			- & - & - \\ - & - & -
		\end{smallmatrix}\bigr], \qquad
		\mathcal{C}_{A B C}^{(vss)} \equiv  \mathcal{C}_{A B C}\bigl[	\begin{smallmatrix}
			i & - & - \\ - & i & -
		\end{smallmatrix}\bigr], \qquad
		\mathcal{C}_{A B C}^{(tss)} \equiv \mathcal{C}_{A B C}\bigl[	\begin{smallmatrix}
			ij & - & - \\ - & i & j
		\end{smallmatrix}\bigr],
	\end{equation}
	we obtain the following reductions of the repeated derivative indices for the quantities (\ref{eq:Cs_involved})
	\begin{subequations}
		\begin{align}
			&\mathcal{C}_{A B C}\bigl[	\begin{smallmatrix}
				- & - & - \\ l & l & -
				\end{smallmatrix}\bigr] = \frac12(\varLambda_A + \varLambda_B - \varLambda_C) \, \mathcal{C}_{A B C}^{(sss)}, \label{eq:C_sss_id1}\\
			&\mathcal{C}_{A B C}\bigl[	\begin{smallmatrix}
				- & - & - \\ ij & i & j
			\end{smallmatrix}\bigr] = \frac14 \bigl(\varLambda_A^2 - (\varLambda_B - \varLambda_C)^2\bigr)\,  \mathcal{C}_{A B C}^{(sss)}, \label{eq:C_sss_id2} \\
			&\mathcal{C}_{A B C}\bigl[	\begin{smallmatrix}
				\hspace{0.17em}i\hspace{0.17em} & - & - \\ j & i & j
			\end{smallmatrix}\bigr] = \frac12 (\varLambda_A + \varLambda_C - \varLambda_B + d - 2) \, \mathcal{C}_{ABC}^{(vss)}. \label{eq:C_vss_id}
		\end{align}
	\end{subequations}
	The quantities $\mathcal{C}_{A B C}^{(sss)}$, $\mathcal{C}_{A B C}^{(vss)}$, $\mathcal{C}_{A B C}^{(tss)}$ are primitive in the sense that they contain no contraction between two derivative indices. Any other coupling coefficient either reduces to a linear combination of these via the derivative index reduction procedure, or is related to one of them by a simultaneous permutation of the multi-indices $A$, $B$, $C$ and the columns of the argument pattern. Hence these three, together with their permutations, generate a basis for the coupling coefficients needed in our calculation.

\subsection{Projectors}

	Although we cannot obtain explicit forms of the symmetric tensor hyperspherical harmonics for general rank and dimension, we can compute certain invariant combinations of them. These are the eigenspace projectors, which are bilinear sums of harmonics over each eigenspace (for $d=3$, the rank-two projector was obtained in bitensor form in \cite{Allen:1994yb}).
	
	The eigenspace projectors are defined as follows. These are the position-space kernels of the projection operators onto the eigenspaces of the Laplacian on rank-$r$ tensor space, corresponding to fixed eigenvalue $\varLambda$	
	\begin{equation} \label{eq:proj_def}
		\mathcal{P}_{\lambda,i_1\ldots i_r, i'_1\ldots i'_r}(\bn, \bn') = \sum_{\nu} Y_{\lambda\nu,i_1\ldots i_r}(\bn) \,  Y_{\lambda\nu,i'_1\ldots i'_r}(\bn'),
	\end{equation}
	where the range of $\nu$ is fixed by the eigenvalue label $\lambda$ and rank $r$ as before.
	The projector is real symmetric
	\begin{equation} \label{eq:proj_tran_sym}
		\mathcal{P}_{\lambda,i_1\ldots i_r, i'_1\ldots i'_r}(\bn, \bn') = \mathcal{P}_{\lambda,i'_1\ldots i'_r, i_1\ldots i_r}(\bn', \bn),
	\end{equation}
	as follows from the reality and self-adjointness of the tensor Laplacian.
	By virtue of the orthogonality condition for the hyperspherical harmonics (\ref{eq:Y_orth}) it satisfies the projector property $\mathcal{P}^2 = \mathcal{P}$, namely
	\begin{equation}
		\int_{S^d} d\Omega_d(\bn') \; g^{i'_1 j'_1}(\bn') \ldots g^{i'_r j'_r}(\bn') \, \mathcal{P}_{\lambda,i_1\ldots i_r, i'_1\ldots i'_r}(\bn, \bn') \mathcal{P}_{\lambda,j'_1\ldots j'_r, i''_1\ldots i''_r}(\bn', \bn'')  = \mathcal{P}_{\lambda,i_1\ldots i_r, i''_1\ldots i''_r}(\bn, \bn'') 
	\end{equation}
	The projector inherits the properties of the individual hyperspherical harmonics, namely index symmetry
	\begin{equation} \label{eq:proj_ind_sym}
		\mathcal{P}_{\lambda,i_1\ldots i_r, i'_1\ldots i'_r}(\bn, \bn') = \mathcal{P}_{\lambda,(i_1\ldots i_r), i'_1\ldots i'_r}(\bn, \bn')
	\end{equation}
	along with transversality, tracelessness, and the eigenvalue equation
	\begin{equation} \label{eq:proj_eqs}
	\begin{aligned}
		& \nabla^{i_1} \mathcal{P}_{\lambda,i_1\ldots i_r, i'_1\ldots i'_r}(\bn, \bn') = 0, \\
		& g^{i_1 i_2}(\bn) \,  \mathcal{P}_{\lambda,i_1\ldots i_r, i'_1\ldots i'_r}(\bn, \bn') = 0, \\
		& \Delta \mathcal{P}_{\lambda,i_1\ldots i_r, i'_1\ldots i'_r}(\bn, \bn') = -(\varLambda - r) \,  \mathcal{P}_{\lambda,i_1\ldots i_r, i'_1\ldots i'_r}(\bn, \bn').
	\end{aligned}
	\end{equation}
	These projectors can be computed for any finite $r$ and arbitrary $\lambda$ using their defining properties described above.
		
	A practical recipe for the calculation is as follows. First, one introduces basic invariant and covariant quantities to construct an arbitrary bitensor satisfying the symmetry properties of $\mathcal{P}_{\lambda,i_1\ldots i_r, i'_1\ldots i'_r}(\bn, \bn')$. Let $X = \bn \cdot \bn'$ be the invariant inner product of the unit vectors $\bn$ and $\bn'$. Taking derivatives of $X$, one obtains its covariant descendants
	\begin{equation} \label{eq:X_gen_set}
		X_i = \nabla_i X, \qquad
		X_{i'} = \nabla'_{i'} X, \qquad
		X_{ii'} = \nabla'_{i'} \nabla_{i} X.
	\end{equation}
	Together with the metrics $g_{ij}(\bn)$ and $g_{i'j'}(\bn')$ these form a complete generating set of such quantities. This is because further derivatives of $X$ can be eliminated using the Gauss-Weingarten equations, namely
	\begin{equation}
		\nabla_i \nabla_j \bn = - g_{ij}(\bn) \, \bn, \qquad
		\nabla'_{i'} \nabla'_{j'} \bn' = - g_{i'j'}(\bn') \, \bn',
	\end{equation}
	so that more then one derivatives reduce to at maximum one expression
	\begin{equation} \label{eq:GW_cons}
		\nabla_i \nabla_j X = - g_{ij}(\bn) \, X, \qquad
		\nabla'_{i'} \nabla'_{j'} X = - g_{i'j'}(\bn') \, X.
	\end{equation}
	Second, using this generating set, one constructs a basis bitensors
	\begin{equation}
		\mathcal{B}_{M,i_1\ldots i_r, i'_1\ldots i'_r}(\bn, \bn') = (\text{symmetrized combination of $g_{ij}$, $g_{i'j'}$, $X_i$, $X_{i'}$, $X_{ii'}$})
	\end{equation}
	where $M = 1, \ldots, \dim \mathcal{B}^{(r)}$, where the number of basis bitensors reads
	\begin{equation}
		\dim \mathcal{B}^{(r)} = \frac1{24}\left\{
		\begin{aligned}
			&(r+2)(r+3)(r+4), & &\text{$r$ even,} \\[0.5ex]
			&(r+1)(r+3)(r+5), & &\text{$r$ odd,} 
		\end{aligned}		
		\right.
	\end{equation}
	and the symmetrization guarantees the transposition and the index symmetries, (\ref{eq:proj_tran_sym}) and (\ref{eq:proj_ind_sym}), respectively.
	Then one postulates the corresponding ansatz
	\begin{equation} \label{eq:proj_ansatz}
		\mathcal{P}_{\lambda,i_1\ldots i_r, i'_1\ldots i'_r}(\bn, \bn') = \sum_{M} p^{(r)}_{\lambda,M}(X) \,  \mathcal{B}_{M,i_1\ldots i_r, i'_1\ldots i'_r}(\bn, \bn'),
	\end{equation}
	where $p^{(r)}_{\lambda,M}(X)$ are arbitrary coefficient functions to be found.
	Finally, one substitutes the ansatz~(\ref{eq:proj_ansatz}) into the equations (\ref{eq:proj_eqs}). The resulting coupled system of ODEs determines the coefficient functions $p^{(r)}_{\lambda,M}(X)$ up to an overall normalization factor. This factor is fixed either by the projector condition $\mathcal{P}^2 = \mathcal{P}$ or, equivalently, by the trace of the hyperspherical-harmonics orthogonality relation~(\ref{eq:Y_orth})
	\begin{equation} \label{eq:proj_norm_gen}
		g^{i_1 j_1}(\bn)\ldots g^{i_r j_r}(\bn) \, \mathcal{P}_{\lambda,i_1\ldots i_r,j_1\ldots j_r}(\bn, \bn)
		= \frac{\,d_\lambda^{(r)}}{\Omega_d},
	\end{equation}
	where $d_\lambda^{(r)}$ is the multiplicity (\ref{eq:deg_r}), and $\Omega_d = 2 \pi^{\frac{d+1}{2}} / \Gamma(\frac{d+1}{2})$ is the volume of $S^d$. The solution for $p^{(r)}_{\lambda,M}(X)$ is a linear combination of the Gegenbauer polynomials $C^\alpha_\lambda(X)$, with $\alpha = (d-1)/2$, and a finite number of their $X$-derivatives. The coefficients of this combination are polynomials in $X$ whose dependence on $\lambda$ enters only through an overall normalization factor (denoted $\mathcal{N}$ below), so that the polynomials themselves are otherwise independent of $\lambda$.
	
	The ansatz (\ref{eq:proj_ansatz}) is organized so that the total polynomial order in $X$ does not exceed $\lambda$ this order receives three contributions, namely the factors of $X$ and its derivatives contained in the basis bitensors $\mathcal{B}_M$, the powers of $X$ in the prefactors of the Gegenbauer polynomials in $p^{(r)}_{\lambda,M}(X)$, and the Gegenbauer polynomials $C^\alpha_\lambda(X)$ itself. The minimal and maximal orders of the $X$-derivatives of $C^\alpha_\lambda$ are dictated by the rank $r$. Specifically, the minimal order is $r$, reflecting the vanishing of the projectors unless $\lambda \ge r$, and the maximal order is $2r$.
	
	In Appendix~\ref{sec:app_eig_proj} we derive the eigenspace projectors up to rank 2 (higher ranks are not needed in what follows). Here we give the explicit kernels, i.e. the basis bitensors and the coefficient functions. The rank-$0$ case corresponds to the scalar hyperspherical harmonics, which is the most studied case in the literature \cite{avery2017hyperspherical}. These have no tensor structure, and the corresponding projectors are given by the Gegenbauer polynomials
	\begin{equation} \label{eq:proj_s}
		\mathcal{P}_{\lambda} (\bn, \bn') = \mathcal{N}^{(0)}_\lambda C_\lambda^\alpha(X), \qquad
		\mathcal{N}^{(0)}_{\lambda} = \frac1{\Omega_d} \frac{\lambda + \alpha}{\alpha},
	\end{equation}
	where $\alpha = (d-1)/2$
	
	The rank-1 (vector) projector has a non-trivial tensor structure. Within the ansatz (\ref{eq:proj_ansatz}), the answer for projector $\mathcal{P}_{\lambda,ii'}$ is formulated in terms of basis bitensors 
	\begin{equation}
		\mathcal{B}_{1,ii'} = X_{ii'}, \qquad 
		\mathcal{B}_{2,ii'} = X_i \, X_{i'}
	\end{equation}
	and the corresponding polynomial coefficients
	\begin{equation}
		\begin{aligned}
			&p^{(1)}_{\lambda,1} = \mathcal{N}^{(1)}_\lambda \bigl(-(1-X^2) C''(X) + 2\alpha \, X C'(X) \bigr), \\
			&p^{(1)}_{\lambda,2} = \mathcal{N}^{(1)}_\lambda \bigl(-2 \alpha \,  C'(X) - X \, C''(X)\bigr).
		\end{aligned}
	\end{equation}
	Here for brevity we denote $C(X)\equiv C_\lambda^\alpha(X)$, prime denotes the $X$-derivative, and the normalization coefficient is
	\begin{equation} \label{eq:proj_v_N}
		\mathcal{N}^{(1)}_\lambda = \frac1{\Omega_d} \frac{\lambda + \alpha}{\alpha} \frac1{\varLambda+2\alpha-1}.
	\end{equation}

	Similarly, for the rank-2 tensor case we have the following basis bitensors
	\begin{equation}
	\begin{aligned}
		&\mathcal{B}_{1,ij,i'j'} =  X_i X_j X_{i'} X_{j'},  &
		&\mathcal{B}_{2,ij,i'j'} = X_i X_{i'} X_{j j'} + \text{sym}, &
		&\mathcal{B}_{3,ij,i'j'} = X_{i i'} X_{j j'} + \text{sym}, \\
		&\mathcal{B}_{4,ij,i'j'} = X_i X_j g_{i' j'} + \text{sym}, &
		&\mathcal{B}_{5,ij,i'j'} = g_{ij} g_{i'j'},
	\end{aligned}
	\end{equation}
	where $\mathrm{sym}$ denotes the additional terms obtained by permutations of the indices required to satisfy the symmetry properties (\ref{eq:proj_tran_sym}) and (\ref{eq:proj_ind_sym}). The polynomial coefficients are
	\begin{equation}
	\begin{aligned}
		&p^{(2)}_{\lambda,1} =  \mathcal{N}^{(2)}_{\lambda} \bigl[-(2 \alpha (1-X^2) - 2\alpha + 1) C^{(4)} + 8 \alpha (\alpha + 1) X C^{(3)} + 4 \alpha  (\alpha + 1) (2\alpha + 1) C''\bigr],\\
		&p^{(2)}_{\lambda,2} = \mathcal{N}^{(2)}_{\lambda} \bigl[\alpha (1-X^2) X C^{(4)} + (\alpha + 1) \bigl(4\alpha (1 - X^2) - 2\alpha - 1\bigr) C^{(3)} -2 \alpha (\alpha + 1) (2\alpha + 1) X C''\bigr],\\
		&p^{(2)}_{\lambda,3} = \mathcal{N}^{(2)}_{\lambda} \bigl[\alpha  (1-X^2)^2 C^{(4)} - 4 \alpha  (\alpha + 1) (1 - X^2) X C^{(3)} - (\alpha +1) (2 \alpha +1) (2 \alpha  (1-X^2) - 2\alpha + 1) C''\bigr],\\
		&p^{(2)}_{\lambda,4} = \mathcal{N}^{(2)}_{\lambda} \bigl[(1 - X^2) C^{(4)} - 4 (\alpha + 1) X C^{(3)} - 2 (\alpha + 1) (2 \alpha + 1) C''\bigr],\\
		&p^{(2)}_{\lambda,5} = \mathcal{N}^{(2)}_{\lambda} \bigl[-(1 - X^2)^2 C^{(4)} + 4 (\alpha + 1) (1-X^2) X C^{(3)} + 2 (\alpha + 1) \bigl((2 \alpha + 1) (1 - X^2) - 2\alpha + 1 \bigr) C''\bigr],
	\end{aligned}
	\end{equation}
	where the normalization coefficient has the form
	\begin{equation} \label{eq:proj_t_N}
		\mathcal{N}^{(2)}_{\lambda}  =  \frac{1}{\Omega_d} \frac{\lambda + \alpha}{\alpha} \frac1{2\alpha\varLambda  (\varLambda + 2 \alpha - 1)}.
	\end{equation}
	Note that the denominator is non-singular, since $\lambda \ge 2$.
	
\subsection{Coupling invariants}
	We have no explicit expressions for the tensor hyperspherical harmonics themselves, but their invariant bilinear combinations, namely the eigenspace projectors, can be computed explicitly. The situation for the coupling coefficients is analogous. Although the coefficients themselves are not known in closed form for general $d,r,\lambda$, their invariant bilinear combinations can be reduced to explicit double integrals over the eigenspace projectors (on $S^3$, explicit integrals of products of scalar, vector, and tensor harmonics can be obtained using the Clebsch-Gordan construction of \cite{Hamada:2003jc}).
	
	Let us define the coupling invariants as\footnote{In principle, one can introduce an even more general invariant coupling where the index patterns in the two coupling coefficients of the summand are different.}
	\begin{equation}
		\mathcal{T}_{\lambda_1 \lambda_2 \lambda_3} \bigl[ \begin{smallmatrix}
			\mathbf{i}_r & \mathbf{j}_p & \mathbf{k}_q\\ \mathbf{l}_s & \mathbf{m}_t & \mathbf{o}_u
		\end{smallmatrix}\bigr] = \frac{\Omega_d}{D^{(r,p,q)}_{\lambda_1\lambda_2\lambda_3}}\sum_{\nu_1\nu_2\nu_3} \mathcal{C}_{A_1 A_2 A_3}\bigl[	\begin{smallmatrix}
		\mathbf{i}_r & \mathbf{j}_p & \mathbf{k}_q\\ \mathbf{l}_s & \mathbf{m}_t & \mathbf{o}_u
		\end{smallmatrix}\bigr] \, \mathcal{C}_{A_1 A_2 A_3}\bigl[	\begin{smallmatrix}
		\mathbf{i}_r & \mathbf{j}_p & \mathbf{k}_q\\ \mathbf{l}_s & \mathbf{m}_t & \mathbf{o}_u
	\end{smallmatrix}\bigr],
	\end{equation}
	where the summation goes over all values of $\nu_1, \nu_2, \nu_3$ admitted by $\lambda_1, \ldots \lambda_3$. Normalization coefficient is defined as
	\begin{equation}
		D^{(r,p,q)}_{\lambda_1\lambda_2\lambda_3} = \sum_{\nu_1\nu_2\nu_3} 1 = d_{\lambda_1}^{(r)} d_{\lambda_2}^{(p)} d_{\lambda_3}^{(q)},
	\end{equation}
	and $\Omega_d$ is the volume of unit sphere.
	Substituting the definition of the coupling coefficients (\ref{eq:cpl_def}) and using the definition of the eigenspace projectors (\ref{eq:proj_def}) gives the integral representation
	\begin{align} \label{eq:inv_cpl_int}
		\mathcal{T}_{\lambda_1 \lambda_2 \lambda_3} \bigl[ \begin{smallmatrix}
			\mathbf{i}_r & \mathbf{j}_p & \mathbf{k}_q\\ \mathbf{l}_s & \mathbf{m}_t & \mathbf{o}_u
		\end{smallmatrix}\bigr] =  \frac{\Omega_d}{D^{(r,p,q)}_{\lambda_1\lambda_2\lambda_3}}
		\int
		\limits_{S^d\times S^d}  d\Omega_d(\bn) &\, d\Omega_d(\bn') \; \mathcal{G}{}^{\mathbf{i}_r\mathbf{j}_p\mathbf{k}_q }_{\mathbf{l}_s \mathbf{m}_t \mathbf{o}_u}(\bn) \, 
		\mathcal{G}{}^{\mathbf{i}'_r\mathbf{j}'_p\mathbf{k}'_q }_{\mathbf{l}'_s \mathbf{m}'_t \mathbf{o}'_u}(\bn') \nonumber \\[-1ex]& \times
		\mathcal{P}^{;\mathbf{l}_s \mathbf{l}'{}_{\!\!s}}_{\lambda_1,\mathbf{i}_r,\mathbf{i}'{}_{\!\!r}} (\bn, \bn') \, 
		\mathcal{P}^{;\mathbf{m}_t \mathbf{m}'{}_{\!\!t}}_{\lambda_2,\mathbf{j}_p,\mathbf{j}'{}_{\!\!p}} (\bn, \bn') \, 
		\mathcal{P}^{;\mathbf{o}_u \mathbf{o}'{}_{\!\!u}}_{\lambda_3,\mathbf{k}_q,\mathbf{k}'{}_{\!\!q}} (\bn, \bn')
	\end{align}
	where we adopt the notation (\ref{eq:Y_der_def}) for the covariant derivatives of bitensor
	\begin{equation}
		\mathcal{P}^{;\mathbf{l}_s\mathbf{l}'_s}(\bn, \bn') = (\nabla'_{l'_s} \ldots \nabla'_{l'_1}) (\nabla_{l_s} \ldots \nabla_{l_1})  \mathcal{P}(\bn, \bn'),
	\end{equation} 
	where we omit the bitensor indices for brevity. The key point is that \eqref{eq:inv_cpl_int} can be reduced to a one-dimensional integral over $X = \bn \cdot \bn'$. The reduction proceeds as follows.
	\begin{enumerate}[itemsep=0pt,parsep=0pt]
		\item 
			Substitute the projector ansatz (\ref{eq:proj_ansatz}) into \eqref{eq:inv_cpl_int}. Since $p^{(r)}_{\lambda,M}(X)$ depends only on $X$, all derivatives act either on $p^{(r)}_{\lambda,M}$ or on the basis bitensors $\mathcal{B}_M$ which are built from the generating set (\ref{eq:X_gen_set}). By the Gauss-Weingarten identities (\ref{eq:GW_cons}), every derivative of $X$ reduces to the generating quantities $g_{ij},$~$g_{i'j'}$,~$ X_i$,~$X_{i'}$,~$X_{ii'}$. Hence no new independent bitensors arise.
		\item 
			All free tensor indices in the integrand are contracted either by the invariant tensors $\mathcal{G}$ or by the metric factors coming from derivatives of $X$. These contractions are reduced using
			\begin{equation} \label{eq:X_contr_ids}
				X_i X^i = 1-X^2, \qquad
				X_{ii'} X^i = -X\,X_{i'}, \qquad
				X_{ii'} X^i{}_{j'} = g_{i'j'}-X_{i'}X_{j'},
			\end{equation}
			together with the identities obtained by exchanging primed and unprimed indices. These identities are consequences of the tangent space projection identity 
			\begin{equation}
				\nabla_i(\bn\cdot\boldsymbol{a})\,\nabla^i(\bn\cdot\boldsymbol{b}) = \boldsymbol{a}\cdot\boldsymbol{b}-(\bn\cdot\boldsymbol{a})(\bn\cdot\boldsymbol{b}),
			\end{equation}
			valid for any $\boldsymbol{a},\boldsymbol{b}$ independent of $\bn$. Taking $(\boldsymbol{a}, \boldsymbol{b}) = (\bn', \bn')$,~$(\bn', \nabla'_{i'} \bn')$, and $(\nabla'_{i'}\bn', \nabla'_{j'} \bn')$ yields the identities above. Repeated application of these identities eliminates all occurrences of $X_i$, $X_{i'}$, and $X_{ii'}$ from the contracted expression. The result is a scalar function of $X$ alone:
			\begin{equation}
				\mathcal{T}_{\lambda_1\lambda_2\lambda_3}
				\bigl[
				\begin{smallmatrix}
					\mathbf{i}_r & \mathbf{j}_p & \mathbf{k}_q\\
					\mathbf{l}_s & \mathbf{m}_t & \mathbf{o}_u
				\end{smallmatrix}
				\bigr]
				= \frac{\Omega_d}{D^{(r,p,q)}_{\lambda_1\lambda_2\lambda_3}}
				\int_{S^d\times S^d}
				d\Omega_d(\bn)\,d\Omega_d(\bn')\,
				\mathcal{F}_{\lambda_1\lambda_2\lambda_3}
				\bigl(
				\bn\cdot\bn'
				\bigr),
			\end{equation}
			where $\mathcal{F}_{\lambda_1\lambda_2\lambda_3}(X)$ is a known function of $X$. Because the coefficient functions $p^{(r)}_{\lambda,M}(X)$ are linear combinations of Gegenbauer polynomials $C^\alpha_\lambda(X)$ and their derivatives with polynomial coefficients, the function $\mathcal{F}_{\lambda_1\lambda_2\lambda_3}(X)$ is a polynomial in $X$.
		\item 
			The integrand depends on $\bn$ and $\bn'$ only through $X=\bn\cdot\bn'$, so it is invariant under simultaneous $SO(d+1)$ rotations. Therefore one may fix $\bn'=\boldsymbol{e}\equiv(0,\ldots,0,1)$ by a simultaneous rotation, and the double integral becomes
			\begin{equation}
				\mathcal{T}_{\lambda_1\lambda_2\lambda_3}
				\bigl[
				\begin{smallmatrix}
					\mathbf{i}_r & \mathbf{j}_p & \mathbf{k}_q\\
					\mathbf{l}_s & \mathbf{m}_t & \mathbf{o}_u
				\end{smallmatrix}
				\bigr]
				= \frac{\Omega_d^2}{D^{(r,p,q)}_{\lambda_1\lambda_2\lambda_3}}				
				\int_{S^d}
				d\Omega_d(\bn)\,
				\mathcal{F}_{\lambda_1\lambda_2\lambda_3}
				\bigl(
				\bn\cdot\boldsymbol{e}
				\bigr).
			\end{equation}
			The factor $\Omega_d$ is the volume of the sphere on which the fixed point $\bn'$ would have been integrated.
		\item 
			Choose $\boldsymbol{e}$ as the north pole and write $X = \bn\cdot\boldsymbol{e}=\cos\theta$. Using the local fibration $S^d = S^{d-1}\times [-1,1]$,	the measure becomes
			\begin{equation}
				d\Omega_d(\bn)
				=
				(1-X^2)^{\frac{d-2}{2}}\,dX\,d\Omega_{d-1}(\boldsymbol{u}).
			\end{equation}
			The integrand depends on $\bn$ only through $X$, so the integral over $\boldsymbol{u}\in S^{d-1}$ gives the factor $\Omega_{d-1}$. Hence
			\begin{equation}
					\mathcal{T}_{\lambda_1\lambda_2\lambda_3}
					\bigl[
					\begin{smallmatrix}
						\mathbf{i}_r & \mathbf{j}_p & \mathbf{k}_q\\
						\mathbf{l}_s & \mathbf{m}_t & \mathbf{o}_u
					\end{smallmatrix}
					\bigr]
					= \frac{\Omega_d^2\,\Omega_{d-1}}{D^{(r,p,q)}_{\lambda_1\lambda_2\lambda_3}}
					\int_{-1}^{1}
					dX\,
					(1-X^2)^{\frac{d-2}{2}} \, 
					\mathcal{F}_{\lambda_1\lambda_2\lambda_3}(X).
			\end{equation}
	\end{enumerate}
	Thus the original integral over $S^d\times S^d$ has been reduced to a finite one-dimensional integral over $X\in[-1,1]$. All tensor algebra is performed before integration, the final integral involves only the explicitly known functions $\mathcal{F}_{\lambda_1\lambda_2\lambda_3}(X)$ obtained from the eigenspace projectors.
	
	In our work we are interested in three particular coupling invariants, corresponding to the invariant sums of the primitive couplings (\ref{eq:C_svt})  Let us begin with the pure scalar invariant
	\begin{equation}
		\mathcal{T}_{\lambda_1\lambda_2\lambda_3}^{(sss)} = \frac{\Omega_d}{d_{\lambda_1}d_{\lambda_2}d_{\lambda_3}}\sum_{\nu_1} \sum_{\nu_2} \sum_{\nu_3}  \mathcal{C}^{(sss)}_{A_1 A_2 A_3} \;  \mathcal{C}^{(sss)}_{A_1 A_2 A_3}.
	\end{equation}
	Employing the integral representation (\ref{eq:inv_cpl_int}) with known scalar projector (\ref{eq:proj_s}), and reducing the double sphere integral to the single $X$-integral as described above, we obtain
	\begin{equation}
		\mathcal{T}_{\lambda_1\lambda_2\lambda_3}^{(sss)} = \frac1{d_{\lambda_1}d_{\lambda_2}d_{\lambda_3}}
		 \frac{\Omega_{d-1}}{\Omega_d} \prod_{i=1}^3 \frac{\lambda_i + \alpha}{\alpha} \int_{-1}^1 dX \, (1-X^2)^{\alpha-\frac12}  C_{\lambda_1}^\alpha(X) \, C_{\lambda_2}^\alpha(X) \, C_{\lambda_3}^\alpha(X)
	\end{equation}
	with $\alpha = (d-1)/2$ as before. The remaining integral is a known triple-Gegenbauer integral \cite{klimyk1995representations,junker1993explicit}, namely
	\begin{equation} \label{eq:geg_int}
		\int_{-1}^1 d x \, (1-X^2)^{\alpha-\frac12}  \, C^{\alpha}_{\lambda_1}(X) C^{\alpha}_{\lambda_2}(X) C^{\alpha}_{\lambda_3}(X) = \frac{\sqrt{\pi}\Gamma(\alpha+\frac12)}{\Gamma^3(\alpha)\Gamma(2\alpha)} \frac{\Gamma(L+2\alpha)}{\Gamma(L+\alpha+1)} \prod_{i=1}^3 \frac{\Gamma(L-\lambda_i+\alpha)}{\Gamma(L-\lambda_i+1)}
	\end{equation}
	where $L=\frac12(\lambda_1+\lambda_2+\lambda_3)$. This integral vanishes unless $L$ is a non-negative integer and the triangle inequalities $|\lambda_1 - \lambda_2| \le \lambda_3 \le \lambda_1 + \lambda_2$ (and cyclic permutations) hold. Substituting and using the dimension-dependent quantities rewritten in terms of $\alpha$
	\begin{equation}
		\frac{\Omega_{d-1}}{\Omega_d} = \frac{\Gamma(\alpha+1)}{\sqrt{\pi}\Gamma(\alpha+\frac12)}, \qquad
		d_\lambda = \frac{\lambda+\alpha}{\alpha}\frac{\Gamma(\lambda+2\alpha)}{\lambda! \, \Gamma(2\alpha)},
	\end{equation}
	we obtain the explicit scalar invariant
	\begin{equation} \label{eq:T_sss}
		\mathcal{T}_{\lambda_1\lambda_2\lambda_3}^{(sss)} = \frac{\alpha \, \Gamma^2(2\alpha)}{\Gamma^2(\alpha)} \frac{\Gamma(L+2\alpha)}{\Gamma(L+\alpha+1)} \prod_{i=1}^3 \frac{\Gamma(\lambda_i+1)}{\Gamma(\lambda_i+2\alpha)}  \frac{\Gamma(L-\lambda_i+\alpha)}{\Gamma(L-\lambda_i+1)}.
	\end{equation}

	We now turn to the vector invariant coupling, defined as
	\begin{equation}
		\mathcal{T}_{\lambda_1\lambda_2\lambda_3}^{(vss)} = \frac{\Omega_d}{D^{(vss)}_{\lambda_1\lambda_2\lambda_3}}\sum_{\nu_1} \sum_{\nu_2} \sum_{\nu_3} \mathcal{C}_{A B C}^{(vss)} \; \mathcal{C}_{A B C}^{(vss)}, \qquad
		D^{(vss)}_{\lambda_1\lambda_2\lambda_3} = \frac{2\alpha \varLambda}{\varLambda + d - 2} d_{\lambda_1}d_{\lambda_2}d_{\lambda_3}.
	\end{equation}
	where we used (\ref{eq:deg_ration}) to express $d_{\lambda_1}^{(1)}$ in terms of $d_{\lambda_1}$
	Its integral representation contains one rank-1 projector, whose index is contracted against a double derivative of a scalar projector
	\begin{equation}
		\mathcal{T}_{\lambda_1\lambda_2\lambda_3}^{(vss)} = \frac{\Omega_d}{D^{(vss)}_{\lambda_1\lambda_2\lambda_3}} \int\limits_{S^d\times S^d} d\Omega_d(\bn) \, d\Omega_d(\bn') \; \mathcal{P}_{\lambda_1,i,i'}(\bn, \bn') \,  \bigl(\nabla^i\nabla^{\prime i'} \mathcal{P}_{\lambda_2}(\bn, \bn')\bigr) \,  \mathcal{P}_{\lambda_3}(\bn, \bn')
	\end{equation}
	To obtain the $X$-integral form one should evaluate the contracted product of the three projectors. Substituting the explicit rank-1 projector and using the contraction identities (\ref{eq:X_contr_ids}), we obtain, up to vanishing boundary terms,
	\begin{equation}
		\mathcal{T}_{\lambda_1\lambda_2\lambda_3}^{(vss)} = \frac1{d_{\lambda_1}d_{\lambda_2}d_{\lambda_3}} \frac{1}{\varLambda_1}
		\frac{\Omega_{d-1}}{\Omega_d}  \prod_{i=1}^3 \frac{\lambda_i + \alpha}{\alpha}  \int_{-1}^1 dX \, (1-X^2)^{\alpha+\frac12}  \bigl[C_{\lambda_1}^\alpha(X)\bigr]' \, \bigl[C_{\lambda_2}^\alpha(X)\bigr]' \, \bigl[C_{\lambda_3}^\alpha(X)\bigr]'.
	\end{equation}
	Here $\varLambda_1 = \lambda_1(\lambda_1+d-1)$ comes from the normalization of the rank-1 projector (\ref{eq:proj_v_N}).
	The derivatives are eliminated using the Gegenbauer property
	\begin{equation} \label{eq:geg_der}
		\bigl[C^\alpha_{\lambda}(X)\bigr]' = 2\alpha \, C^{\alpha+1}_{\lambda-1}(X)
	\end{equation}
	we find that
	\begin{equation}
		\mathcal{T}_{\lambda_1\lambda_2\lambda_3}^{(vss)} = \frac1{d_{\lambda_1}d_{\lambda_2}d_{\lambda_3}}  \frac{(2\alpha)^3}{\varLambda_1}
		\frac{\Omega_{d-1}}{\Omega_d}  \prod_{i=1}^3 \frac{\lambda_i + \alpha}{\alpha} \int_{-1}^1 dX \, (1-X^2)^{\alpha+\frac12}  C_{\lambda_1-1}^{\alpha+1}(X) \, C_{\lambda_2-1}^{\alpha+1}(X) \, C_{\lambda_3-1}^{\alpha+1}(X)
	\end{equation}
	The remaining $X$-integral is the triple-Gegenbauer integral (\ref{eq:geg_int}) with shifted parameters $\alpha \mapsto \alpha + 1$, $\lambda_i \mapsto \lambda_i - 1$. Simplifying the prefactors, we obtain
	\begin{equation}
		\mathcal{T}_{\lambda_1\lambda_2\lambda_3}^{(vss)} =
		\frac{2}{\varLambda_1} \frac{\Gamma^2(2\alpha)}{\Gamma^2(\alpha)} \frac{\Gamma(L+2\alpha+\frac12)}{\Gamma(L+\alpha+\frac12)} \prod_{i=1}^3 \frac{\Gamma(\lambda_i+1)}{\Gamma(\lambda_i+2\alpha)} \frac{\Gamma(L-\lambda_i+\alpha+\frac12)}{\Gamma(L-\lambda_i+\frac12)}.
	\end{equation}
	This expression is valid for $\lambda_i \ge 1$, for odd $\lambda_1 + \lambda_2 + \lambda_3$, and for shifted eigenvalue labels $\lambda_i - 1$ satisfying the triangle inequalities. The coupling invariant vanishes otherwise.
		
	The tensor invariant is the square of the primitive tensor rank-2 coupling
	\begin{equation}
		\mathcal{T}_{\lambda_1\lambda_2\lambda_3}^{(tss)} = \frac{\Omega_d}{D^{(tss)}_{\lambda_1 \lambda_2 \lambda_3}} \sum_{\nu_1 a_1} \sum_{\nu_2} \sum_{\nu_3}  \mathcal{C}^{(tss)}_{A_1 A_2 A_3} \;  \mathcal{C}^{(tss)}_{A_1A_2A_3}, \quad D^{(tss)}_{\lambda_1 \lambda_2 \lambda_3} = (\alpha + 1) (2\alpha-1) \frac{\varLambda - 2\alpha - 1}{\varLambda + 2\alpha - 1} d_{\lambda_1}d_{\lambda_2}d_{\lambda_3} .
	\end{equation}
	Its integral representation reads
	\begin{equation}
		\mathcal{T}_{\lambda_1\lambda_2\lambda_3}^{(tss)} = \frac{\Omega_d}{D^{(tss)}_{\lambda_1 \lambda_2 \lambda_3}} \int\limits_{S^d\times S^d} d\Omega_d(\bn) \, d\Omega_d(\bn') \; \mathcal{P}_{\lambda_1,ij,i'j'}(\bn, \bn') \,  \bigl(\nabla^i\nabla^{\prime i'} \mathcal{P}_{\lambda_2}(\bn, \bn')\bigr) \,   \bigl(\nabla^j\nabla^{\prime j'} \mathcal{P}_{\lambda_3}(\bn, \bn')\bigr)
	\end{equation}
	The evaluation follows the general algorithm and mirrors the vector-scalar-scalar case, namely the contracted product of projectors reduces to a total $X$-derivative, so after integration by parts the integrand becomes a product of three second derivatives of Gegenbauer polynomials
	\begin{align}
		&\mathcal{T}_{\lambda_1\lambda_2\lambda_3}^{(tss)} = \frac{1}{d_{\lambda_1} d_{\lambda_2} d_{\lambda_3}}
		\frac{2}{\varLambda_1(\varLambda_1 - 2\alpha - 1)} \frac{\Omega_{d-1}}{\Omega_d} \prod_{i=1}^3 \frac{\lambda_i + \alpha}{\alpha} \nonumber\\&\hspace{10em} \times\int_{-1}^1 dX \, (1-X^2)^{\alpha+\frac32}  \bigl[C_{\lambda_1}^\alpha(X)\bigr]'' \, \bigl[C_{\lambda_2}^\alpha(X)\bigr]'' \, \bigl[C_{\lambda_3}^\alpha(X)\bigr]''.
	\end{align}
	where the denominator arises from the projector normalization (\ref{eq:proj_t_N}). Using the Gegenbauer identity (\ref{eq:geg_der}) twice for each factor, we obtain the triple-Gegenbauer integral (\ref{eq:geg_int}) with shifted parameters $\alpha \mapsto \alpha + 2$, $\lambda_i \mapsto \lambda_i - 2$, which yields
	\begin{equation}
		\mathcal{T}_{\lambda_1\lambda_2\lambda_3}^{(tss)} =  \frac{8}{\alpha+1}\frac{1}{\varLambda_1(\varLambda_1 - 2\alpha - 1)}  \frac{\Gamma^2(2\alpha)}{\Gamma^2(\alpha)}  \frac{\Gamma(L+2\alpha+1)}{\Gamma(L+\alpha)} \prod_{i=1}^3 \frac{\Gamma(\lambda_i + 1)}{\Gamma(\lambda_i + 2\alpha)} \frac{\Gamma(L-\lambda_i+\alpha+1)}{\Gamma(L-\lambda_i)}.
	\end{equation}
	This expression is valid for $\lambda_i \ge 2$, for even integer $\lambda_1 + \lambda_2 + \lambda_3$, and the shifted eigenvalue labels $\lambda_i - 2$ satisfying the triangle inequalities. The coupling invariant vanishes otherwise.
	
	The important property of the tensor coupling invariant $\mathcal{T}^{(tss)}$ is that dividing it by the scalar coupling invariant, one obtains a rational function in eigenvalues $\varLambda_1$,~$\varLambda_2$,~$\varLambda_3$. Defining
	\begin{equation}
		S = \varLambda_1 + \varLambda_2 + \varLambda_3, \qquad 
		H = \varLambda_1^2 + \varLambda_2^2 + \varLambda_3^2 - 2\varLambda_1 \varLambda_2 - 2\varLambda_2 \varLambda_3 - 2\varLambda_1 \varLambda_3,
	\end{equation}
	we get
	\begin{equation} \label{eq:T_ts_ratio}
		\frac{\mathcal{T}_{\lambda_1\lambda_2\lambda_3}^{(tss)}}{\mathcal{T}_{\lambda_1\lambda_2\lambda_3}^{(sss)}} = \frac{H^2 + 8\alpha^2(S - 2\varLambda_1)(S - 2\varLambda_2)(S - 2\varLambda_3)}{32\alpha(\alpha+1)\varLambda_1(\varLambda_1 - 2\alpha - 1)}.
	\end{equation}
	Moreover, one can safely use the scalar triangle inequality for $\lambda_i$ (rather then for $\lambda_i - 2$), because the ratio vanishes on extra triples.



\section{Heat trace on perturbed spheres} \label{sec:heat_trace}
\subsection{Heat kernel perturbation theory}

Our goal is to calculate the one-loop effective action of the free scalar field on the sphere $S^d$, coupled to the external metric $g_{ij}(\bn)= \bar{g}_{ij}(\bn) + h_{ij}(\bn)$, with $\bar{g}_{ij}(\bn)$ be the round metric on sphere and $h_{ij}(\bn)$ a perturbation. The effective action is defined by the Laplace-type operator $F = -\Delta + P(\bn)$ as
\begin{equation}
	W = \frac12 \Tr \ln F,
\end{equation}
where $\Tr$ denites the functional trace over suitable functional space. This quantity exhibit divergencies and should be defined properly.

We define $W$ using the zeta-regularization procedure. Specifically, we express it in terms of the heat kernel of this operator
\begin{equation}
	K(\tau) = e^{-\tau F}
\end{equation}
as follows
\begin{equation} \label{eq:eff_act}
	W = -\frac12 \frac{\partial}{\partial s} \biggl[\frac{\mu^{2s}}{\Gamma(s)}\int_0^\infty d\tau \, \tau^{s-1} \Tr K(\tau)\biggr]\biggr|_{s=0}, \
\end{equation}
where the scale parameter $\mu$ is introduced to keep the right dimension.

We will calculate trace of the heat kernel in terms of perturbative series
\begin{equation} \label{eq:K_expansion}
	\Tr K(\tau) = \sum_{n=0}^\infty \Tr K_n(\tau)
\end{equation}
expanding the operator $F$ about some value $F_0$ as
\begin{equation} \label{eq:F_sum}
	F = \sum_{n=0}^\infty F_n = \sum_{n=0}^\infty \frac1{n!} \delta^n F\Bigr|.
\end{equation}
where $\delta$ denotes the perturbation of some intrinsic variables whereas vertical bar $|$ means the substitution of specific background values of these variables.
Thus $n$-th term in series (\ref{eq:K_expansion}) reads
\begin{equation}
	\Tr K_n(\tau) = \frac1{n!}\delta^n \Tr K(\tau) \Bigr|.
\end{equation}
The first order term reads
\begin{equation} \label{eq:K1}
	\Tr K_1(\tau) = - \tau \Tr \bigl(e^{-\tau F_0} F_1 \bigr)
\end{equation}
The second order terms consists of two components $\Tr K_2(\tau) = \Tr K_{2,1}(\tau) + \Tr K_{2,2}(\tau)$ having the form
\begin{subequations} \label{eq:K2_sum}
	\begin{align} 
		\Tr K_{2,1}(\tau) &= 
		- \tau \Tr \bigl(e^{-\tau F_0} F_2 \bigr), \label{eq:K21} \\ 
		\Tr K_{2,2}(\tau) &= 
		\frac12 \tau^2 \int_0^1 dx \, \Tr \bigl(e^{-x \tau F_0} \, F_1 \, e^{-(1-x)\tau F_0} \, F_1\bigr).
		\label{eq:K22}
	\end{align}
\end{subequations}
The perturbative expansion of the heat kernel induces the corresponding expansion of the effective action (\ref{eq:eff_act}).

\subsection{Perturbations of Laplacian on $S^d$}
	Now, let us derive the the components of the of the wave operator expansion (\ref{eq:F_sum}) for the operator
	\begin{equation}
		F = -\Delta + P(\bn), \qquad \Delta = \nabla^i \nabla_i
	\end{equation}
	about spherical metric
	\begin{equation}
		g_{ij}(\bn) = \gb_{ij}(\bn) + h_{ij}(\bn)
	\end{equation}
	
	
	Employing the identities for perturbations
	\begin{align} 
		\delta (-\nabla_i^2) &= \nabla_i h^{ij} \nabla_j - \frac12 [\nabla^i, h] \nabla_i \\
		\delta^2 (-\nabla_i^2) &= -2 \nabla_i \, h^i_k \, h^{kj} \, \nabla_j + \frac12 [\nabla^i, h_{kl}^2] \nabla_i +  [\nabla_i, h]\,h^{ij}\, \nabla_j,
	\end{align}
	and assuming $P(\bn) = \bar{P} + \delta P(\bn)$, where $\bar{P} = \mathrm{const}$ has the meaning e.g.\ mass, we get
	\begin{subequations}
		\begin{align} 
			&F_0 = - \bar{\Delta} + \bar{P}, \vphantom{\frac12} \\
			&F_1 =  \nabb_i \bar{h}^{ij} \nabb_j - \mfrac12 [\nabb^i, \bar{h}]  \nabb_i + \delta{P}, \\
			&F_2 = -\nabb_i \, \hb^i_k \, \hb^{kj} \, \nabb_j + \mfrac14 \bigl(\nabb^i \hb_{k l}^2 \bigr) \nabla_i +  \mfrac12 \bigl(\nabb_i \hb\bigr) \, h^{i j}\, \nabb_j,  \label{eq:F2_h}
		\end{align}
	\end{subequations}
	where the barred $h$ means that indices raised or contracted via the unit sphere metric $\gb_{ij}$.

	Now, we perform the scalar-vector-tensor of the metric perturbation
	\begin{equation} \label{eq:svt_h_dec} 
		h_{ij} = 2 \, \psi \, \gb_{ij} + 2\nabb_i \nabb_j E + \nabb_i v_j + \nabb_j v_i + t_{ij}
	\end{equation}
	where $v_i$ and $t_{ij}$ are the transverse vector and symmetric transverse traceless rank-2 tensor, respectively, i.e.\ $\nabb^i v_i = 0$, $\nabb^i t_{ij} = 0$, $\gb^{ij} t_{ij} = 0$
	We split the first perturbation according to the sectors
	\begin{equation} \label{eq:F1_svt_split}
		F_1 = F_1^{(s)} + F_1^{(v)} + F_1^{(t)},
	\end{equation}
	where the individual components read
	\begin{equation} \label{eq:F1_svt_perts}
		\begin{aligned}
			F_1^{(s)} & =  2 \nabb_i (\nabb^i\nabb^j E) \nabb_j    - (\nabb^i \nabb^2 E) \nabb_i + 2 \nabb^i \psi \nabb_i - d \, (\nabb^i \psi) \nabb_i + \delta P \\
			F_1^{(v)} & = \nabb_i (\nabb^i v^j) \nabb_j + \nabb_i (\nabb^j v^i) \nabb_j,\\
			F_1^{(t)} & = \nabb_i \,t^{ij}\, \nabb_j.
		\end{aligned}
	\end{equation}
	where indices of $v_i$ and $t_{ij}$ are raised by the unit sphere metric $\gb_{ij}$.
	The second-order perturbation of the operator mixes the scalar, vector and tensor components, hence one cannot split it into the additive sum like that (\ref{eq:F1_svt_split}) of the first-order case. Nevertheless, as it will be shown below, such splitting takes place after substitution to the corresponding part (\ref{eq:K21}) of the heat trace perturbation theory.

\subsection{Scalar operator decomposition}
	To perform the explicit calculation of traces in the expressions for the heat kernel perturbation theory, we introduce two bases in the space of scalar functions on sphere, namely the spherical harmonic basis and the position basis. Since the operator $F$ is a scalar wave operator, it suffices to work in the space of the scalar functions use resolutions of the identity on this space. 
	
	The basis of spherical harmonics is spanned by the scalar hyperspherical harmonics $Y_{\lambda\nu}(\bn)$. In Dirac notation, we denote the corresponding orthonormal vectors by $|\lambda\nu\ra$, with
	\begin{equation} \label{eq:Y_orth_unity_Dir}
		\la \lambda'\nu'|\lambda \nu\ra = \delta_{\lambda\lambda'} \delta_{\nu\nu'}, \qquad
		I = \sum_{\lambda\nu} |\lambda \nu\ra\la \lambda\nu|.
	\end{equation}
	The position basis is spanned by the generalized vectors $|\bn\ra$, $\bn\in S^d$, defined by the evaluation functional as $\la \bn | f\ra = f(\bn)$. These vectors are normalized as
	\begin{equation}
		\la \bn' | \bn \ra = \delta(\bn, \bn'), \qquad 
		I = \int_{S^d} d\Omega_d(\bn) \,|\bn\ra \la \bn|,
	\end{equation}
	where the delta-function represents the kernel of identity operator on the space of scalar functions on sphere
	\begin{equation}
		\int_{S^d} d\Omega_d(\bn') \, \delta(\bn, \bn') f(\bn') = f(\bn).
	\end{equation}
	By the definition, the overlap between the elements of the two bases, gives the scalar hypersperical harmonic, i.e.\ $\la\bn|\lambda\nu\ra = Y_{\lambda\nu}(\bn)$. 
	
	The scalar covariant derivative $\nabla_i$ on sphere defines an operator $\hat{\bn}_i$ on the position basis as
	\begin{equation} \label{eq:nabla_hat_rule}
		\la \bn | \hat{\nabla}_i | f \ra = \nabla_i f(\bn).
	\end{equation}
	Defining also its square $\hat{\nabla}_i^2 = \hat{\Delta}$ as $\la \bn | \hat{\Delta} |f\ra = \Delta f(\bn)$, we find that
	\begin{equation}
		\hat{\Delta} |\lambda\nu\ra = - \varLambda | \lambda\nu \ra.
	\end{equation}

	
	Let $\mathcal{O}(\bn)$ be a scalar function. We denote by $\mathcal{O}(\bn)$ the operator of multiplication by $\mathcal{O}(\bn)$
	\begin{equation}
			\la \bn | \mathcal{O}(\hat{\bn}) |f \ra = \mathcal{O}(\bn) f(\bn).
	\end{equation}
	In the position basis this operator has the representation
	\begin{equation} \label{eq:op_dec_position}
		\mathcal{O}(\hat{\bn}) = \int_{S^d} d\Omega_d(\bn) \; \mathcal{O}(\bn) \, |\bn\ra\la \bn|.
	\end{equation}
	Expanding $\mathcal{O}(\bn)$ into hyperspherical harmonics
	\begin{equation} \label{eq:op_Y_dec}
		\mathcal{O}(\bn) = \sum_{\lambda\nu} \tilde{\mathcal{O}}_{\lambda\nu} \,  Y_{\lambda\nu}(\bn), \qquad \tilde{\mathcal{O}}_{\lambda\nu} = \int_{S^d} d\Omega_d(\bn) \, Y_{\lambda\nu}(\bn) \mathcal{O}(\bn),
	\end{equation}
	and using the position basis representation of $\mathcal{O}(\hat{\bn})$, we obtain its harmonic basis matrix element
	\begin{equation}
		\la \lambda' \nu' | \mathcal{O}(\hat{\bn}) | \lambda'' \nu''\ra = \int_{S^d} d\Omega_d(\bn) \; Y_{\lambda'\nu'}(\bn) \, \mathcal{O}(\bn) \, Y_{\lambda''\nu''}(\bn) = 
		\sum_{\lambda\nu} \tilde{\mathcal{O}}_{\lambda\nu} \, \mathcal{C}_{\lambda\nu,\lambda'\nu^{\prime},\lambda''\nu''}^{(sss)},
	\end{equation}
	where the first equality is the position space representation of the matrix element and the second follows by inserting the harmonic expansion of $\mathcal{O}(\bn)$. The scalar coupling coefficient $\mathcal{C}_{\lambda\nu,\lambda'\nu^{*\prime},\lambda''\nu''}^{(sss)}$ is defined in (\ref{eq:C_svt}) via triple hyperspherical harmonic integral (\ref{eq:cpl_def}).
	

	Using the same strategy, we can derive the matrix element of a more general scalar operator
	\begin{equation} \label{eq:O_scalar_general}
		\hat{\mathcal{O}}\bigl[\begin{smallmatrix} \mathbf{i}_r & - & - \\ - & \mathbf{j}_s & \mathbf{k}_p \end{smallmatrix}\bigr] =  \mathcal{G}{}^{\mathbf{i}_r}{}_{\mathbf{j}_s\mathbf{k}_p}(\hat{\bn}) \, \hat{\nabla}^{j_1} \ldots \hat{\nabla}^{j_s} \, \mathcal{O}_{i_1 \ldots i_r}(\hat{\bn}) \, \hat{\nabla}^{k_p} \ldots \hat{\nabla}^{k_1} 
	\end{equation}
	where $\mathcal{O}_{i_1 \ldots i_r}(\hat{\bn})$ is a symmetric transverse traceless tensor. The invariant tensor $\mathcal{G}(\bn)$ defines the contraction of the multi-indices $\mathbf{i}_r$,~$\mathbf{j}_s$,~$\mathbf{k}_p$, and $\mathcal{G}(\hat{\bn})$ is the multiplication by $\mathcal{G}(\bn)$ operator. There is no ordering ambiguity in the placement of $\mathcal{G}(\hat{\bn})$, because $\mathcal{G}$ is invariant tensor and therefore covariantly constant, $[\hat{\nabla}, \mathcal{G}(\hat{\bn})] = (\nabla \mathcal{G})(\hat{\bn}) \equiv 0$. Hence $\mathcal{G}(\hat{\bn})$ commutes with all covariant derivatives and may be moved freely through them.
	
	To calculate the matrix element of such operator, one first performs the position space decomposition of the operator $\mathcal{O}_{i_1 \ldots i_r}(\hat{\bn}) \equiv \mathcal{O}_{\mathbf{i}_r}(\hat{\bn})$
	\begin{equation}
		\mathcal{O}_{\mathbf{i}_r}(\hat{\bn}) = \int_{S^d} d\Omega_d(\bn) \; \mathcal{O}_{\mathbf{i}_r}(\bn) \, |\bn\ra\la \bn|,
	\end{equation}
	and the decomposition into tensor hyperspherical harmonics of $\mathcal{O}_{i_1 \ldots i_r}(\hat{\bn})$ as
	\begin{equation}
		\mathcal{O}_{\mathbf{i}_r}(\bn) = \sum_{A} \tilde{\mathcal{O}}_{A} \, Y_{A,\mathbf{i}_r}(\bn), \qquad \tilde{\mathcal{O}}_{A} = \int_{S^d} d\Omega_d(\bn) \; Y_{A,\mathbf{i}_r}(\bn) \, \mathcal{O}^{\mathbf{i}_r}(\bn),
	\end{equation}
	where $A = (\lambda_A, \nu_A)$, and the ranges of individual indices are defined by the rank $r$.
	Substituting this into the position space decomposition and evaluating the matrix element in the basis of scalar hyperspherical harmonics $|B\ra \equiv |\lambda_B\nu_B\ra$ and $|C\ra \equiv |\lambda_C \nu_C\ra$, we get
	\begin{align} \label{eq:tens_matr_el}
		\la B | \hat{\mathcal{O}}\bigl[\begin{smallmatrix} \mathbf{i}_r & - & - \\ - & \mathbf{j}_s & \mathbf{k}_p \end{smallmatrix}\bigr] | C \ra &= (-)^s\sum_{A} \tilde{\mathcal{O}}_{A}  \int_{S^d} d\Omega_d(\bn) \; \mathcal{G}{}^{\mathbf{i}_r}{}_{\mathbf{j}_s\mathbf{k}_p}(\bn) \, Y_{A,\mathbf{i}_r}(\bn) \, Y^{;\mathbf{j}_s}_{B}(\bn) \, Y^{;\mathbf{k}_p}_{C}(\bn) \nonumber \\ &= (-)^s
		\sum_{A} \tilde{\mathcal{O}}_{A} \, \mathcal{C}_{ABC} \bigl[\begin{smallmatrix} \mathbf{i}_r & - & - \\ - & \mathbf{j}_s & \mathbf{k}_p \end{smallmatrix}\bigr],
	\end{align}
	where the sign factor arises due to integrating by parts of covariant derivatives $\nabla^{j_1}, \ldots, \nabla^{j_s}$. To account the generalization of the operator (\ref{eq:O_scalar_general}), where there are also additional derivatives acting directly on the tensor $\mathcal{O}$, one should use that $(\nabla\mathcal{O})(\hat{\bn}) = [\hat{\nabla}, \mathcal{O}(\hat{\bn})]$ thus reducing this more general case to the previous one.

\subsubsection{First-order operator perturbation}
	Employing the result (\ref{eq:tens_matr_el}), we calculate the following matrix elements of the linear perturbation of the operator $F$, defined via splitting (\ref{eq:F1_svt_split}) into irreducible scalar, vector and tensor sectors. The corresponding perturbations render exactly the form (\ref{eq:O_scalar_general}), hence the matrix elements are obtained using the general result (\ref{eq:tens_matr_el})
	\begin{subequations}
		\begin{align}
			&\la B |F_1^{(s)}|C\ra = \sum_{I,A} \, \tilde{s}^{I}_{A} \,  \mathcal{V}_{I}^{(s)}(\varLambda_A,\varLambda_B,\varLambda_C) \, \mathcal{C}^{(sss)}_{A B C} \label{eq:F1_s_matr}\\
			&\la B |F_1^{(v)}|C\ra = \sum_{A} \, \tilde{v}_{A} \,  \mathcal{V}^{(v)}(\varLambda_A,\varLambda_B,\varLambda_C) \, \mathcal{C}^{(vss)}_{A B C}, \\
			&\la B |F_1^{(t)}|C\ra = \sum_{A} \, \tilde{t}_{A} \,  \mathcal{V}^{(t)}(\varLambda_A,\varLambda_B,\varLambda_C) \, \mathcal{C}^{(tss)}_{A B C}. \label{eq:F1_t_matr}
		\end{align}
	\end{subequations}
	Here the range of summation for $A$ corresponds to the scalar, vector, and tensor rank-$2$ harmonics, and $s^I$ collects all the scalar degrees of freedom, $s^I = (\psi, E, \delta P)$. The coefficient $\mathcal{V}$ defines the proportionality coefficients between the linear combination of the coupling coefficients, defined by the tensor and the derivative structure of the particular terms in (\ref{eq:F1_svt_perts}), and the primitive coupling coefficients (\ref{eq:C_svt}). The explicit form of these coefficients, a derived using the identities (\ref{eq:C_sss_id1}),~(\ref{eq:C_vss_id}) reads
	\begin{subequations}
		\begin{align}
			&\mathcal{V}_\psi^{(s)} = -\frac{d}{2}(\varLambda_A-\varLambda_B+\varLambda_C)+ \varLambda_A - \varLambda_B - \varLambda_C, \\
			&\mathcal{V}_E^{(s)} =  \frac{1}2(\varLambda_C - \varLambda_B)(\varLambda_A - \varLambda_B + \varLambda_C),  \\
			&\mathcal{V}_P^{(s)} = 1, \vphantom{\frac12} \\
			&\mathcal{V}^{(v)} = \varLambda_B-\varLambda_C, \vphantom{\frac12}\\
			&\mathcal{V}^{(t)} = - 1. \vphantom{\frac12}
		\end{align}
	\end{subequations}
	We will also need the diagonal matrix elements of $F_1$ summed over $\mu_B$ at fixed $\lambda_B$. Using the position space representation from the first line in (\ref{eq:tens_matr_el}) for $F_1$, we get
	\begin{align}
		\la B|F_1|B\ra
		= \int_{S^d} d\Omega_d(\bn) \, \Bigl[	&-\hb^{ij}(\bn)\,\nabb_i Y_B(\bn)\,\nabb_j Y_B(\bn)	\nonumber\\
		&-\frac{1}2 \nabb^i \hb(\bn) \,  Y_B(\bn)\,\nabb_i Y_B(\bn) + \delta P(\bn) \, Y_B(\bn) Y_B(\bn)
		\Bigr].
	\end{align}
	The sums of the harmonic products are expressed via the scalar projector (\ref{eq:proj_def}) by splitting the points and taking the coincidence limit after differentiation. Using (\ref{eq:proj_s}), we find
	\begin{align} \label{eq:Y_coin_sums}
		&\sum_{\mu_B} Y_B(\bn)Y_B(\bn)
		= \mathcal{P}_{\lambda_B}(\bn,\bn)
		= \frac{d_{\lambda_B}}{\Omega_d},\nonumber\\
		&\sum_{\mu_B} Y_B(\bn)\,\nabb_i Y_B(\bn)
		= \nabb_i\mathcal{P}_{\lambda_B}(\bn,\bn')
		\Bigr|_{\bn'=\bn}
		= 0,\\
		&\sum_{\mu_B} \nabb_iY_B(\bn)\,\nabb_j Y_B(\bn)
		= \nabb'_i\nabb_j\mathcal{P}_{\lambda_B}(\bn,\bn')
		\Bigr|_{\bn'=\bn}
		= \frac{d_{\lambda_B}}{\Omega_d}
		\frac{\varLambda_B}{d} \, \gb_{ij}(\bn). \nonumber
	\end{align}
	Here in the second equality in each line, we substitute the explicit form (\ref{eq:proj_s}), and use the identities $\nabb'_i \nabb_j X |_{\bn'=\bn} = \gb_{ij}(\bn)$, $\nabb_j X |_{\bn'=\bn} = 0 $.
	Substituting these sums, we obtain
	\begin{equation}
		\sum_{\mu_B}\la B|F_1|B\ra
		= \frac{d_{\lambda_B}}{\Omega_d}
		\int_{S^d} d\Omega_d(\bn)\,
		\left[-\frac{\varLambda_B}{d} \, \hb(\bn) + \delta P(\bn)\right].
	\end{equation}
	The trace of (\ref{eq:svt_h_dec}) is
	$\hb = 2d\,\psi + 2\Delb E$ by transversality of $v_i$ and
	tracelessness of $t_{ij}$. The integral of $\Delta E$ vanishes on
	the sphere, so the eigenspace sum reduces to
	\begin{equation} \label{eq:F1_diag}
		\sum_{\mu_B}\la B|F_1|B\ra
		= \frac{d_{\lambda_B}}{\Omega_d}
		\int_{S^d} d\Omega_d(\bn)\,
		\Bigl[-2\varLambda_B\,\psi(\bn) + \delta P(\bn)\Bigr].
	\end{equation}

\subsubsection{Second-order operator perturbation}	
	Unlike the general matrix elements $\la B | F_1 | C \ra$, of the first-order perturbations of the operator, listed in (\ref{eq:F1_s_matr})--(\ref{eq:F1_t_matr}), for the second-order perturbation (\ref{eq:F2_h}) we will need only the diagonal elements $\la B | F_2 | B \ra$. Inserting the position space partition of unity into appropriate places in $F_2$, we get
	\begin{align}
		\la B | F_2 | B \ra =  \int_{S^d} d\Omega_d(\bn) \, \Bigl[ & \nabb_i Y_B(\bn) \, \nabb_j Y_B(\bn) \,  \hb^i_k(\bn) \hb^{kl}(\bn) \nonumber \\ & + Y_B(\bn) \, \nabb_j Y_B(\bn) \Bigl(  \frac14 \nabb^j \bigl(\hb_{kl}^2(\bn) \bigr)  + 
		\frac12 \nabb_i \hb(\bn) \, \hb^{ij}(\bn)\Bigr)
		\Bigr]
	\end{align}
	The operator $F_0$ is diagonal in the basis of the scalar spherical harmonics and its matrix element does not depend on the degeneracy label $\nu$. Therefore, when computing the trace (\ref{eq:K21}) in this basis, the exponential is also independent of $\nu$ and one need for the eigenspace sum $\sum_{\nu_B} \la B | F_2 | B \ra$. The corresponding sums are computed in (\ref{eq:Y_coin_sums}), giving
	\begin{equation}
		\sum_{\mu_B} \la B | F_2 | B \ra = 	\frac{d_{\lambda_B}}{\Omega_d} \frac{\varLambda_B}{d} \int_{S^d} d\Omega_d(\bn) \; \hb_{ij}^2(\bn).
	\end{equation}
	Substitution of the scalar-vector-tensor decomposition (\ref{eq:svt_h_dec}) of the metric perturbation, and expanding the components in hyperspherical harmonics, we get
	\begin{align} \label{eq:F2_diag}
		\sum_{\mu_B} \la B | F_2 | B \ra = 	\frac{d_{\lambda_B} }{\Omega_d} \frac{\varLambda_B}{d} \biggl[ & 
		\sum_{A} 4 \Bigl( d \, \tilde{\psi}_A \tilde{\psi}_{A} - 2 \varLambda_A \, \tilde{\psi}_A \tilde{E}_{A} + \varLambda_A (\varLambda_A - d + 1) \tilde{E}_{A} \tilde{E}_{A} \Bigr) \nonumber \\
		+\, & \sum_{A} 2 (\varLambda_A - d) \, \tilde{v}_{A} \tilde{v}_{A}  \\
		+ \, & \sum_{A} \tilde{t}_{A} \tilde{t}_{A} \biggr]. \nonumber
	\end{align}
	Here the range of summation for $A$ in the first, second and third lines corresponds to the scalar, vector, and tensor rank-$2$ harmonics, respectively.

\subsection{Calculating heat trace}

	We evaluate the first three terms in the expansion (\ref{eq:K_expansion}) using the harmonic basis (\ref{eq:Y_orth_unity_Dir}). We set $\bar{P}=0$ throughout this section. The constant background potential is restored by multiplying each term by $e^{-\tau \bar{P}}$.  


\subsubsection*{Zeroth-order}

	Since $F_0$ is diagonal in the scalar harmonic basis, the trace is
	\begin{equation}
		\Tr K_0(\tau)
		= \sum_{\lambda_B \mu_B}\la B|e^{-\tau F_0}|B\ra
		= \sum_{\lambda_B \mu_B}e^{-\tau \varLambda_B}
		= \sum_\lambda d_\lambda \, e^{-\tau\varLambda_\lambda}.
	\end{equation}
	Let us introduce the auxiliary function
	\begin{equation} \label{eq:theta_def}
		\theta(\tau) = \frac{1}{\Omega_d}
		\sum_\lambda d_\lambda \,  e^{-\tau\varLambda_\lambda}
	\end{equation}
	having the meaning the unit sphere heat trace, up to normalization. With this definition, the zeroth‑order result for the heat trace takes the form
	\begin{equation} \label{eq:K0_ans}
		\Tr K_0(\tau) \equiv \Tr \bar{K}(\tau) = \Omega_{d} \, \theta(\tau),
	\end{equation}
	where the notation $\Tr \bar{K}(\tau)$ emphasizes that this is the background value of the heat trace.
	
\subsubsection*{First-order}
	
	In the harmonic basis (\ref{eq:K1}) reads
	\begin{equation}
		\Tr K_1(\tau)
		= -\tau\sum_{\lambda_B}e^{-\tau\varLambda_B}
		\sum_{\mu_B}\la B|F_1|B\ra.
	\end{equation}
	Substituting the eigenspace sum (\ref{eq:F1_diag}) and using
	(\ref{eq:theta_def}), we obtain
	\begin{equation} \label{eq:K1_ans}
		\Tr K_1(\tau)
		= \int_{S^d} d\Omega_d(\bn)\; T_I(\tau) \, s^I(\bn),
	\end{equation}
	where $s^I = (\psi, E, \delta P)$, and the coefficients of the scalar perturbations are
	\begin{equation} \label{eq:K1_ans_T}
		T_\psi(\tau)= -2\tau\partial_\tau \theta(\tau),\qquad
		T_E(\tau)=0,\qquad
		T_P(\tau)= -\tau \theta(\tau).
	\end{equation}
	
\subsubsection*{Second-order}
	
	
	The two contributions in (\ref{eq:K2_sum}) are quadratic forms in the harmonic coefficients of the perturbations. We write their sum as
	\begin{align} \label{eq:K2_ans}
		\Tr K_2(\tau) = \frac12\biggl[
		\sum_A \tilde{s}^I_{A}\,
		\varPi^{(s)}_{IJ}(\tau, \varLambda_A)\,\tilde{s}^J_A
		+ \sum_A \tilde{v}_{A}\,
		\varPi^{(v)}(\tau, \varLambda_A)\,\tilde{v}_A 
		+  \sum_A \tilde{t}_{A}\,
		\varPi^{(t)}(\tau, \varLambda_A)\,\tilde{t}_A
		\biggr],
	\end{align}
	where the three sums run over scalar, transverse vector, and transverse traceless tensor harmonics, respectively. In each sector, $\varPi=\varPi_1+\varPi_2$, with $\varPi_1$ coming from the single insertion of $F_2$ (\ref{eq:K21}) and $\varPi_2$ from the two insertions of $F_1$ (\ref{eq:K22}).
	
	For the first contribution, substituting (\ref{eq:F2_diag}) into the harmonic trace of (\ref{eq:K21}) and performing the sum over $\lambda_B$ gives
	\begin{equation}
	\begin{aligned}
		&\varPi^{(s)}_{1,\psi\psi}
		= 8\tau\partial_\tau  \theta, &
		&\varPi^{(s)}_{1,\psi E} = -\frac{8}{d}\varLambda\,\tau\partial_\tau \theta, \\ 
		&\varPi^{(s)}_{1,EE} = \frac{8}{d}\varLambda(\varLambda-d+1)\,
		\tau\partial_\tau \theta, &&\\
		& \varPi^{(v)}_1 = \frac{4}{d}(\varLambda-d)\,\tau\partial_\tau \theta,&
		&\varPi^{(t)}_1
		= \frac{2}{d}\tau\partial_\tau \theta.
	\end{aligned}
	\end{equation}
	The second order perturbation $F_2$ is independent of $\delta P$, hence there are no potential contribution in this part.
	
	For the second contribution, inserting the resolution of the identity (\ref{eq:Y_orth_unity_Dir}) twice into (\ref{eq:K22}) gives
	\begin{equation}
		\Tr K_{2,2}(\tau)
		= \frac{\tau^2}{2}\int_0^1 dx\,
		\sum_{B,C} e^{-\tau[(1-x)\varLambda_B+x\varLambda_C]}
		\la B|F_1|C\ra\,\la C|F_1|B\ra.
	\end{equation}
	Substituting (\ref{eq:F1_s_matr})--(\ref{eq:F1_t_matr}), we contract the two coupling coefficients by summing over $\mu_B$ and $\mu_C$ at fixed $\lambda_B$ and $\lambda_C$. By the Wigner-Eckart theorem, contractions between different sectors vanish, and those within each sector are diagonal in the external harmonics. With the normalization of the coupling invariants, the contractions read
	\begin{subequations}
	\begin{align}
		\sum_{\mu_B,\mu_C}
		\mathcal{C}^{(sss)}_{A' C B}\,
		\mathcal{C}^{(sss)}_{A B C}
		&= \frac{d_{\lambda_B}d_{\lambda_C}}{\Omega_d}\,
		\mathcal{T}^{(sss)}_{\lambda_A\lambda_B\lambda_C}\,
		\delta_{A'A},\\
		\sum_{\mu_B,\mu_C}
		\mathcal{C}^{(vss)}_{A' C B}\,
		\mathcal{C}^{(vss)}_{A B C}
		&= -\frac{d_{\lambda_B}d_{\lambda_C}}{\Omega_d}\,
		\mathcal{T}^{(vss)}_{\lambda_A\lambda_B\lambda_C}\,
		\delta_{A'A},\\
		\sum_{\mu_B,\mu_C}
		\mathcal{C}^{(tss)}_{A' C B}\,
		\mathcal{C}^{(tss)}_{A B C}
		&= \frac{d_{\lambda_B}d_{\lambda_C}}{\Omega_d}\,
		\mathcal{T}^{(tss)}_{\lambda_A\lambda_B\lambda_C}\,
		\delta_{A'A}.
	\end{align}
	\end{subequations}
	The minus sign in the vector contraction follows from
	$\mathcal{C}^{(vss)}_{ABC}=-\mathcal{C}^{(vss)}_{ACB}$.
	The resulting form factors are
	\begin{align}
		&\varPi^{(s)}_{2,IJ}(\tau,\varLambda) = \phantom{-} \frac{\tau^2}{\Omega_d} \sum_{\lambda'\lambda''}
		d_{\lambda'}d_{\lambda''}\,
		\mathcal{T}^{(sss)}_{\lambda\lambda'\lambda''} \; \mathcal{V}^{(s)}_{I,\lambda\lambda'\lambda''}\,
		\mathcal{V}^{(s)}_{J,\lambda\lambda''\lambda'}
		\int_0^1 dx\,e^{-\tau[(1-x)\varLambda'+x\varLambda'']}, \\
		&\varPi^{(v)}_2(\tau,\varLambda)
		= - \frac{\tau^2}{\Omega_d} \sum_{\lambda'\lambda''}
		d_{\lambda'}d_{\lambda''}\,
		\mathcal{T}^{(vss)}_{\lambda\lambda'\lambda''} \; \mathcal{V}^{(v)}_{\lambda\lambda'\lambda''}\,
		\mathcal{V}^{(v)}_{\lambda\lambda''\lambda'}
		\int_0^1 dx\,e^{-\tau[(1-x)\varLambda'+x\varLambda'']}, \\
		&\varPi^{(t)}_2(\tau,\varLambda)
		= \phantom{-}  \frac{\tau^2}{\Omega_d} \sum_{\lambda'\lambda''}
		d_{\lambda'}d_{\lambda''}\,
		\mathcal{T}^{(tss)}_{\lambda\lambda'\lambda''} \;
		\mathcal{V}^{(t)}_{\lambda\lambda'\lambda''}\,
		\mathcal{V}^{(t)}_{\lambda\lambda''\lambda'}
		\int_0^1 dx\,e^{-\tau[(1-x)\varLambda'+x\varLambda'']}.
	\end{align}
	Here we abbreviate $\mathcal{V}(\varLambda, \varLambda', \varLambda'')$ as $\mathcal{V}_{\lambda \lambda' \lambda''}$ with $\varLambda$, $\varLambda'$, and $\varLambda''$ corresponding to $\lambda$, $\lambda'$, and $\lambda''$, respectively.
	
	To reduce these spectral sums, we define
	\begin{equation}
		\varTheta^{(r)}(\tau,\varLambda)
		= \frac{1}{\Omega_d}\sum_{\lambda'\lambda''}d_{\lambda'}d_{\lambda''}\,
		\mathcal{T}^{(rss)}_{\lambda\lambda'\lambda''}
		\int_0^1 dx\,e^{-\tau[(1-x)\varLambda'+x\varLambda'']},
		\qquad r=s,v,t.
	\end{equation}
	The tensor vertex is constant, giving $\varPi^{(t)}_2(\tau, \varLambda)=\tau^2 \varTheta^{(t)}(\tau, \varLambda)$ directly. The tensor form factor $\varTheta^{(t)}(\tau, \varLambda)$ nevertheless can be further reduced to the scalar one. For the scalar and vector vertices, factors of $\varLambda'-\varLambda''$ can be converted into $x$-derivatives of the exponential. The resulting boundary terms are evaluated using the sum rules for the coupling invariants. The remaining scalar sums reduce to $\varTheta^{(s)}$ and its $\tau$-derivatives. These reduction operations are elaborated in Appendix~\ref{sec:app_ff_red}.
	
	Writing $\varTheta=\varTheta^{(s)}(\tau,\varLambda)$ and adding the single-insertion contribution, we obtain the scalar form factors
	\begin{subequations}\label{eq:K2_ans_Pi_s}
	\begin{align}
		\varPi^{(s)}_{\psi\psi} &= \frac14\Bigl[\bigl( 4(2\tdt  + 2)(2\tdt )  \nonumber\\
		&\hphantom{= \frac14\Bigl[} - 4(d-2) \tau \varLambda (2\tdt  + 2) + (d-2)^2 (\tau\varLambda)^2\bigr) \varTheta^{(s)}\\
		&\hphantom{= \frac14\Bigl[}
		-2(d-2)^2 \tau\varLambda \, \theta \Bigr], \nonumber\\
		\varPi^{(s)}_{\psi E} &= \frac{d-2}{d}\varLambda\,(2\tdt ) \theta,\\
		\varPi^{(s)}_{\psi P} &= \frac{\tau}{2}\Bigl[ \bigl(2(2\tdt  + 2) - (d-2) \tau\varLambda \bigr) \varTheta^{(s)}  - 4 \theta \Bigr],\\
		\varPi^{(s)}_{EE} &= \frac{1}{d}\varLambda(\varLambda-2d+2) (2\tdt ) \theta,\\
		\varPi^{(s)}_{EP} &= \tau\varLambda \, \theta,\\
		\varPi^{(s)}_{PP} &= \tau^2 \varTheta^{(s)}.
	\end{align}
	\end{subequations}
	The remaining scalar entries follow by symmetry. The vector and tensor form factors are
	\begin{align}
		\varPi^{(v)}
		&= \frac{1}{d}(\varLambda-d)\,2\tau\partial_\tau \theta, \label{eq:K2_ans_Pi_v}\\
		\varPi^{(t)}
		&= \tau^2 \varTheta^{(t)}(\tau,\varLambda)
		+ \frac{2}{d}\tdt \theta. \label{eq:K2_ans_Pi_t}
	\end{align}

\subsection{Invariant form} \label{sec:heat_trace_invariant}

	Our aim is to express the result in terms of manifestly covariant quantities.
	We construct them as an expansion in powers of quantities vanishing on the
	round unit-sphere background. Define
	\begin{equation}
		\delta R = R - \bar{R}, \qquad
		\delta P = P - \bar{P}, \qquad
		C_{ijkl},
	\end{equation}
	where $\bar{R} = d(d-1)$ is the Ricci scalar of the unit sphere, $\bar{P}$ is the background potential, and $C_{ijkl}$ is the Weyl tensor, whose background value vanishes. 
	
	
	At quadratic order, a basis of scalar manifestly covariant quantities is
	\begin{equation} \label{eq:inv_basis}
		\delta R, \quad
		\delta P, \quad
		(\delta R)^2, \quad
		\delta R \; \delta P, \quad
		(\delta P)^2, \quad
		C^{ijkl} \, C_{ijkl}
	\end{equation}
	Integrating these structures with the covariant measure
	$d\Omega_d[g]\equiv d^dx\,\sqrt{g}$ gives diffeomorphism invariants.
	The two linear structures carry coefficients
	$\theta_a(\tau)$, $a=1,2$. In each quadratic term, a form factor $\varTheta_a$, $a=1, \ldots, 4$
	acts on the second perturbation. Its argument is the scalar
	Laplacian for the $\delta R$ and $\delta P$ terms and the
	covariant de Rham Laplacian for the Weyl term. The resulting
	heat trace is
	\begin{align} \label{eq:TrK_inv}
		&\Tr K(\tau) = \Tr \bar{K}(\tau) + e^{-\tau \bar{P}}\int_{S^d} d\Omega_d[g](\bn) \, \biggl[  \theta_1(\tau) \, \delta R + \theta_2(\tau) \, \delta P \nonumber \\  & \hspace{1.5em}+ \delta R \, \varTheta_1(\tau,-\Delta) \, \delta R + \delta R \, \varTheta_2(\tau,-\Delta) \, \delta P + \delta P \, \varTheta_3(\tau,-\Delta) \, \delta P + C^{ijkl} \, \varTheta_4(\tau, -\Delta_{\mathrm{dR}}) \, C_{ijkl}
		\biggr]
	\end{align}
	where each $\varTheta_a$ acts on the factor immediately to its right. In the Weyl term, $-\Delta_{\mathrm{dR}}=\delta d + d\delta$
	is the covariant de Rham Laplacian, where $d$ is the covariant exterior derivative
	and $\delta$ is its formal adjoint. They act on the Weyl tensor $C_{ijkl}$, treating its first index pair as the two-form indices. In components this reads
	\begin{equation}
		(d C)_{mijkl} = \nabla_m C_{ijkl} + \nabla_i C_{jmkl}
		+ \nabla_j C_{mikl}, \qquad
		(\delta C)_{jkl} = -\nabla^i C_{ijkl}.
	\end{equation}
	On the unit sphere, the curvature terms give
	\begin{equation} \label{eq:Delta_dR_bg}
		\bar{\Delta}_{\mathrm{dR}} = \bar{\Delta} - 2d+2.
	\end{equation}
	
	The sum should then be expanded up to quadratic order in the metric perturbation and represented in terms of its linear and quadratic perturbation orders.
	To match (\ref{eq:TrK_inv}) to the perturbative heat trace, we
	expand each invariant in the background harmonics. The scalar curvature difference
	term obtained by integrating the first scalar monomial in (\ref{eq:inv_basis}) illustrates the expansion of a local invariant
	\begin{align}
		&\int_{S^d} d\Omega_d[g](\bn) \; \delta R = \int_{S^d} d\Omega_d(\bn) \; T_{1, I} \, s^I(\bn) \nonumber\\ &\hspace{8em}+ \frac12 \biggl[ \sum_{A} \tilde{s}^I_{A} \, \varPi^{(s)}_{1,IJ} (\varLambda_A) \, \tilde{s}^J_{A} + \sum_{A}  \tilde{v}_{A} \,\varPi^{(v)}_{1} (\varLambda_A)\, \tilde{v}_{A}  +
		 \sum_{A} \tilde{t}_{A} \, \varPi^{(t)}_{1} (\varLambda_A) \, \tilde{t}_{A} \biggr]
	\end{align}
	where $s^I = (\psi, E, \delta P)$ denotes the set of scalar perturbation components, and the sums over $A$ run over the scalar, transverse-vector, and transverse-traceless tensor harmonics, respectively. The linear part is fixed by the constants
	\begin{equation}
			T_{1,\psi} = -2 d (d-1), \qquad
			T_{1,E} = T_{1,P} = 0,
	\end{equation}
	whereas the quadratic part is fixed by the eigenvalue-dependent matrices
	\begin{equation}
		\begin{aligned}
		&\varPi^{(s)}_{1}=
		2(d-1) \times \begin{pmatrix}
			(d-2)(\varLambda-2d) & (d-2)\varLambda & 0\\
			(d-2)\varLambda & (\varLambda-2d+2) \varLambda & 0\\
			0 & 0 & 0
		\end{pmatrix}, \\
		&\varPi^{(v)}_1 = 2 (d - 1)(\varLambda - d), \\
		&\varPi^{(t)}_1 =-\frac12(\varLambda - 2d + 2).
		\end{aligned}
	\end{equation}
	
	The three quadratic scalar monomials built from $\delta R$ and $\delta P$, namely
	$(\delta R)^2$, $\delta R\,\delta P$, and $(\delta P)^2$, are decomposed in the same way. The term quadratic in $\delta R$ illustrates how the form factor
	enters. Since $\delta R$ starts at first order, both factors may
	be linearized and the operator evaluated on the background. On
	a scalar harmonic labeled by the multi-index $A$, it therefore contributes the factor~$\varTheta_1(\tau,\varLambda_A)$
	\begin{equation}
		\int_{S^d} d\Omega_d[g] \, \delta R \, \varTheta_1(\tau, -\Delta) \, \delta R = \frac12 \sum_A \varTheta_1(\tau,\varLambda_A) \,\tilde{s}^I_A \, \varPi^{(s)}_{4,IJ}(\varLambda_A) \, \tilde{s}^J_A \\
	\end{equation}
	where the only non-vanishing coefficient of the $3\times3$ matrix $\varPi^{(s)}_3$ is
	\begin{equation}
		\varPi^{(s)}_{3,\psi\psi}(\varLambda)= 8(d-1)^2(\varLambda-d)^2.
	\end{equation}
	The complete list of coefficients $T_a$ and $\varPi_a$ parameterizing the remaining invariants is given in Appendix~\ref{sec:app_invs}.
		
	Summing all terms, one obtains
	\begin{equation}
	\begin{aligned}
		\Tr K(\tau) - \Tr \bar{K}(\tau) =  e^{-\tau\bar{P}} \int_{S^d} & d\Omega_d(\bn) \;   \sum_{a=1}^2  \theta_a(\tau) \, T_{a, I} \, s^I(\bn)\\ +
			\frac12 \biggl[& \sum_{A} \tilde{s}^I_{A} \, \tilde{s}^J_{A} \biggl( \sum_{a=1}^2 \theta_a(\tau) \, \varPi^{(s)}_{a,IJ} (\varLambda_A) + \sum_{a=1}^3 \varTheta_a(\tau, \varLambda_A) \, \varPi^{(s)}_{a+2,IJ} (\varLambda_A) \biggr) \\[1ex]+
			 & \sum_{A}  \tilde{v}_{A} \, \tilde{v}_{A} \; \theta_1(\tau) \, \varPi^{(v)}_{1} (\varLambda_A) \\+
			 & \sum_{A} \tilde{t}_{A} \, \tilde{t}_{A} \biggl( \theta_1(\tau) \, \varPi^{(t)}_{1} (\varLambda_A) + \varTheta_4(\tau, \varLambda_A) \, \varPi^{(t)}_{6}(\varLambda_A) \biggr) \biggr].
	\end{aligned}
	\end{equation}
	In the quadratic expansion of the Weyl term in (\ref{eq:TrK_inv}),
	commuting the derivatives in the linearized Weyl tensor through
	$\varTheta_4$ gives the rough-Laplacian argument
	$\varLambda_A+2(d-1)$. The curvature shift in (\ref{eq:Delta_dR_bg})
	absorbs this offset, so that $-\bar{\Delta}_{\mathrm{dR}}$ has eigenvalue
	$\varLambda_A=\lambda_A(\lambda_A+d-1)$ on the linearized Weyl tensor
	generated by the tensor harmonic $A$. Thus the covariant form of the
	spectral expressions is obtained by replacing $\varLambda$ with
	$-\Delta$ in the scalar form factors and with $-\Delta_{\mathrm{dR}}$
	in the Weyl form factor.
	
	Let us comment on each term in order. The first line contains the first-order contribution in metric perturbations. The remaining lines give the quadratic scalar, vector, and tensor contributions, respectively. The zeroth-order term comes only from the constant term $\Tr \bar{K}(\tau) = \Omega_d \theta(\tau)$, computed in (\ref{eq:K0_ans}).
	The linear term comes from the integrals of the scalar monomials constructed out of the first two entries in (\ref{eq:inv_basis}). The contribution of each invariant is fixed by the constant $T_{a,I}$, obtained from the linear in perturbation part of that invariant, and weighted by $\theta_a(\tau)$. These coefficients are fixed by comparing with the linear-order heat trace (\ref{eq:K1_ans})
	\begin{equation}
		\sum_{a=1}^2  \theta_a(\tau) \, T_{a, I} = T_I(\tau),
	\end{equation}	
	where the coefficients $T$ on the left-hand side are given in (\ref{eq:T_inv_coefs}), while the right-hand side is given in (\ref{eq:K1_ans_T}).	
	Finally, the quadratic part receives contributions from all diffeomorphism invariants, so the scalar, vector, and tensor parts should be equated to the second-order heat trace (\ref{eq:K2_ans}).  This gives
	\begin{subequations}
	\begin{align}
		&\sum_{a=1}^2 \theta_a(\tau) \, \varPi^{(s)}_{a,IJ} (\varLambda) + \sum_{a=1}^3 \varTheta_a(\tau, \varLambda) \, \varPi^{(s)}_{a+2,IJ}(\varLambda) = \varPi^{(s)}_{IJ}(\tau, \varLambda), \\
		&\theta_1(\tau) \, \varPi^{(v)}_{1} = \varPi^{(v)}(\tau, \varLambda), \\
		& \theta_1(\tau) \, \varPi^{(t)}_{1} (\varLambda) + \varTheta_4(\tau, \varLambda) \, \varPi^{(t)}_{6}(\varLambda) = \varPi^{(t)}(\tau, \varLambda),
	\end{align}
	\end{subequations}
	for the scalar, vector, and tensor parts, respectively. The coefficients on the left-hand side are given in (\ref{eq:Pi_inv_coefs}), whereas those on the right-hand side are listed in (\ref{eq:K2_ans_Pi_s}),~(\ref{eq:K2_ans_Pi_v}), and (\ref{eq:K2_ans_Pi_t}). 
	
	The equations above are linear and are solved directly for the coefficients $\theta_1, \theta_2$ and $\varTheta_1, \ldots, \varTheta_4$. The result for $\theta_a$ reads
	\begin{equation} \label{eq:theta_ans}
		\theta_1(\tau) = \frac{2\tau\partial_\tau \theta(\tau)}{2d(d-1)}, \qquad
		\theta_2(\tau) = -\tau \theta(\tau),
	\end{equation}
	while for $\varTheta_a$ it is given by
	\begin{equation} \label{eq:vartheta_ans}
		\begin{aligned}
			&\varTheta_1(\tau, \varLambda)=
			\frac{1}{32 (d-1)^2 (\varLambda - d)^2} \Bigl[ 
			\Bigl( 16 \tdt(\tdt+1) - 8(d-2) \tau\varLambda (\tdt+1) \\ &\hspace{14em}  + (d-2)^2 (\tau\varLambda)^2 \Bigr) \varTheta(\tau, \varLambda)  \\& \hspace{14em} + 2(d-2) \bigl(4 \tdt - (d-2) \tau\varLambda \bigr) \theta(\tau)
			\Bigr]
			\\&\hspace{4em}
			-\frac{d-2}{8 d (d-1)^2 (\varLambda - d)}	2\tdt \theta(\tau)
			,\\
			&\varTheta_2(\tau, \varLambda)=
			\frac{\tau}{4(d-1)(\varLambda-d)}
			\Bigl[
			\bigl(
			 4(\tdt+1)- (d-2)\tau\varLambda
			\bigr)\varTheta(\tau, \varLambda)
			+2(d-2) \theta(\tau)
			\Bigr],\\
			&\varTheta_3(\tau, \varLambda)=
			\frac12\tau^2 \varTheta(\tau, \varLambda),\\
			&\varTheta_4(\tau, \varLambda) = -\frac{1}{8} \frac{(d - 1)(d-2)}{(d-3)(d+1)}  \frac{\tau}{(\varLambda - d)(\varLambda + d - 2)} \Bigl[\bigl(2(\tdt+1) + \tau\varLambda\bigr) \varTheta(\tau, \varLambda) - 2 \theta(\tau) \Bigr] \\ & + \frac{1}{16} \frac{d-2}{(d-3)(d^2-1)}  \frac1{(\varLambda - d)(\varLambda + d - 2)} \Bigl[\bigl( 16 \tdt(\tdt + 1) + 8 \tau\varLambda (\tdt + 1) + (\tau\varLambda)^2 \bigr) \varTheta(\tau, \varLambda) \\ &+ 2 (4(d-2)\tdt - \tau\varLambda)\theta(\tau) \Bigr] \\& +
			\frac{d-2}{8(d-3)d(d-1)} \frac1{\varLambda + d - 2} 2\tau\partial_\tau \theta(\tau)
		\end{aligned}
	\end{equation}	
	Here $\varLambda=\lambda(\lambda+d-1)$ is the eigenvalue of $-\Delta$ on scalar harmonics. The apparent singularities at $\varLambda=d$ are 
	immaterial, since the corresponding numerators vanish there, so the coefficients are defined by continuity.
	
	There one more diffeomorphism invariant, that we omit in the previous section, namely the perturbed sphere volume $\int_{S^d}\Omega_d[g]$. The background volume $\Omega_d$ is independent of the metric
	perturbation. Including it allows the volume deformation
	$\delta\Omega_d[g]$ to be expressed in terms of the curvature
	invariants through quadratic order
	\begin{align} \label{eq:inv_volume_def}
		\delta\Omega_d[g] &\equiv \int_{S^d} d\Omega_d[g](\bn) - \int_{S^d} d\Omega_d(\bn) \nonumber\\ & =  \int_{S^d} d\Omega_d[g](\bn) \; \biggl[ -\frac{1}{2(d-1)} \delta R - \frac{d-2}{8(d-1)^2} \delta R \frac{1}{\Delta + d} \delta R \nonumber\\ &\hspace{8em} + \frac{d-2}{8(d-1)(d-3)} C^{ijkl} \frac1{\Delta_{\mathrm{dR}} - d + 2} C_{ijkl}  \biggr]
	\end{align}
	The $\theta_1$ term and the last terms in $\varTheta_1$ and
	$\varTheta_4$ combine into
	$-2(d-1)\theta_1(\tau)\,\delta\Omega_d[g]$. The identity therefore
	allows these contributions to be absorbed into the volume difference term.
	
\subsection{Conformal coupling} \label{sec:heat_trace_conformal}
	
	For a conformally coupled scalar, the operator has the form $F^{\mathrm{c}} = -\Delta + P^{\mathrm{c}}$ with
	\begin{equation}
		P^{\mathrm{c}} = \xi R, \qquad \xi = \frac14 \frac{d-2}{d-1}.
	\end{equation}
	On the unit sphere, $\bar{P}^{\mathrm{c}}=\xi\bar R=\frac14 d(d-2)$.
	Substituting $\delta P=\xi\,\delta R$ into (\ref{eq:TrK_inv})
	combines the scalar terms and gives
	\begin{align} \label{eq:TrK_Weyl}
		&\Tr K^{\mathrm{c}}(\tau) - \Tr \bar{K}^{\mathrm{c}}(\tau) \nonumber \\ &\hspace{3em}= e^{-\frac14 d(d-2) \tau}\int_{S^d} d\Omega_d[g](\bn) \, \biggl[   \theta_R^{\mathrm{c}}(\tau) \, \delta R + \delta R \, \varTheta_{R^2}^{\mathrm{c}}(\tau,-\Delta) \, \delta R + C_{ijkl} \, \varTheta_{C^2}^{\mathrm{c}}(\tau, -\Delta_{\mathrm{dR}}) \, C^{ijkl}
		\biggr]
	\end{align}
	The conformal coefficients follow by collecting terms with the same
	curvature structure
	\begin{equation} \label{eq:TrK_Weyl_thetas}
		\begin{aligned}
			&\theta_{R}^{\mathrm{c}}(\tau) = \theta_1(\tau) + \xi \theta_2(\tau),\\
			&\varTheta_{R^2}^{\mathrm{c}}(\tau, -\Delta) = \varTheta_1(\tau,-\Delta) + \xi\varTheta_2(\tau,-\Delta) + \xi^2\varTheta_3(\tau,-\Delta), \\
			&\varTheta_{C^2}^{\mathrm{c}}(\tau, -\Delta_{\mathrm{dR}}) = \varTheta_4(\tau, -\Delta_{\mathrm{dR}}).
		\end{aligned}
	\end{equation}
	
	The Weyl invariance of the theory implies the following transformation law. Defining the infinitesimal Weyl transformation of the metric as
	\begin{equation}
		\delta_\sigma g_{ij} = 2\sigma \, g_{ij}
	\end{equation}
	with a coordinate dependent transformation parameter $\sigma$, the Weyl transformation of the heat trace has the form
	\begin{equation} \label{eq:TrK_Weyl_tr}
		\delta_\sigma\! \Tr K^{\mathrm{c}}(\tau) = -2\tau \partial_\tau \! \Tr \bigl(\sigma \, e^{-\tau F^{\mathrm{c}}}\bigr).
	\end{equation} 
	This particularly means that the Weyl transformation of the naive unregularized effective action becomes a total derivative
	\begin{equation}
		\delta_\sigma W^{\mathrm{c}}[g] = - \frac12 \int_0^\infty \frac{d\tau}{\tau} \, \delta_\sigma\! \Tr K^{\mathrm{c}}(\tau) = \int_0^\infty d\tau \,\partial_\tau \!\Tr \bigl(\sigma \, e^{-\tau F^{\mathrm{c}}}\bigr).
	\end{equation}
	This particularly implies that the Weyl anomaly can only come from the regularization, which is needed in even dimensions.
	
	We now verify (\ref{eq:TrK_Weyl_tr}) using the invariant expansion.
	The infinitesimal Weyl variation of the Ricci scalar is
	\begin{equation}
		\delta_\sigma R = -2\bigl(\bar{R} + (d-1)\Delta + \delta R\bigr)\sigma
	\end{equation}
	We retain terms of order $\sigma$ and $h\sigma$. Since the
	background Weyl tensor vanishes and its Weyl variation is
	homogeneous, the Weyl term first varies at order $h^2\sigma$.
	The variation through order $h\sigma$ therefore takes the form
	\begin{equation}
		\delta_\sigma\! \Tr K^{\mathrm{c}}(\tau) = \int_{S^d} d\Omega_d[g](\bn) \, \Bigl[
		\tilde{\theta}(\tau) + \delta R \, \tilde{\varTheta}(\tau, -\Delta)
		\Bigr] \sigma,
	\end{equation}	
	where the coefficients are the total derivatives, as implied by (\ref{eq:TrK_Weyl_tr})
	\begin{equation}
	\begin{aligned}
		\tilde{\theta}(\tau) &= - 2 d (d-1) e^{-\frac14 d(d-2) \tau} \theta_{R}^{\mathrm{c}}(\tau) = \tdt \bigl(-2 e^{-\frac14 d(d-2) \tau} \theta(\tau)\bigr), \\[1ex]
		\tilde{\varTheta}(\tau, -\Delta) &= e^{-\frac14 d(d-2) \tau} \bigl((d-2) \theta_{R}^{\mathrm{c}}(\tau) - 4(d-1)(\Delta + d) \varTheta_{R^2}^{\mathrm{c}}(\tau, -\Delta) \bigr) \\ & =
		\tdt \Bigl( \frac{e^{-\frac14 d(d-2) \tau}}{2(d-1)(\Delta+d)} \Bigl[ -4(\tdt + 1) \varTheta(\tau, -\Delta) + (d-2)\bigl(d \tau \varTheta(\tau, -\Delta) - 2\theta(\tau)\bigr)\Bigr]\Bigr)
	\end{aligned}
	\end{equation}
	These identities particularly mean the both $\delta R$ and $\delta R^2$ terms of the conformal heat trace (\ref{eq:TrK_Weyl}) contribute the heat entire heat trace only through its total derivative. As a consequence, these parts disappear from the effective action in odd dimensions, and the only non-trivial contribution comes from the Weyl-squared term. Specifically the conformal heat trace takes the form
	\begin{align}
		&\Tr K^{\mathrm{c}}(\tau) = \Tr \bar{K}^{\mathrm{c}}(\tau) +  e^{-\frac14 d(d-2) \tau} \!\int_{S^d} d\Omega_d[g](\bn) \, C^{ijkl} \, \varTheta_{C^2}^{\mathrm{c}}(\tau, -\Delta_{\mathrm{dR}}) \, C_{ijkl} \nonumber\\& \hspace{7em} + \tdt \biggl[ e^{-\frac14 d(d-2) \tau} \int_{S^d} d\Omega_d[g](\bn) \, \Bigl( \check{\theta}_{R}^{\mathrm{c}}(\tau) \delta R + \delta R \, \check{\varTheta}_{R^2}^{\mathrm{c}}(\tau, -\Delta) \, \delta R \biggr],
	\end{align}
	where the total derivative terms are defined by the coefficients
	\begin{equation}
		\begin{aligned}
			&\check{\theta}_{R}^{\mathrm{c}}(\tau) = \frac{1}{d (d-1)} \theta(\tau), \\[1ex]
			&\check{\varTheta}_{R^2}^{\mathrm{c}}(\tau, -\Delta)  = \frac{d-2}{4d (d-1)^2(\Delta + d)} \theta(\tau) \\ &  \hspace{5.2em} + 
			\frac{1}{8(d-1)^2(\Delta+d)^2} \Bigl[ 4(\tdt + 1) \varTheta(\tau, -\Delta) - (d-2)\bigl(d \tau \varTheta(\tau, -\Delta) - 2\theta(\tau)\bigr)\Bigr].
		\end{aligned}
	\end{equation}
	
	In three dimensions the Weyl tensor vanishes identically, whereas the symmetric transverse traceless tensor sector of the heat trace is still present. The natural alternative to the Weyl tensor, allowing to obtain the covariant form of this sector is the Cotton tensor
	\begin{equation}
		C_{ijk} = \nabla_i S_{jk}  
		-\nabla_j S_{ik},
		\qquad S_{jk}  =  R_{jk}  -\frac14 g_{jk} R 
	\end{equation}
	where $S_{ij}$ is called the Schouten tensor.
	The corresponding quadratic invariant has the form
	\begin{equation}  \label{eq:Cotton_harmonic}
		\int_{S^3}d\Omega_3[g] \;
		C^{ijk} \, f(-\Delta_{\mathrm{dR}}-1) \, C_{ijk}
		=
		\frac12\sum_A \tilde{t}_A \tilde{t}_A\,
		\varLambda_A^2(\varLambda_A+1)\,f(\varLambda_A),
	\end{equation}
	truncating at quadratic order in metric perturbation, where we artificially shift the argument of the form factor $f$ on the r.h.s.\ to get rid of it on the l.h.s.
	
	The scalar terms retain their total-derivative form at $d=3$. The Weyl term in the preceding heat-trace decomposition is
	replaced by
	\begin{equation} \label{eq:TrK_Cotton}
		\int_{S^3}d\Omega_3[g] \;
		C^{ijk}\, \varTheta_{\mathrm{Cott}^2}^{\mathrm{c}}(\tau,-\Delta_{\mathrm{dR}}-1)\,
		C_{ijk}.
	\end{equation}
	To determine its coefficient, we match the tensor sector of the
	heat trace. Although $\delta R$ vanishes at linear order for a
	transverse-traceless perturbation, the term
	$\theta_R^{\mathrm{c}}\delta R$ contributes at quadratic order.
	Subtracting this contribution from \eqref{eq:K2_ans_Pi_t} and
	using \eqref{eq:Cotton_harmonic}, we obtain
	\begin{align}
		\varTheta_{\mathrm{Cott}^2}^{\mathrm{c}}(\tau,\varLambda)
		&= \frac2{\varLambda} \lim_{d\to 3} (d-3) \varTheta_{C^2}^{\mathrm{c}}(\tau,\varLambda).
	\end{align}
	
	This completes the covariant expansion of the conformal heat trace
	through quadratic order in the metric perturbation. The	scalar curvature terms form a total derivative under the proper time integral, while the tensor term is quadratic in the Weyl tensor for	$d\ge4$ and in the Cotton tensor for $d=3$. In
	Sec.~\ref{sec:effective_action}, we use this decomposition to obtain
	the one-loop effective action.
	
	
\newpage
\section{Effective action} \label{sec:effective_action}

We now employ the results of the preceding section to calculate the zeta-regularized effective action (\ref{eq:eff_act}). We assume that the background operator is positive, so that the proper-time integrals converge at the upper limit.

Substituting the invariant representation of the heat trace (\ref{eq:TrK_inv}) into the expression (\ref{eq:eff_act}) for zeta regularization and restoring the factor $e^{-\tau\bar{P}}$ accounting for the background potential, we introduce the effective action form factors
\begin{align} \label{eq:ff_ea}
	\phi_a(\bar{P}) &=  \lim_{s\to 0} \frac{\partial}{\partial s} \frac{\mu^{2s}}{\Gamma(s)}\int_0^\infty d\tau \, \tau^{s-1} e^{-\tau \bar{P}} \theta_a(\tau), \\
	\varPhi_a(\varLambda, \bar{P}) &= \lim_{s\to 0} \frac{\partial}{\partial s} \frac{\mu^{2s}}{\Gamma(s)}\int_0^\infty d\tau \, \tau^{s-1} e^{-\tau \bar{P}} \varTheta_a(\tau, \varLambda).
\end{align}
In terms of these form factors, the effective action up to quadratic order in the perturbations takes the form
\begin{align}
	&W = \bar{W} -\frac12\int_{S^d} d\Omega_d[g](\bn) \, \biggl[ \phi_1 \, \delta R + \phi_2 \, \delta P \nonumber \\  
	& \hspace{6em} + \delta R \, \varPhi_1(-\Delta) \, \delta R + \delta R \, \varPhi_2(-\Delta) \, \delta P + \delta P \, \varPhi_3(-\Delta) \, \delta P + C^{ijkl} \, \varPhi_4(-\Delta_{\mathrm{dR}}) \, C_{ijkl}
	\biggr],
\end{align}
where we omit the dependence of the form factors on $\bar{P}$, and the operator arguments of $\varPhi_a$ are understood in the same sense as those of the corresponding heat trace form factors in (\ref{eq:TrK_inv}).

As shown in the preceding section, all heat trace form factors $\theta_a$ and $\varTheta_a$ can be expressed in terms of the two basic functions $\theta(\tau)$ and $\varTheta(\tau,\varLambda)$ and their proper-time derivatives. Our task is to obtain a similar representation for the effective action form factors. For this purpose, we introduce the fundamental form factors
\begin{subequations}
	\begin{align}
		&\varPhi^{(p)}(\varLambda, \bar{P}) = \lim_{s\to 0} \frac{\partial}{\partial s} \frac{\mu^{2s}}{\Gamma(s)} \int_0^\infty d\tau \, \tau^{s+p-1} e^{-\tau \bar{P}} \, \varTheta(\tau, \varLambda), \\
		&\varPsi^{(p)}(\varLambda,\bar{P}) = \lim_{s\to 0} \frac{\mu^{2s}}{\Gamma(s)} \int_0^\infty d\tau \, \tau^{s+p-1} e^{-\tau \bar{P}} \, \varTheta(\tau,\varLambda) = \frac{\partial}{\partial \ln\mu^2} \varPhi^{(p)}(\varLambda,\bar{P}), \\
		&\phi^{(p)}(\bar{P}) = \lim_{s\to 0} \frac{\partial}{\partial s} \frac{\mu^{2s}}{\Gamma(s)} \int_0^\infty d\tau \, \tau^{s+p-1} e^{-\tau \bar{P}} \, \theta(\tau), \\
		&\psi^{(p)}(\bar{P}) = \lim_{s\to 0} \frac{\mu^{2s}}{\Gamma(s)} \int_0^\infty d\tau \, \tau^{s+p-1} e^{-\tau \bar{P}} \, \theta(\tau) = \frac{\partial}{\partial \ln\mu^2} \phi^{(p)}(\bar{P}).
	\end{align}
\end{subequations}
The functions $\phi^{(p)}$ and $\varPhi^{(p)}$ arise from the single and double spectral sums $\theta(\tau)$ and $\varTheta(\tau, \varLambda)$, respectively, whereas $\psi^{(p)}$ and $\varPsi^{(p)}$ have the meaning of their finite renormalization. In particular, in view of (\ref{eq:K0_ans}), the background effective action is given by
\begin{equation}
	\bar{W} = -\frac12 \Omega_d \, \phi^{(0)}(\bar{P}).
\end{equation}

Differentiating the fundamental form factors with respect to the background potential, we obtain the recurrence relations
\begin{equation}
	\partial_{\bar{P}}\phi^{(p)}=-\phi^{(p+1)}, \qquad
	\partial_{\bar{P}}\varPhi^{(p)}=-\varPhi^{(p+1)}.
\end{equation}
The same relations hold for $\psi^{(p)}$ and $\varPsi^{(p)}$.
Furthermore, at vanishing external harmonic number $\lambda=0$, the double spectral sum reduces to the single one, namely $\varTheta(\tau,0)=\theta(\tau)$, as shown in Appendix~\ref{sec:hk_ff}. Consequently,
\begin{equation}
	\varPhi^{(p)}(0,\bar{P})=\phi^{(p)}(\bar{P}), \qquad
	\varPsi^{(p)}(0,\bar{P})=\psi^{(p)}(\bar{P}).
\end{equation}
Thus, the fundamental form factors associated with the single spectral sum can also be regarded as the zero external $\varLambda$ values of those associated with the double sum. Therefore, single fundamental form-factor $\varPhi^{(p)}(\varLambda, \bar{P})$ allows to express the remaining ones.

To reduce the effective action form factors (\ref{eq:ff_ea}) to the fundamental ones, it is convenient to represent the heat trace form factors (\ref{eq:theta_ans}) and (\ref{eq:vartheta_ans}) obtained in the preceding section as
\begin{subequations}
	\begin{align}
		&\theta_a(\tau) =  \tau \, d_a(\partial_\tau) \, \theta(\tau), \\
		&\varTheta_a(\tau, \varLambda) =  \tau \, C_a(\varLambda, \partial_\tau) \bigl( \tau \varTheta(\tau, \varLambda)\bigr) + \tau \, D_a(\varLambda, \partial_\tau) \, \theta(\tau),
	\end{align}
\end{subequations}
where $d_a$, $C_a$, and $D_a$ are polynomials in $\partial_\tau$. In particular, $C_a$ acts on the entire product $\tau\varTheta(\tau,\varLambda)$. The explicit expressions for these polynomials read
\begin{equation}
	\begin{aligned}
		&d_1 = \frac{1}{d(d-1)} \, \partial_\tau, \qquad d_2 = -1, \\
		&C_1(\varLambda, \partial_\tau) = \frac{1}{32} \frac1{(d-1)^2(\varLambda-d)^2} \bigl( (d-2)\varLambda - 4 \partial_\tau \bigr)^2,	\\
		&C_2(\varLambda, \partial_\tau) = -\frac{1}{4} \frac1{(d-1)(\varLambda-d)} \bigl( (d-2)\varLambda - 4 \partial_\tau \bigr), \\
		&C_3(\varLambda, \partial_\tau) = \frac12, \\
		&C_4(\varLambda, \partial_\tau) = \frac1{16} \frac{d-2}{(d-3)(d^2-1)} \frac1{(\varLambda-d)(\varLambda + d - 2)} \Bigl[ (\varLambda + 4\partial_\tau)^2 - 2 (d-1)^2 (\varLambda + 2\partial_\tau) \Bigr], \\
		&D_1(\varLambda, \partial_\tau) = -\frac1{16} \frac{d-2}{d(d-1)^2}\frac1{(\varLambda - d)^2} \Bigl[4 \varLambda \partial_\tau +  d \bigl((d-2)\varLambda - 8\partial_\tau \bigr)\Bigr],\\
		&D_2(\varLambda, \partial_\tau) = \frac12 \frac{d-2}{(d-1)(\varLambda - d)},\\
		&D_3(\varLambda, \partial_\tau) = 0, \\
		&D_4(\varLambda, \partial_\tau) = \frac18 \frac{d-2}{(d-3)d(d^2-1)} \frac1{(\varLambda-d)(\varLambda+d-2)} \Bigl[
		2(d+1) \varLambda \, \partial_\tau - d \bigl(\varLambda - 2(d-5)\partial_\tau\bigr) + 2 d(d-1)^2
		\Bigr].
	\end{aligned}
\end{equation}
Substituting this representation into (\ref{eq:ff_ea}), we eliminate the proper-time derivatives acting on $\theta$ and $\varTheta$ by integration by parts. For a polynomial $c(\partial_\tau)$, we employ the identity
\begin{align}
	&\int_0^\infty d\tau \, \tau^{s} \, e^{-\tau \bar{P}} \, c(\partial_\tau) \, f(\tau)  =  \int_0^\infty d\tau \, \tau^{s} \, e^{-\tau \bar{P}} \, f(\tau)  \, \bigl[ \tau^{-s} c(-\partial_\tau+\bar{P}) \tau^{s} \bigr],
\end{align}
where the boundary terms vanish in the domain of convergence of the proper-time integrals. Since we are interested in the first derivative with respect to $s$ at $s=0$, it is sufficient to retain the first two terms in the expansion
\begin{equation}
	\tau^{-s} c(-\partial_\tau+\bar{P}) \tau^{s} = c(\bar{P}) - s \sum_{k=1}^{\deg c} \frac{\tau^{-k}}{k} \,  \partial_{\bar{P}}^{k} \, c(\bar{P}) + \mathcal{O}(s^2).
\end{equation}
Indeed, the normalized Mellin transforms entering the definitions of the fundamental form factors are regular at $s=0$, so that the terms of order $s^2$ and higher do not contribute to the effective action.

Applying this identity to $f(\tau)=\theta(\tau)$ and $f(\tau)=\tau\varTheta(\tau,\varLambda)$, and taking into account that $C_a(\varLambda,\partial_\tau)$ are polynomials of degree at most two, whereas $d_a(\partial_\tau)$ and $D_a(\varLambda,\partial_\tau)$ are of degree at most one, we obtain
\begin{align}
	&\phi_a(\bar{P}) 
	= d_a(\bar{P}) \, \phi^{(1)}(\bar{P}) -  d'_{a}(\bar{P}) \,  \psi^{(0)}(\bar{P}), \\
	&\varPhi_a(\varLambda, \bar{P}) = C_a(\varLambda, \bar{P}) \, \varPhi^{(2)}(\varLambda, \bar{P}) - C'_a(\varLambda, \bar{P}) \, \varPsi^{(1)}(\varLambda, \bar{P}) - \frac12 C''_a(\varLambda, \bar{P}) \, \varPsi^{(0)}(\varLambda, \bar{P}) \nonumber\\ 
	& \hspace{4em}+ D_a(\varLambda, \bar{P}) \, \phi^{(1)}(\bar{P}) - D'_a(\varLambda, \bar{P}) \, \psi^{(0)}(\bar{P}),
\end{align}
where primes denote derivatives with respect to $\bar{P}$.

Substitution of the explicit expressions for $d_a$ yields the coefficients of the linear invariants,
\begin{equation}
	\phi_1(\bar{P}) =
	\frac{1}{d(d-1)} \bigl(\bar{P}\,\phi^{(1)}(\bar{P})-\psi^{(0)}(\bar{P})\bigr),
	\qquad
	\phi_2(\bar{P}) = -\phi^{(1)}(\bar{P}).
\end{equation}
Similarly, substituting the polynomials $C_a$ and $D_a$, we obtain the form factors associated with the quadratic invariants,
\begin{equation}
	\begin{aligned}
		&\varPhi_1(\varLambda,\bar{P}) =
		\frac{1}{32(d-1)^2(\varLambda-d)^2}
		\Bigl[\bigl((d-2)\varLambda-4\bar{P}\bigr)^2
		\varPhi^{(2)} + 8\bigl((d-2)\varLambda-4\bar{P}\bigr)
		\varPsi^{(1)} - 16\varPsi^{(0)} \Bigr]
		\\
		&\hspace{5em}
		-\frac{d-2}{16d(d-1)^2(\varLambda-d)^2}
		\Bigl[ \bigl( 4(\varLambda-2d) \bar{P} + d(d-2)\varLambda\bigr) \phi^{(1)} - 4(\varLambda-2d) \psi^{(0)}
		\Bigr],
		\\
		&\varPhi_2(\varLambda,\bar{P}) =
		\frac{1}{4(d-1)(\varLambda-d)}
		\Bigl[
		-\bigl((d-2)\varLambda-4\bar{P}\bigr) \varPhi^{(2)} -4\varPsi^{(1)} + 2(d-2)\phi^{(1)}
		\Bigr],
		\\
		&\varPhi_3(\varLambda,\bar{P}) =
		\frac12\varPhi^{(2)},
		\\
		&\varPhi_4(\varLambda,\bar{P}) =
		\frac{1}{16} \frac{d-2}{(d-3)(d^2-1)} \frac{1}{(\varLambda-d)(\varLambda+d-2)}
		\\
		&\hspace{4em}\times
		\Bigl[
		\bigl((\varLambda+4\bar{P})^2 - 2(d-1)^2(\varLambda+2\bar{P})\bigr) \varPhi^{(2)} -
		4\bigl(2(\varLambda+4\bar{P})-(d-1)^2\bigr) \varPsi^{(1)} - 16\varPsi^{(0)}
		\Bigr]
		\\
		&\hspace{5em}
		+ \frac18 \frac{d-2}{(d-3)d(d^2-1)} \frac{1}{(\varLambda-d)(\varLambda+d-2)}
		\\
		&\hspace{4em}\times
		\Bigl[ \bigl(2(d+1)\varLambda\bar{P} - d(\varLambda-2(d-5)\bar{P}) + 2d(d-1)^2\bigr)\phi^{(1)}  - 2\bigl((d+1)\varLambda+d(d-5)\bigr)\psi^{(0)}
		\Bigr],
	\end{aligned}
\end{equation}
where, for brevity, we have omitted the arguments of the fundamental form factors on the r.h.s.

\subsection{Odd spheres} \label{sec:effective_action_odd}

Thus, the calculation of the effective action up to quadratic order
in the perturbations reduces to that of the six fundamental form
factors $\phi^{(0)}$, $\phi^{(1)}$, $\varPhi^{(2)}$, $\psi^{(0)}$,
$\varPsi^{(0)}$, and $\varPsi^{(1)}$. On odd-dimensional spheres
$S^{2\alpha+1}$, with integer $\alpha\ge 1$, the absence of
logarithmic ultraviolet divergences implies that $\psi^{(p)}=0$
and $\varPsi^{(p)}=0$ for integer $p$, so that only the three
scale-independent form factors $\phi^{(0)}$, $\phi^{(1)}$, and
$\varPhi^{(2)}$ are required.

The calculation of these form factors is based on the polynomial
representations of the spectral sums $\theta(\tau)$ and
$\varTheta(\tau,\varLambda)$ derived in
Appendix~\ref{sec:hk_ff}. They read
\begin{align}
	\theta(\tau)
	&=
	e^{\alpha^2\tau}
	\sum_{n\in\mathbb{Z}}
	Q^{(\alpha)}(n^2)\,e^{-\tau n^2},
	\\
	\varTheta(\tau,\varLambda)
	&=
	e^{\alpha^2\tau}
	\sum_{r=-\lambda/2}^{\lambda/2}
	\sum_{n\in\lambda/2+\mathbb{Z}}
	Q_\lambda^{(\alpha)}(n^2+r^2,r^2)
	\int_0^1 dx\,
	e^{-\tau[(1-x)(n+r)^2+x(n-r)^2]}.
\end{align}
The polynomial entering the double spectral sum is
\begin{equation}
	Q^{(\alpha)}_\lambda(z,r^2)
	=
	\frac{1}{2\Omega_{2\alpha+1}}
	\frac{\Gamma(\lambda+1)}
	{\alpha\Gamma^2(\alpha)\Gamma(\lambda+2\alpha)}
	(z-2r^2)
	\prod_{j=1}^{\alpha-1}
	\Bigl[z-r^2-\Bigl(\frac{\lambda}{2}+j\Bigr)^{\!2\,}\Bigr]
	\Bigl[\Bigl(\frac{\lambda}{2}+j\Bigr)^{\!2\,}-r^2\Bigr],
	\label{eq:Q_polynomial}
\end{equation}
and its particular case corresponding to the single spectral sum, has the from
\begin{equation}
	Q^{(\alpha)}(z)
	=Q^{(\alpha)}_0(z,0)
	=\frac{1}{\Omega_{2\alpha+1}(2\alpha)!}
	\prod_{j=0}^{\alpha-1}(z-j^2).
\end{equation}
Employing these polynomial representations, in
Appendix~\ref{sec:app_ea_ff} we obtain
\begin{align}
	\phi^{(0)}(\bar{P})
	&=
	2\pi\sum_{k=0}^{2\alpha}
	\Bigl[
	(-)^{k+1}\frac{M^{k+1}}{(k+1)!}
	+\frac{2}{(2\pi)^{k+1}}\Li_{k+1}(e^{-2\pi M})
	\Bigr]
	\partial_M^k Q^{(\alpha)}(-M^2),
	\\
	\phi^{(1)}(\bar{P})	&=
	\frac{\pi}{M} \coth(\pi M) \, Q^{(\alpha)}(-M^2),
	\\
	\varPhi^{(2)}(\varLambda,\bar{P}) &=
	-\frac{\pi^2}{2M^2} Q_\lambda^{(\alpha)}(-M^2,0) \nonumber\\
	&\hspace{-2em}	+\frac{\pi}{2M}\coth(\pi M)
	\biggl[
	\varSigma_\lambda^{(\alpha)}(M^2)
	+\frac{1}{iM} Q_\lambda^{(\alpha)}(-M^2,0)
	\Bigl(
	\psi\bigl(\tfrac{\lambda}{2}+1+iM\bigr)
	-\psi\bigl(\tfrac{\lambda}{2}+1-iM\bigr) \Bigr)
	\biggr],
\end{align}
where $M^2=\bar{P}-\alpha^2$, $\varLambda=\lambda(\lambda+2\alpha)$,
and $\psi$ is the digamma function. The contribution
$\varSigma_\lambda^{(\alpha)}(M^2)$ is given by a polynomial quotient
\begin{equation}
	\varSigma_\lambda^{(\alpha)}(M^2)
	=	\sum_{r=-\lambda/2}^{\lambda/2}\sum_{\pm}
	\frac{Q_\lambda^{(\alpha)}\bigl(r^2+(r\pm iM)^2,r^2\bigr)
		+Q_\lambda^{(\alpha)}(-M^2,0)}{2r(r\pm iM)}.
\end{equation}
where the division is exact, i.e.\ the summand is a polynomial in $r^2$.
The $r$-sum runs over integers for even $\lambda$ and
half-integers for odd $\lambda$. For even $\lambda$, the $r=0$ term in $\varSigma_\lambda^{(\alpha)}$ is understood as the limit $r\to 0$ after summing over the two signs. The expressions above are initially obtained for $M>0$ and extended by analytic continuation to arbitrary $\bar{P}>0$.

Equation~\eqref{eq:Q_polynomial} gives a product representation for $Q_\lambda^{(\alpha)}(-M^2,0)$ at arbitrary $\alpha$.
We have found no comparably compact explicit formula in $\lambda$ for $\varSigma_\lambda^{(\alpha)}(M^2)$, so we list both quantities
explicitly for $S^3$, $S^5$, and $S^7$

\paragraph{$S^3$ ($\alpha=1$).}
\begin{align}
	\varSigma_\lambda^{(1)}(M^2)&=0,
	&
	Q_\lambda^{(1)}(-M^2,0)
	&=-\frac{M^2}{4\pi^2(\lambda+1)}.
\end{align}

\paragraph{$S^5$ ($\alpha=2$).}
\begin{subequations}
\begin{align}
	\varSigma_\lambda^{(2)}(M^2)
	&=-\frac{M^2(\lambda+4)}{16\pi^3(\lambda+3)},
	\\
	Q_\lambda^{(2)}(-M^2,0)	&=
	\frac{M^2(\lambda+2)}
	{16\pi^3(\lambda+1)(\lambda+3)}
	\Bigl[M^2+\Bigl(\frac{\lambda}{2}+1\Bigr)^{\!2\,}\Bigr].
\end{align}
\end{subequations}

\paragraph{$S^7$ ($\alpha=3$).}
\begin{subequations}
\begin{align}
	\varSigma_\lambda^{(3)}(M^2) &=
	\frac{M^2(\lambda+6)}{1536\pi^4(\lambda+3)(\lambda+5)}
	\Bigl[
	3\lambda^3 + 30\lambda^2 + 116\lambda + 160
	+ 4(5\lambda+16)M^2	\Bigr],
	\\
	Q_\lambda^{(3)}(-M^2,0)	&= 	-\frac{M^2(\lambda+2)(\lambda+4)}
	{128\pi^4(\lambda+1)(\lambda+3)(\lambda+5)}
	\Bigl[M^2+\Bigl(\frac{\lambda}{2} + 1\Bigr)^{\!2\,}\Bigr]
	\Bigl[M^2+\Bigl(\frac{\lambda}{2} + 2\Bigr)^{\!2\,}\Bigr].
\end{align}
\end{subequations}

\subsection{Conformal effective action on odd spheres} \label{sec:effective_action_conformal}

For the conformally coupled scalar, $P^{\mathrm{c}}=\xi R$ and $\delta P=\xi\,  \delta R$. On the unit sphere $S^{2\alpha+1}$, the background potential and the corresponding value of $M^2$ are
\begin{equation}
	\bar P^{\mathrm{c}}
	=\frac14 d(d-2)=\alpha^2-\frac14,
	\qquad M^2=-\frac14.
\end{equation}
The form factors of the preceding subsection can therefore be valuated at $M=i/2$ by analytic continuation.

As shown in the conformal heat trace expansion \eqref{eq:TrK_Weyl}, the terms linear and quadratic in $\delta R$ combine into a proper time total derivative and are eliminated within the zeta regularization in odd dimensions. Thus the terms involving $\delta R$ vanish in the effective action, and the quadratic correction depends only on the transverse traceless metric perturbation.

The conformal values of the fundamental form factors are obtained in Appendix~\ref{sec:app_ea_ff}. In the representations of $\phi^{(1)}$ and $\varPhi^{(2)}$ given above, the terms proportional to $\coth(\pi M)$ vanish at $M = i/2$. This gives
\begin{align}
	\phi^{(1)}(\bar P^{\mathrm{c}})&=0,
	\\
	\varPhi^{(2)}(\varLambda,\bar P^{\mathrm{c}})
	&=
	\frac{(-)^{\alpha-1}}{8(16\pi)^{\alpha-1}(\alpha-1)!}\,
	\frac{1}{\sqrt{\varLambda+\alpha^2}}
	\prod_{k=0}^{\alpha-2} 	\bigl(\varLambda+\alpha^2-k^2\bigr).
\end{align}
For $\alpha=1$, corresponding to $S^3$, the product is empty. The background action remains $\bar W^{\mathrm{c}}=-\frac12\Omega_d\phi^{(0)}(\bar P^{\mathrm{c}})$.
Since the background operator is positive, its effective action is real. Taking the real part of the expression for $\phi^{(0)}$ at
$M=i/2$ leaves only the even derivatives in the polylogarithmic part,
\begin{equation}
	\phi^{(0)}(\bar P^{\mathrm{c}})
	=
	4\pi\sum_{k=0}^{\alpha}
	\frac{\Li_{2k+1}(-1)}{(2\pi)^{2k+1}}
	\left.
	\partial_M^{2k}Q^{(\alpha)}(-M^2)
	\right|_{M=i/2}.
\end{equation}
Here $\Li_1(-1)=-\ln 2$, while for $k\ge 1$ one has $\Li_{2k+1}(-1)=-(1-2^{-2k})\zeta(2k+1)$.

For odd $d\ge 5$, the quadratic correction can be written in terms of the Weyl tensor. Substituting $\bar P^{\mathrm{c}}$ into $\varPhi_4$, the polynomial multiplying $\varPhi^{(2)}$ reduces to $(\varLambda-d)(\varLambda+d-2)$ and cancels the corresponding denominator. The effective action then reads
\begin{align}
	&W^{\mathrm{c}} = \bar W^{\mathrm{c}}
	-\frac12\int_{S^d}d\Omega_d[g]\,
	C^{ijkl}\,
	\varPhi_4(-\Delta_{\mathrm{dR}},\bar P^{\mathrm{c}})\,
	C_{ijkl}
	+\mathcal O(h^3),
	\\
	&\varPhi_4(\varLambda,\bar P^{\mathrm{c}}) = 	\frac{d-2}{16(d-3)(d^2-1)}\,
	\varPhi^{(2)}(\varLambda,\bar P^{\mathrm{c}}).
\end{align}

On $S^3$, the quadratic correction is obtained by integrating the Cotton term (\ref{eq:TrK_Cotton}) in proper time. The terms involving $\theta$ reduce by integration by parts to multiples of $\phi^{(1)}(\bar P^{\mathrm{c}})$ and vanish. Using the tensor sum reduction of Appendix~\ref{sec:app_ff_red}, the remaining contribution gives
\begin{equation}
	\varPhi_{\mathrm{Cott}^2}^{\mathrm{c}}
	(\varLambda,\bar P^{\mathrm{c}})
	=
	\frac{1}{64\varLambda}\,
	\varPhi^{(2)}(\varLambda,\bar P^{\mathrm{c}})
	=
	\frac{1}{512\varLambda\sqrt{\varLambda+1}}.
\end{equation}
Thus the effective action on the perturbed three-sphere reads
\begin{equation}
	W^{\mathrm{c}}
	=
	\bar W^{\mathrm{c}}
	-\frac{1}{1024}\int_{S^3}d\Omega_3[g]\,
	C^{ijk}\,
	\frac{1}{(-\Delta_{\mathrm{dR}}-1)
		\sqrt{-\Delta_{\mathrm{dR}}}}\,
	C_{ijk},
\end{equation}
up to $\mathcal O(h^3)$, where $\bar W^{\mathrm{c}}=\tfrac18\ln 2-\tfrac{3\zeta(3)}{16\pi^2}$.

\section{Discussion} \label{sec:discussion}

We have studied the heat trace and the one-loop effective action of the scalar operator $F=-\Delta+P$ on a perturbed round sphere. We worked to quadratic order in the metric perturbation and in the deviation of the potential from its constant background value. The aim was to express the results in a generally covariant form and to determine the form factors of the resulting curvature structures.

We expanded the perturbations in spherical harmonics and used Laplacian eigenspace projectors to calculate the coupling invariants needed in the vector and tensor sectors. These invariants enter as weights in the spectral sums for the perturbative heat trace. We then matched the harmonic expansion to covariant curvature structures and obtained the effective action from the zeta-regularized Mellin transform of the heat trace.
The heat-trace form factors reduce to two basic spectral sums and their proper-time derivatives. This reduction applies in both odd and even dimensions. On odd spheres, we obtained explicit expressions for the fundamental effective-action form factors in terms of polynomials, polylogarithms, and digamma functions. The absence of logarithmic ultraviolet terms makes the effective action independent of the renormalization scale.

At conformal coupling, the scalar-curvature terms in the heat trace combine into a proper-time total derivative and drop out of the effective action in odd dimensions. The quadratic action then depends only on the transverse-traceless metric perturbation. It can be written in terms of the Weyl tensor for odd $d\geq5$ and the Cotton tensor for $d=3$. In the harmonic basis, the result agrees to the result of \cite{Parmentier:2026aqh,Osborn:1993cr}.

A first direction for future work is the explicit evaluation of the
effective action form factors on even-dimensional spheres. The heat trace representation obtained here provides a starting point, but the spectral sums and the logarithmic ultraviolet terms require a separate treatment. A second direction is to extend the calculation to products of two symmetric spaces. Examples include the Euclidean Nariai backgrounds considered in \cite{Shi:2025amq,Law:2025yec}.
The product $S^1\times S^3$ is of particular interest because it combines a spherical spatial section with the periodic Euclidean time considered in \cite{Barvinsky:2026qzr}. The effective action on a perturbed $S^1\times S^3$ could be used to study matter corrections to metric perturbations in a periodic setting, along the lines of the four-sphere calculation in trace anomaly driven inflation \cite{hawking2001trace}.

\section*{Acknowledgments}
	The author expresses special thanks to A.O.~Barvinsky for useful discussions. The author is also grateful to M.A.~Vasiliev for discussions on harmonic analysis on hyperspheres, and thanks A.~Arkhipov for verifying several preliminary results of this study. The author thank ``BASIS'' Foundation for the Advancement of Theoretical Physics and Mathematics for support.

	\newpage
	\appendix
	
\section{Transverse projectors} \label{sec:app_eig_proj}

\subsection*{Vector projector}
	For rank $r=1$, specializing the general projector definition
	(\ref{eq:proj_def}) gives $\mathcal{P}_{\lambda,ii'}(\bn,\bn')$.
	From the general projector equations (\ref{eq:proj_eqs}) we have
	\begin{equation}
		\nabla^i \mathcal{P}_{\lambda,ii'}(\bn, \bn') = 0, \qquad
		\Delta \mathcal{P}_{\lambda,ii'}(\bn, \bn') = - \bigl(\varLambda - 1 \bigr) \mathcal{P}_{\lambda,ii'}(\bn, \bn')
	\end{equation}
	Throughout, $X=\bn\cdot\bn'$, $C(X)\equiv C_\lambda^\alpha(X)$,
	$\alpha=(d-1)/2$, $\varLambda=\lambda(\lambda+2\alpha)$,
	$\Omega_d$ is the volume of $S^d$, and $C$ satisfies the
	Gegenbauer equation
	\begin{equation} \label{eq:Geg_eq}
		(1-X^2) C''(X) - (2\alpha+1) X C'(X) + \varLambda C(X) = 0.
	\end{equation}
	The covariant descendants $X_i$, $X_{i'}$, $X_{ii'}$ are those of
	(\ref{eq:X_gen_set}), whereas further derivatives reduce by~(\ref{eq:GW_cons}).

	Using the rank-$1$ basis bitensors
	\begin{equation}
		\mathcal{B}_{1,ii'} = X_{ii'}, \qquad
		\mathcal{B}_{2,ii'} = X_i \, X_{i'},
	\end{equation}
	the ansatz (\ref{eq:proj_ansatz}) reads
	\begin{equation}
		\mathcal{P}_{\lambda,ii'}(\bn, \bn')
		= p_{\lambda,1}^{(1)}(X) \, \mathcal{B}_{1,ii'}
		+ p_{\lambda,2}^{(1)}(X) \, \mathcal{B}_{2,ii'},
	\end{equation}
	where $p_{\lambda,1}^{(1)}(X)$ and $p_{\lambda,2}^{(1)}(X)$ are scalar
	functions to be found. For brevity, below we write
	$p_M\equiv p_{\lambda,M}^{(1)}(X)$, $M=1,2$, and primes denote
	$X$-derivatives.

	Calculating the divergence and Laplacian of the ansatz gives
	\begin{align}
		&\nabla^i \mathcal{P}_{\lambda,ii'} = \bigl(- X p_1' - (2\alpha + 1) p_1 + (1-X^{2}) p_2'  - 2(\alpha+1) X p_2 \bigr) X_{i'} ,\\
		&\Delta \mathcal{P}_{\lambda,ii'} = \bigl(
		(1-X^2) p_1''- (2\alpha+1) X p_1' - p_1 - 2 X p_2 \bigr) \, X_{ii'}
		\nonumber\\		
		&\hspace{3em}+\bigl((1-X^2) p_2'' - 2(\alpha + 1) p_2 - (2\alpha + 5)  X p_2' - 2 p_1' \bigr)\, X_i X_{i'}.
	\end{align}
	Using (\ref{eq:GW_cons}) and the elementary contractions (\ref{eq:X_contr_ids}) we obtain the ODE system
	\begin{subequations}	
		\begin{align}
			&- X p_1' - (2\alpha + 1) p_1 + (1-X^{2}) p_2'  - 2(\alpha+1) X p_2 = 0 ,\\
			&-(1-X^2) p_1''+ (2\alpha+1) X p_1'- (\varLambda-2) p_1+2 X p_2 = 0 , \\	
			&-(1-X^2) p_2''+(2\alpha + 5)  X p_2' - ( \varLambda-2\alpha  - 3)p_2 + 2 p_1' = 0.
		\end{align}
	\end{subequations}
	The solution is
	\begin{align}
		&p_1(X) = \mathcal{N} \bigl(-(1-X^2) C''(X) + 2\alpha \, X C'(X) \bigr), \\
		&p_2(X) = \mathcal{N} \bigl(-2 \alpha \,  C'(X) - X \, C''(X)\bigr),
	\end{align}
	where $\mathcal{N} \equiv \mathcal{N}^{(1)}_\lambda$ is the overall normalization factor to be fixed below.

	Writing (\ref{eq:proj_norm_gen}) explicitly in the $r=1$ case, we get
	\begin{equation} \label{eq:V_norm_gen}
		g^{ij} \mathcal{P}_{\lambda,ij}(\bn, \bn) = \frac{d_\lambda^{(1)}}{\Omega_d}  = \frac{d_\lambda}{\Omega_d} \frac{  2\alpha\varLambda}{\varLambda + 2 \alpha - 1},
	\end{equation}
	where $d_\lambda$ denotes the scalar eigenspace dimension.
	From the ansatz we obtain the same contraction in the form
	\begin{equation} \label{eq:V_norm_from_ans}
		g^{ij} \mathcal{P}_{\lambda,ij}(\bn, \bn) =  2\mathcal{N}^{(1)}_\lambda \alpha (2\alpha + 1) C'(1) = \mathcal{N}^{(1)}_\lambda \,	2\alpha \varLambda\, \frac{\alpha}{\lambda+\alpha} d_\lambda,
	\end{equation}
	where we used the identities
	\begin{equation} \label{eq:d_lam_Geg}
		d_\lambda = \frac{\lambda + \alpha}{\alpha} C(1), \qquad
		C'(1) = \frac{\varLambda}{2\alpha+1} C(1).
	\end{equation}
	Comparing (\ref{eq:V_norm_gen}) and (\ref{eq:V_norm_from_ans}), we obtain
	\begin{equation}
		\mathcal{N}^{(1)}_\lambda  = \frac1{\Omega_d} \frac{\lambda+\alpha}{\alpha} \frac1{\varLambda + 2\alpha - 1}.
	\end{equation}

\subsection*{Tensor projector}
	For rank $r=2$, specializing the general projector definition
	(\ref{eq:proj_def}) gives $\mathcal{P}_{\lambda,ij,i'j'}(\bn,\bn')$.
	By the general projector equations (\ref{eq:proj_eqs}), the rank-$2$
	projector satisfies
	\begin{equation}
		\nabla^i \mathcal{P}_{\lambda,ij,i'j'} = 0, \qquad
		g^{ij} \mathcal{P}_{\lambda,ij,i'j'} = 0, \qquad
		\Delta \mathcal{P}_{\lambda,ij,i'j'}
		= -(\varLambda-2)\mathcal{P}_{\lambda,ij,i'j'}.
	\end{equation}
	
	Using the rank-$2$ basis bitensors
	\begin{equation}
		\begin{aligned}
			&\mathcal{B}_{1,ij,i'j'} =  X_i X_j X_{i'} X_{j'},  &
			&\mathcal{B}_{2,ij,i'j'} = X_i X_{i'} X_{j j'} + \text{sym}, &
			&\mathcal{B}_{3,ij,i'j'} = X_{i i'} X_{j j'} + \text{sym}, \\
			&\mathcal{B}_{4,ij,i'j'} = X_i X_j g_{i' j'} + \text{sym}, &
			&\mathcal{B}_{5,ij,i'j'} = g_{ij} g_{i'j'},
		\end{aligned}
	\end{equation}
	with the symmetrization specified by (\ref{eq:proj_tran_sym}) and
	(\ref{eq:proj_ind_sym}), the ansatz (\ref{eq:proj_ansatz}) is
	\begin{equation} \label{eq:proj_T_ansatz}
		\mathcal{P}_{\lambda,ij,i'j'}
		= \sum_{M=1}^{5} p^{(2)}_{\lambda,M}(X) \,
		\mathcal{B}_{M,ij,i'j'}.
	\end{equation}
	For brevity we write $p_M\equiv p^{(2)}_{\lambda,M}(X)$,
	$M=1,\ldots,5$.
	
	The traceless condition reads
	\begin{align} \label{eq:proj_T_trace}
		&0=g^{ij} \mathcal{P}_{\lambda,ij,i'j'} = 
		\bigl((1-X^2)p_1-4 X p_2-2 p_3+(2\alpha+1) p_4\bigr) X_{i'} X_{j'} \nonumber\\&\hspace{7.5em} + 
		\bigl(2 p_3+(1-X^2)p_4 + (2\alpha+1) p_5\bigr) g_{i'j'}
	\end{align}
	This allows us to express $p_4$ and $p_5$ in terms of
	$p_1,p_2,p_3$ algebraically.
	
	The divergence-free condition gives
	\begin{align}
		&0=\nabla^i \mathcal{P}_{\lambda,ij,i'j'} = \bigl((1-X^2) p_1'-2(\alpha+2) X p_1-2 X p_2'-2 (2\alpha + 3) p_2 + p_4'\bigr) \, X_{j} X_{i'} X_{j'} \nonumber\\&\hspace{6em}+ 
		\bigl((1-X^2)p_2'-(2\alpha+3) X p_2-X p_3'-2(\alpha + 1) p_3 + p_4\bigr) \, (X_{i'} X_{jj'} + X_{j'} X_{ji'}) \nonumber\\&\hspace{6em} + 
		\bigl(2 p_2 + (1-X^2)p_4'-2(\alpha+1) X p_4+  p_5'\bigr) \, X_j g_{i'j'}
	\end{align}
	The Laplacian action is
	\begin{align}
		&\Delta \mathcal{P}_{\lambda,ij,i'j'} = \bigl( (1-X^2) p_1''-(2\alpha+9) X p_1' -2(2\alpha+3) p_1 -8 p_2'\bigr) \, X_i X_j X_{i'} X_{j'} \nonumber\\
		&\hspace{4em}+\bigl( -2 X p_1 +(1-X^2) p_2'' - (2\alpha+5) X p_2'- (2\alpha+5) p_2 - 2 p_3'\bigr) \, (X_i X_{i'} X_{j j'} + \text{sym}) \nonumber\\
		&\hspace{4em}+\bigl(-4 X p_2 + (1-X^2)p_3'' - (2\alpha+1) X p_3'- 2 p_3\bigr) \, (X_{i i'} X_{j j'} + \text{sym})\nonumber\\
		&\hspace{4em}+\bigl((1+X^2) p_1 + 4 X p_2  + 2 p_3 + (1-X^2) p_4''  -(2\alpha+5) X p_4' - (2\alpha+3) p_4 \bigr) \, (X_i X_j g_{i' j'} + \text{sym}) \nonumber\\
		&\hspace{4em}+\bigl(2(1 + X^2) p_4 + (1-X^2) p_5'' - (2\alpha+1) X p_5' \bigr) \, g_{ij} g_{i'j'} \nonumber\\
		&\hspace{4em}+\bigl( (1-X^2)p_1 - 4 X p_2 - 2 p_3 + (2\alpha+1) p_4\bigr)  \, (X_i X_j g_{i' j'} - \text{sym}) 
	\end{align}
	Note that the Laplacian of $\mathcal{P}_{\lambda,ij,i'j'}$ has fewer symmetries than the original projector. For this reason an additional anti-symmetric term, shown in the last line, arises. It vanishes by the tracelessness condition
	(\ref{eq:proj_T_trace}), so the Laplacian equation reduces to
	\begin{subequations}
		\begin{align}
			&(1-X^2) p_1''-(2\alpha+9) X p_1'  + (\varLambda -4\alpha-8) p_1 -8 p_2'  = 0 \\
			&-2 X p_1 +(1-X^2) p_2'' - (2\alpha+5) X p_2' + (\varLambda - 2\alpha-7) p_2 - 2 p_3'  = 0 \\
			&-4 X p_2 + (1-X^2)p_3'' - (2\alpha+1) X p_3' + (\varLambda - 4) p_3 = 0 \\
			&(1+X^2) p_1 + 4 X p_2  + 2 p_3 + (1-X^2) p_4''  -(2\alpha+5) X p_4'  + (\varLambda - 2\alpha - 5) p_4 = 0 \\
			&2(1 + X^2) p_4 + (1-X^2) p_5'' - (2\alpha+1) X p_5' + (\varLambda - 2) p_5 = 0
		\end{align}
	\end{subequations}
	We omit the equation coming from the anti-symmetric term, since it is
	already accounted for by the tracelessness condition.
	
	The solution reads
	\begin{equation} \label{eq:proj_T_ans_no_L}
		\begin{aligned}
			&p_1 =  \mathcal{N} \bigl[-(2 \alpha (1-X^2) - 2\alpha + 1) C^{(4)} + 8 \alpha (\alpha + 1) X C^{(3)} + 4 \alpha  (\alpha + 1) (2\alpha + 1) C''\bigr]\\
			&p_2 = \mathcal{N} \bigl[\alpha (1-X^2) X C^{(4)} + (\alpha + 1) \bigl(4\alpha (1 - X^2) - 2\alpha - 1\bigr) C^{(3)} -2 \alpha (\alpha + 1) (2\alpha + 1) X C''\bigr]\\
			&p_3 = \mathcal{N} \bigl[\alpha  (1-X^2)^2 C^{(4)} - 4 \alpha  (\alpha + 1) (1 - X^2) X C^{(3)} - (\alpha +1) (2 \alpha +1) (2 \alpha  (1-X^2) - 2\alpha + 1) C''\bigr]\\
			&p_4 = \mathcal{N} \bigl[(1 - X^2) C^{(4)} - 4 (\alpha + 1) X C^{(3)} - 2 (\alpha + 1) (2 \alpha + 1) C''\bigr]\\
			&p_5 = \mathcal{N} \bigl[-(1 - X^2)^2 C^{(4)} + 4 (\alpha + 1) (1-X^2) X C^{(3)} + 2 (\alpha + 1) \bigl((2 \alpha + 1) (1 - X^2) - 2\alpha + 1 \bigr) C''\bigr]
		\end{aligned}
	\end{equation}
	with $\mathcal{N} \equiv \mathcal{N}_\lambda^{(2)}$.
	In this form the Gegenbauer polynomials enter only through at least two
	only for $\lambda \ge 2$, confirming the general statement.
	
	Now, let us calculate the normalization constant. For the rank-2 tensors the normalization condition (\ref{eq:proj_norm_gen}) reads
	\begin{equation} \label{eq:proj_T_contr_from_norm}
		g^{ik} g^{jl} \mathcal{P}_{\lambda,ij,kl}(\bn,\bn) = \frac{d^{(2)}_\lambda}{\Omega_d} =  \frac{d_\lambda}{\Omega_d} (\alpha+1)(2\alpha-1) \frac{\varLambda - 2 \alpha - 1}{\varLambda + 2 \alpha - 1}
	\end{equation}
	The contraction can be calculated directly from the ansatz
	\begin{equation} \label{eq:proj_T_contr_from_ans}
		g^{ik} g^{jl} \mathcal{P}_{\lambda,ij,kl}(\bn,\bn) = \mathcal{N}_\lambda^{(2)} \, 2 \alpha (\alpha +1)   (2\alpha - 1)  (2 \alpha +1) (2\alpha + 3) C''(1).
	\end{equation}
	Using the identity between the Gegenbauer polynomial and its second derivative
	\begin{equation}
		C''(1) = \frac{\varLambda  (\varLambda - 2 \alpha - 1)}{(2 \alpha + 1) (2 \alpha + 3)} C(1)
	\end{equation}
	Equating (\ref{eq:proj_T_contr_from_ans}) and (\ref{eq:proj_T_contr_from_norm}) yields the answer for the normalization constant
	\begin{equation}
		\mathcal{N}^{(2)}_\lambda  =  \frac{1}{\Omega_d} \frac{\lambda + \alpha}{\alpha} \frac{1}{2\alpha\varLambda  (\varLambda + 2 \alpha - 1)}
	\end{equation}
	where we also used the connection (\ref{eq:d_lam_Geg}) between the scalar eigenspace dimension and the Gegenbauer polynomial at unit argument.
	
\section{Sum rules} \label{eq:app_sum_rules}
	Recall the definition
	\begin{equation} \label{eq:T_def_int}
		\mathcal{T}^{(sss)}_{\lambda_1\lambda_2\lambda_3} = \frac1{d_{\lambda_1}d_{\lambda_2}d_{\lambda_3}} \frac{\Gamma(\alpha+1)}{\sqrt{\pi}\,\Gamma(\alpha+\frac12)} \prod_{i=1}^3 \frac{\lambda_i + \alpha}{\alpha} \int_{-1}^1 d X \, (1-X^2)^{\alpha-\frac12}  \, C^{\alpha}_{\lambda_1}(X) C^{\alpha}_{\lambda_2}(X) C^{\alpha}_{\lambda_3}(X) 
	\end{equation}
	We want to calculate $\sum_{\lambda_2} d_{\lambda_2} \varLambda_{\lambda_2}^p \mathcal{T}^{(sss)}_{\lambda_1 \lambda_2 \lambda_3}$. By symmetry it is enough to discuss the sum over one label, so we choose $\lambda_2$. The resulting identities are usually called \emph{sum rules}.
	
	We use the Gegenbauer orthogonality relation in the form
	\begin{equation} \label{eq:Geg_sum}
		\frac{\Gamma(\alpha+1)}{\sqrt{\pi} \Gamma(\alpha+\frac12)} \sum_\lambda \frac{\lambda+\alpha}{\alpha}  \frac{ C^\alpha_\lambda(X')}{C^\alpha_\lambda(1)} C^\alpha_\lambda(X) = \frac{\delta(X-X')}{(1-X^2)^{\alpha-\frac12}}, 
	\end{equation}
	where $X$, $X'$ lie are inside the interval $[-1, 1]$ and 
	\begin{equation}
		C^\alpha_\lambda(1) = \frac{\Gamma(\lambda+2\alpha)}{\lambda! \, \Gamma(2\alpha)}.
	\end{equation}
		Setting $\lambda = \lambda_2$, multiplying (\ref{eq:Geg_sum}) by $(1-X^2)^{\alpha-\frac12}C^\alpha_{\lambda_1}(X) C^\alpha_{\lambda_3}(X)$ and integrating over $X$ in the interval $[-1, 1]$, the delta function selects $X = X'$. Multiplying the resulting identity by a common constant factor to reproduce the normalization in (\ref{eq:T_def_int}), we get
	\begin{equation}
		\sum_{\lambda_2} d_{\lambda_2}   \frac{C^\alpha_{\lambda_2}(X')}{C^\alpha_{\lambda_2}(1)} \mathcal{T}^{(sss)}_{\lambda_1\lambda_2\lambda_3}  =  \frac{C^\alpha_{\lambda_1}(X')  C^\alpha_{\lambda_3}(X')}{C^\alpha_{\lambda_1}(1)  C^\alpha_{\lambda_3}(1)}.
	\end{equation}
	Now taking the limit $X' \to 1$ and using $d_\lambda = \frac{\lambda+\alpha}{\alpha} C^\alpha_\lambda(1)$, we obtain the simplest sum rule
	\begin{equation} 
		\sum_{\lambda_2} d_{\lambda_2} \mathcal{T}^{(sss)}_{\lambda_1 \lambda_2 \lambda_3} = 1.
	\end{equation}
	
	To generalize to arbitrary $p$, we use the Gegenbauer eigenequation
	\begin{equation}
		 L_X C^\alpha_\lambda(X) =  \varLambda_\lambda  C^\alpha_\lambda(X), \qquad
		 L_X = -\frac1{(1-X^2)^{\alpha-\frac12}}\frac{d}{dX} (1-X^2)^{\alpha+\frac12} \frac{d}{dX}
	\end{equation}
	Acting by $p$-th power of the differential operator on both sides of (\ref{eq:Geg_sum}), we get	
	\begin{align}
		\frac{\Gamma(\alpha+1)}{\sqrt{\pi} \,\Gamma(\alpha+\frac12)} \sum_{\lambda} \frac{\lambda+\alpha}{\alpha} \frac{ C^\alpha_\lambda(X')}{C^\alpha_\lambda(1)} \varLambda_\lambda^p  C^\alpha_\lambda(X) &=   
		L_X^p \frac{\delta(X-X')}{(1-X^2)^{\alpha-\frac12}} 
		\\ &=  \frac{1}{(1-X^2)^{\alpha-\frac12}} \,(L_X^\dagger)^p \, \delta(X-X') 
	\end{align}
	where $L^\dagger_X$ denotes the formal adjoint of $L_X$ with respect to measure $dX$. We particularly used that $L_X^\dagger = (1-X^2)^{\alpha-\frac12} L_X (1-X^2)^{-\alpha+\frac12}$, which follows from the fact that $L_X$ is self-adjoint with respect to measure $dX \, (1-X^2)^{\alpha - \frac12}$.
	
	As before, we set $\lambda = \lambda_2$, multiply by $(1-X^2)^{\alpha-\frac12}C^\alpha_{\lambda_1}(X) C^\alpha_{\lambda_3}(X)$, and integrate over $X$. After integrating all derivatives in $L_X^\dagger$ by parts, the operator $L_X$ acts on the product $C^\alpha_{\lambda_1}(X) C^\alpha_{\lambda_3}(X)$, which are then evaluated at $X'$ due to the delta function. Taking the limit $X' \to 1$, we obtain
	\begin{equation} \label{eq:sum_rules_scalar_moments}
		\sum_{\lambda_2} d_{\lambda_2} \varLambda_{\lambda_2}^p \mathcal{T}^{(sss)}_{\lambda_1 \lambda_2 \lambda_3} = \lim_{X \to 1^-} L_X^p \,   \frac{C^{\alpha}_{\lambda_1}(X) C^{\alpha}_{\lambda_3}(X)}{C^{\alpha}_{\lambda_1}(1) C^{\alpha}_{\lambda_3}(1)}.
	\end{equation}
	The normalization factors $d_{\lambda_1}$, $d_{\lambda_3}$ arise from the endpoint values of the Gegenbauer polynomials. For the first few values of $p$ we obtain
	\begin{equation}
		\begin{aligned}
			&\sum_{\lambda_2} d_{\lambda_2} \varLambda_{\lambda_2} \mathcal{T}^{(sss)}_{\lambda_1 \lambda_2 \lambda_3} =  \varLambda_{\lambda_1}+\varLambda_{\lambda_3}, \\
			&\sum_{\lambda_2} d_{\lambda_2} \varLambda_{\lambda_2}^2 \mathcal{T}^{(sss)}_{\lambda_1 \lambda_2 \lambda_3} = (\varLambda_{\lambda_1}+\varLambda_{\lambda_3})^2 + \frac4{2\alpha+1} \varLambda_{\lambda_1} \varLambda_{\lambda_3}, \\
			&\sum_{\lambda_2} d_{\lambda_2} \varLambda_{\lambda_2}^3 \mathcal{T}^{(sss)}_{\lambda_1 \lambda_2 \lambda_3} = (\varLambda_{\lambda_1}+\varLambda_{\lambda_3})^3 + \frac{12}{2\alpha+1} (\varLambda_{\lambda_1}+\varLambda_{\lambda_3}) \varLambda_{\lambda_1} \varLambda_{\lambda_3} - \frac{16\alpha}{2\alpha+1} \varLambda_{\lambda_1}\varLambda_{\lambda_3}.
		\end{aligned}
	\end{equation}
	
	For the vector and tensor case the generalization is straightforward. We only need for the following sum rules
	\begin{equation} \label{eq:sum_rules_vector_moments} 
		\begin{aligned}
		&\sum_{\lambda_2} d_{\lambda_2} \mathcal{T}^{(vss)}_{\lambda_1 \lambda_2 \lambda_3} =   \frac{\varLambda_{\lambda_3}}{2\alpha+1} , \\
		&\sum_{\lambda_2} d_{\lambda_2} \varLambda_{\lambda_2} \mathcal{T}^{(vss)}_{\lambda_1 \lambda_2 \lambda_3} =  \frac{\varLambda_{\lambda_3}}{2\alpha+1}  (\varLambda_{\lambda_1}+\varLambda_{\lambda_3} - 2\alpha - 1).
		\end{aligned}
	\end{equation}

\section{Form-factor reduction} \label{sec:app_ff_red}

	We consider the form factors, defined as the spectral sums with insertions of powers of the sum and difference of the internal eigenvalues
	\begin{equation} \label{eq:Theta_l_pm}
		\varTheta^{(l_+,l_-)}(\tau,\varLambda)
		= \frac1{\Omega_d}\sum_{\lambda'\lambda''}
		d_{\lambda'}d_{\lambda''}\,
		\mathcal{T}^{(sss)}_{\lambda\lambda'\lambda''} \,
		(\varLambda'+\varLambda'')^{l_+}
		(\varLambda'-\varLambda'')^{l_-} \int_0^1 dx\,
		e^{-\tau[(1-x)\varLambda'+x\varLambda'']}.
	\end{equation}
	Here the external label $\lambda$ is fixed, and
	$\varTheta^{(0,0)}(\tau,\varLambda)=\varTheta(\tau,\varLambda)$.
	The simultaneous exchange
	\begin{equation}
		\lambda'\;\leftrightarrow\;\lambda'', \qquad
		x\;\leftrightarrow\; 1-x,
	\end{equation}
	leaves the sum and integral invariant and changes
	the sign of $\varLambda'-\varLambda''$. Hence
	$\varTheta^{(l_+,l_-)}$ vanishes for odd $l_-$. For $l_->0$, we use the identity
	\begin{equation}
		(\varLambda'-\varLambda'') \, 
		e^{-\tau[(1-x)\varLambda'+x\varLambda'']}
		=
		\frac1{\tau}\partial_x e^{-\tau[(1-x)\varLambda'+x\varLambda'']}.
	\end{equation}
	Since the remaining factors are independent of $x$, the integral reduces
	to the difference of its boundary values. Interchanging
	$\lambda'$ and $\lambda''$ in the contribution from the boundary $x=0$ gives
	\begin{equation}
		\varTheta^{(l_+,l_-)}(\tau,\varLambda)
		=
		\frac{1}{\tau} \bigl[1+(-)^{l_-}\bigr]  \, 
		\vartheta^{(l_+,l_--1)}(\tau,\varLambda),
		\qquad l_->0,
	\end{equation}
	where we introduced
	\begin{equation}
		\vartheta^{(l_+,l_-)}(\tau,\varLambda)
		=
		\frac1{\Omega_d}\sum_{\lambda'\lambda''}
		d_{\lambda'}d_{\lambda''}\,
		\mathcal{T}^{(sss)}_{\lambda\lambda'\lambda''}
		(\varLambda'+\varLambda'')^{l_+}
		(\varLambda'-\varLambda'')^{l_-}
		e^{-\tau\varLambda''}.
	\end{equation}
	Thus every sum with a positive even power of the eigenvalue difference
	is given entirely by an boundary sum.
	
	To reduce insertions of the eigenvalue sum, we write
	\begin{equation}
		\varLambda'+\varLambda''
		=
		2\bigl[(1-x)\varLambda'+x\varLambda''\bigr]
		+(2x-1)(\varLambda'-\varLambda'').
	\end{equation}
	The first term gives a $\tau$-derivative of the exponential, whereas
	the second gives a total $x$-derivative, i.e.\
	\begin{align}
		\tau(\varLambda'+\varLambda'')
		e^{-\tau[(1-x)\varLambda'+x\varLambda'']}
		&=
		\partial_x\Bigl[(2x-1)
		e^{-\tau[(1-x)\varLambda'+x\varLambda'']}\Bigr]
		-2(\tau\partial_\tau+1)
		e^{-\tau[(1-x)\varLambda'+x\varLambda'']}.
	\end{align}
	For $l_-=0$, after summation
	over $\lambda'$ and $\lambda''$, the two boundaries give equal contributions . It follows that
	\begin{equation}
		\varTheta^{(l_+ ,0)}
		= - 2 \Bigl(\partial_\tau + \frac1{\tau}\Bigr)\varTheta^{(l_+-1,0)}
		+\frac{2}{\tau}\vartheta^{(l_+-1,0)}.
	\end{equation}
	Iterating this relation down to $\varTheta^{(0,0)}=\varTheta$ gives
	\begin{equation}
		\varTheta^{(l_+,0)}
		= (-)^{l_+} 2^{l_+} \Bigl(\partial_\tau + \frac1{\tau}\Bigr)^{\!l_+} \varTheta + \sum_{j=1}^{l_+} (-)^{j-1} 2^{j}
		\Bigl(\partial_\tau + \frac1{\tau}\Bigr)^{\!j-1} \Bigl( \frac1{\tau} \vartheta^{(l_+-j,0)}\Bigr).
	\end{equation}

\subsection*{Boundary sums}

	It remains to evaluate the boundary sums. Although the exponential factor in $\vartheta^{(l_+,l_-)}$ is independent of $\lambda'$, the remaining insertion depends on $\varLambda'$. Expanding this insertion in powers of $\varLambda'$ and applying the scalar sum rule
	(\ref{eq:sum_rules_scalar_moments}) allows sto perform the sum over $\lambda'$. Consequently,
	\begin{align}
		\vartheta^{(l_+,l_-)}(\tau,\varLambda)
		= \frac{1}{\Omega_d}\sum_{\lambda''}
		d_{\lambda''}e^{-\tau\varLambda''}
		(L_X+\varLambda'')^{l_+}(L_X-\varLambda'')^{l_-}
		\frac{C^\alpha_\lambda(X)C^\alpha_{\lambda''}(X)}
		{C^\alpha_\lambda(1)C^\alpha_{\lambda''}(1)}
		\biggr|_{X=1}.
	\end{align}
	The quantity obtained after evaluating at $X=1$ is a polynomial in $\varLambda$ and	$\varLambda''$. Indeed, repeated application of (\ref{eq:geg_der}),	followed by evaluation at $X=1$, gives
	\begin{equation}
		\frac{\partial_X^k C^\alpha_\lambda(X)}
		{C^\alpha_\lambda(1)} \biggr|_{X=1}
		=
		\prod_{j=0}^{k-1}
		\frac{\varLambda-j(j+d-1)}{d+2j}.
	\end{equation}
	The same identity applies to $\lambda''$. Expanding the powers of $L_X$ therefore produces a finite sum of powers of $\varLambda''$	with coefficients depending on $\varLambda$ and $d$. Each such power can be summed using
	\begin{equation}
		\frac{1}{\Omega_d}\sum_{\lambda''}
		d_{\lambda''}(\varLambda'')^k e^{-\tau\varLambda''}
		= (-\partial_\tau)^k\theta(\tau), \qquad
		\theta(\tau) = \frac{1}{\Omega_d}\sum_{\lambda}
		d_{\lambda} e^{-\tau\varLambda}.
	\end{equation}
	This reduces every boundary sum to $\theta$ and its $\tau$-derivatives.
	
	We will need the following particular values of the parameters
	\begin{subequations}
	\begin{align}
		&\varTheta^{(0,2)} = \frac{2\varLambda}{\tau}\,\theta,\\
		&\varTheta^{(1,0)} = - \frac{2}{\tau}
		\bigl[(\tau\partial_\tau + 1)\varTheta - \theta \bigr],\\
		&\varTheta^{(2,0)}
		= \frac{2}{\tau^2}\bigl[2 \tau\partial_\tau(\tau\partial_\tau + 1) \varTheta + (\tau \varLambda - 4\tau\partial_\tau)\theta\bigr]
	\end{align}
	\end{subequations}
	
	The same integration by parts applies to the vector contribution. The product of the two vector vertices, including the sign from the
	contraction of the coupling coefficients, gives the insertion $(\varLambda'-\varLambda'')^2$. The two vector sum rules
	(\ref{eq:sum_rules_vector_moments}), in the normalization used here, give
	\begin{equation}
		\sum_{\lambda'}d_{\lambda'}\,
		\mathcal{T}^{(vss)}_{\lambda\lambda'\lambda''}
		(\varLambda'-\varLambda'')
		=
		\frac{\varLambda''}{d}(\varLambda-d).
	\end{equation}
	
\subsection*{Tensor sum reduction}
	The tensor form factor, defined as
	\begin{equation}
		\varTheta^{(t)}(\tau, \varLambda) = \frac1{\Omega_d} \sum_{\lambda'\lambda''} d_{\lambda'} d_{\lambda''} \mathcal{T}^{(tss)}_{\lambda\lambda'\lambda''} \, \int_0^1 dx \, e^{-\tau[(1-x)\varLambda' + x \varLambda'']}
	\end{equation}
	can be reduced to the scalar one. Indeed, using the relation (\ref{eq:T_ts_ratio}) between the scalar and the tensor coupling invariants, we observe that the latter one can be represented as a linear combination of the form factors (\ref{eq:Theta_l_pm}), namely 
	\begin{align}
		&\varTheta^{(t)} = \frac1{32(d+1)(d-1) \varLambda (\varLambda-d)} \Bigl(4 \varLambda^3 \bigl(\varLambda-2 (d-1)^2\bigr) \varTheta^{(0,0)} - 8 \varLambda^2 \bigl(2 \varLambda - (d-1)^2\bigr) \varTheta^{(1,0)} \nonumber\\ &\hspace{6em}+ 8 \varLambda \bigl(\varLambda + (d-1)^2\bigr) \varTheta^{(0,2)} + 16 \varLambda^2 \varTheta^{(2,0)} - 8 \bigl(2 \varLambda + (d-1)^2\bigr) \varTheta^{(1,2)} + 4 \varTheta^{(0,4)}\Bigr).
	\end{align}	
%

\section{Invariants} \label{sec:app_invs}
	\begin{equation}
		\qquad R - \bar{R}, \qquad P - \bar{P}, \qquad (R - \bar{R})^2, \qquad (R - \bar{R})(P - \bar{P}), \qquad (P - \bar{P})^2, \qquad C_{ijkl}^2
	\end{equation}
	
	\begin{equation} \label{eq:T_inv_coefs}
		T_{1,\psi} = -2 d (d-1), \qquad
		T_{2,P} = 1
	\end{equation}

	\begin{equation} \label{eq:Pi_inv_coefs}
	\begin{aligned}
		\varPi^{(s)}_{1}&=
		\begin{pmatrix}
			2(d-2)(d-1)(\varLambda-2d) & 2(d-2)(d-1) \varLambda & 0\\
			2(d-2)(d-1) \varLambda & 2(d-1)(\varLambda-2d+2) \varLambda & 0\\
			0 & 0 & 0
		\end{pmatrix},\\[1ex]
		\varPi^{(s)}_{2}&=
		\begin{pmatrix}
			0 & 0 & d\\
			0 & 0 & -\varLambda\\
			d & -\varLambda & 0
		\end{pmatrix},\\[1ex]
		\varPi^{(s)}_{3}&=
		\begin{pmatrix}
			8(d-1)^2(\varLambda-d)^2 & 0 & 0\\
			0 & 0 & 0\\
			0 & 0 & 0
		\end{pmatrix},\\[1ex]
		\varPi^{(s)}_{4}&=
		\begin{pmatrix}
			0 & 0 & 2(d-1)(\varLambda-d)\\
			0 & 0 & 0\\
			2(d-1)(\varLambda-d) & 0 & 0
		\end{pmatrix},\\[1ex]
		\varPi^{(s)}_{5}&=
		\begin{pmatrix}
			0 & 0 & 0\\
			0 & 0 & 0\\
			0 & 0 & 2
		\end{pmatrix}.
	\end{aligned}
	\end{equation}
	
	\begin{equation}
		\varPi^{(v)}_1 = 2 (d - 1)(\varLambda - d)
	\end{equation}
	
	\begin{equation}
		\varPi^{(t)}_1 =-\frac12(\varLambda - 2d + 2), \qquad
		\varPi^{(t)}_6 = 2 \frac{d-3}{d-2} (\varLambda + d - 2) \varLambda 
	\end{equation}
	
	Rule for tensor Laplacian
	\begin{equation}
		\int_{S^d} d\Omega_d[g] \; C_{ijkl} \, f(-\Delta_{\mathrm{dR}}) \, C^{ijkl} = 
		\frac{d-3}{d-2} \sum_{A} \tilde{t}_{A} \,   (\varLambda_A + d - 2) \varLambda_A \, f(\varLambda_A) \, \tilde{t}_{A}
	\end{equation}

\section{Weyl transformation of heat trace} \label{eq:app_Weyl_tr}

	Infinitesimal Weyl transformation acts on the metric as
	\begin{equation}
		\delta_{\sigma} g_{ij} = 2\sigma \, g_{ij}
	\end{equation}
	where $\sigma$ is a coordinate-dependent Weyl transformation parameter.
	Let us examine, how it acts on the heat trace. We first derive the transformation of the operator $F = -\Delta + P$. The Weyl transformation of the Laplacian reads
	\begin{equation}
		\delta_\sigma (-\Delta) = 2\sigma \, \Delta - (d-2) (\nabla^i\sigma) \nabla_i
	\end{equation}
	Using the identity
	\begin{equation}
		[\Delta, \sigma] = 2 (\nabla^i\sigma) \nabla_i + (\Delta \sigma),
	\end{equation}
	we rewrite the last term, that yields
	\begin{equation}
		\delta_\sigma (-\Delta) = 2\sigma \, \Delta + \frac{d-2}{2} \bigl((\Delta \sigma) - [\Delta, \sigma]\bigr)
	\end{equation}
	Thus, the transformation of total operator can be written as
	\begin{equation}
		\delta_\sigma F = -2\sigma \, F + \frac{d-2}{2} \bigl((\Delta \sigma) + [F, \sigma]\bigr) + \delta_\sigma P  + 2 \sigma P
	\end{equation}
	Thus, we have
	\begin{align} \label{eq:TrK_Weyl_gen}
		\delta_\sigma \Tr e^{-\tau F} &= -\tau \Tr (\delta_\sigma F \, e^{-\tau F}) \nonumber\\&= 
	-2\tau \partial_\tau \! \Tr (\sigma \, e^{-\tau F}) -\tau \Tr \Bigl[\Bigl(\mfrac{d-2}{2} (\Delta \sigma)  + \delta_\sigma P  + 2 \sigma P\Bigr)  e^{-\tau F}\Bigr]
	\end{align}
	where we used the heat kernel equation $-\partial_\tau e^{-\tau F} = F e^{-\tau F}$ and dropped the vanishing term proportional to trace of the commutator
	\begin{equation}
		\Tr \bigl([F, \sigma] \, e^{-\tau F} \bigr) = \Tr \bigl([F\,e^{-\tau F}, \sigma] \bigr) \equiv 0.
	\end{equation}
	Now, let us consider the particular case of the conformal Laplacian
	\begin{equation}
		F_{\mathrm{conf}} = -\Delta + \xi R \quad\leftrightarrow\quad 
		P = \xi \, R, \qquad \xi = \frac14 \frac{d-2}{d-1}
	\end{equation}
	In this case the transformation of the potential is specified and reads
	\begin{equation}
		\delta_\sigma P = \xi \, \delta_\sigma R =  -\frac12 \frac{d-2}{d-1} \,  \bigl(\sigma R + (d-1)(\Delta \sigma)\bigr).
	\end{equation}
	The bracket under the trace sign in (\ref{eq:TrK_Weyl_gen}) vanishes identically
	\begin{equation}
		\frac{d-2}{2} (\Delta \sigma)  + \delta_\sigma P  + 2 \sigma P = 0,
	\end{equation}
	so that the transformation law reduces to
	\begin{equation} \label{eq:TrK_Weyl_conf}
		\delta_\sigma \Tr e^{-\tau F_{\mathrm{conf}}} =
		-2\tau \partial_\tau \! \Tr (\sigma \, e^{-\tau F_{\mathrm{conf}}}).
	\end{equation}

\section{Heat kernel form factors} \label{sec:hk_ff}

On the unit sphere $S^{2\alpha+1}$, with positive integer
$\alpha$, the scalar Laplacian has eigenvalues and
degeneracies
\begin{equation}
	\varLambda_\lambda=\lambda(\lambda+2\alpha),
	\qquad
	d_\lambda
	=\frac{\lambda+\alpha}{\alpha}
	\frac{\Gamma(\lambda+2\alpha)}
	{\Gamma(\lambda+1)\Gamma(2\alpha)},
	\qquad \Omega_{2\alpha + 1} = \frac{2\pi^{\alpha+1}}{\Gamma(\alpha + 1)}
\end{equation}
We consider the single and double spectral sums
\begin{align}
	&\theta(\tau)
	=\frac1{\Omega_{2\alpha+1}}\sum_{\lambda} d_\lambda e^{-\tau\varLambda_\lambda},
	\label{eq:sphere-theta-definition}\\
	&\varTheta(\tau, \varLambda)
	=\frac1{\Omega_{2\alpha+1}}\int_0^1 dx \, \sum_{\lambda'\lambda''}
	d_{\lambda'}d_{\lambda''}
	\mathcal T_{\lambda\lambda'\lambda''}
	e^{-\tau[(1-x)\varLambda_{\lambda'}-x\varLambda_{\lambda''}]},
	\label{eq:sphere-Theta-definition}
\end{align}
We reproduce the expression (\ref{eq:T_sss}) for the coupling invariant for the convenience
\begin{equation}
	\mathcal T^{(sss)}_{\lambda_1\lambda_2\lambda_3}
	=
	\frac{\alpha\,\Gamma^2(2\alpha)}{\Gamma^2(\alpha)}
	\frac{\Gamma(L+2\alpha)}{\Gamma(L+\alpha+1)}
	\prod_{i=1}^{3}
	\frac{\Gamma(\lambda_i+1)}{\Gamma(\lambda_i+2\alpha)}
	\frac{\Gamma(L-\lambda_i+\alpha)}
	{\Gamma(L-\lambda_i+1)},
	\qquad
	L=\frac12 (\lambda_1+\lambda_2+\lambda_3).
\end{equation}
This expression applies when the three labels satisfy the triangle inequalities and their sum is even. The coefficient vanishes otherwise. Moreover, from the obvious identity $\mathcal{T}_{0\lambda_2\lambda_3}^{(sss)}
= \delta_{\lambda_2 \lambda_3} /d_{\lambda_2}$
it immediately follows that
\begin{equation} \label{eq:vartheta_L0}
	\varTheta(\tau, 0) = \theta(\tau).
\end{equation}

\subsection*{Single spectral sum.}
With $n=\lambda+\alpha$, the eigenvalue is $n^2-\alpha^2$ and
the degeneracy is the even polynomial
\begin{equation}
	d_\lambda=\frac{2}{(2\alpha)!}
	\prod_{j=0}^{\alpha-1}(n^2-j^2).
\end{equation}
The polynomial vanishes at all integers with $|n|<\alpha$.
Consequently, the sum over $n\ge\alpha$ equals one half of the
sum over $n\in\mathbb Z$. Replacing $n^2$ by $-\partial_\tau$
acting on the Gaussian gives
\begin{equation}
	\theta(\tau)
	=\frac1{\Omega_{2\alpha+1}} \frac{e^{\alpha^2\tau}}{(2\alpha)!}
	\prod_{j=0}^{\alpha-1}(-\partial_\tau-j^2)
	\sum_{n\in\mathbb Z}e^{-\tau n^2}.
\end{equation}
It is convenient to express it in the factorized form
\begin{equation} \label{eq:theta_factor}
	\theta(\tau) = e^{\alpha^2 \tau} \, Q^{(\alpha)}(-\partial_\tau) \,  \vartheta(\tau)
\end{equation}
where we introduce the polynomial $Q^{(\alpha)}$ and the Jacobi theta-constant $\vartheta$
\begin{equation}
	Q^{(\alpha)}(-\partial_\tau) = \frac1{\Omega_{2\alpha+1}} \frac{1}{(2\alpha)!}
	\prod_{j=0}^{\alpha-1}(-\partial_\tau-j^2), \qquad
	\vartheta(\tau) = \sum_{n\in\mathbb{Z}} e^{-\tau n^2}.
\end{equation}

\subsection*{Double spectral sum}
To calculate the spectral sum (\ref{eq:sphere-Theta-definition}), we introduce an auxiliary sum
\begin{equation}
	\tilde{\varTheta}_\lambda(\tau',\tau'')
	=\frac1{\Omega_{2\alpha+1}}\sum_{\lambda'\lambda''}
	d_{\lambda'}d_{\lambda''}
	\mathcal T_{\lambda\lambda'\lambda''}
	e^{-\tau'\varLambda_{\lambda'}-\tau''\varLambda_{\lambda''}},
	\label{eq:sphere-Theta-definition-aux}
\end{equation}
so that the original sum is related to it as
\begin{equation}
	\varTheta(\tau,\varLambda) = \int_0^1 dx \,  \tilde{\varTheta}_\lambda((1-x)\tau,x\tau).
\end{equation}

Set $\tau'=\tau(1-x)$, $\tau''=\tau x$, with $\tau>0$ and
$0<x<1$, and introduce
\begin{equation}
	n=\frac{1}{2}(\lambda'+\lambda'')+\alpha,
	\qquad
	r=\frac{1}{2}(\lambda'-\lambda'').
\end{equation}
The triangle and parity conditions give the independent ranges
\begin{equation} \label{eq:nr_ranges}
	n\in\frac{\lambda}{2}+\alpha+\mathbb Z_{\ge 0},
	\qquad
	r=-\frac{\lambda}{2},-\frac{\lambda}{2}+1,\ldots,
	\frac{\lambda}{2}.
\end{equation}
In these variables,
$\lambda'+\alpha=n+r$, $\lambda''+\alpha=n-r$, and
$L=n-\alpha+\lambda/2$. The gamma ratios
$\Gamma(\lambda_i+1)/\Gamma(\lambda_i+2\alpha)$ for the two
internal labels cancel against those in their degeneracies.
The remaining ratios that depend on $n$ combine as
\begin{equation}
	\frac{\Gamma(L+2\alpha)}{\Gamma(L+\alpha+1)}
	\frac{\Gamma(L-\lambda+\alpha)}{\Gamma(L-\lambda+1)}
	=
	\prod_{j=1}^{\alpha-1}
	\biggl[n^2-\biggl(\frac{\lambda}{2}+j\biggr)^{\!2\,}\biggr].
\end{equation}
Using $L-\lambda'=\lambda/2-r$ and
$L-\lambda''=\lambda/2+r$ in the other ratios gives the full weight
\begin{align}
	d_{\lambda'}d_{\lambda''}\mathcal T_{\lambda\lambda'\lambda''}
	&=
	q^{(\alpha)}_{\lambda}(n^2-r^2)
	\prod_{j=1}^{\alpha-1}
	\Bigl[n^2-\Bigl(\frac{\lambda}{2}+j\Bigr)^{\!2\,}\Bigr]
	\Bigl[\Bigl(\frac{\lambda}{2}+j\Bigr)^{\!2}-r^2\Bigr],
	\label{eq:sphere-Theta-weight}\\
	q^{(\alpha)}_{\lambda} &= \frac{\Gamma(\lambda+1)}
	{\alpha\,\Gamma^2(\alpha)\Gamma(\lambda+2\alpha)}.
\end{align}
The heat factor is
\begin{equation}
	e^{-\tau'\varLambda_{\lambda'}-\tau''\varLambda_{\lambda''}}
	=e^{\alpha^2\tau}
	e^{-\tau[(1-x)(n+r)^2+x(n-r)^2]}.
	\label{eq:sphere-Theta-gaussian}
\end{equation}

The full summand is invariant under $(n,r)\mapsto(-n,-r)$.
The two tails $n\ge\lambda/2+\alpha$ and
$n\leq-\lambda/2-\alpha$ therefore contribute equally after the
$r$-sum. Completing the $n$-sum to $\lambda/2+\mathbb Z$
introduces a factor $1/2$ and a finite subtraction over
$|n|<\lambda/2+\alpha$. At the added points
$n=\pm(\lambda/2+j)$, $1\leq j\leq\alpha-1$, the polynomial
weight vanishes pointwise. On the remaining interval
$|n|\leq\lambda/2$, the $n$- and $r$-ranges coincide.
The paired polynomial factors and the heat factor are invariant
under $n\leftrightarrow r$, while $n^2-r^2$ changes sign.
The sum over this finite square thus vanishes ans the spectral sum takes the form
\begin{align}
	\tilde{\varTheta}_\lambda(\tau',\tau'')
	= \frac{q^{(\alpha)}_{\lambda}}{2\Omega_{2\alpha+1}} \,e^{\alpha^2\tau}\!\! \sum_{r=-\lambda/2}^{\lambda/2} \sum_{n\in\lambda/2+\mathbb{Z}}
	(n^2-r^2)
	\prod_{j=1}^{\alpha-1}
	\Bigl[n^2-\Bigl(\frac{\lambda}{2}+j\Bigr)^{\!2\,}\Bigr]
	\Bigl[\Bigl(\frac{\lambda}{2}+j\Bigr)^{\!2\,}-r^2\Bigr] 
	e^{-\tau[(1-x)(n+r)^2+x(n-r)^2]}
\end{align}
where we separated the exponential $e^{\alpha^2\tau}$.

We introduce the operator
\begin{equation}
	\mathcal D
	=-\frac12(\partial_{\tau'}+\partial_{\tau''})
	=-\partial_\tau+\frac{1}{\tau}\bigl(x-\tfrac12\bigr)\partial_x
\end{equation}
satisfying the property
\begin{equation}
	\mathcal{D} \, e^{-\tau[(1-x)(n+r)^2+x(n-r)^2]} = (n^2+r^2) \, e^{-\tau[(1-x)(n+r)^2+x(n-r)^2]}.
\end{equation}
Thus the $n$-dependent weight in (\ref{eq:sphere-Theta-weight}) is generated by $\mathcal D-2r^2$ and the factors	$\mathcal D-r^2-(\lambda/2+j)^2$. Similar to the single spectral sum case, it is convenient to rewrite the result in a factorized form
\begin{align} \label{eq:Theta-pol-repr}
	\varTheta(\tau, \varLambda)	= e^{\alpha^2\tau} \!\! \sum_{r=-\lambda/2}^{\lambda/2} \int_0^1 dx \, Q^{(\alpha)}_{\lambda}(\mathcal{D}, r^2) \,  \vartheta_r(\tau, x)
\end{align}
where the polynomial $Q^{(\alpha)}_\lambda$ and the theta-like sum $\vartheta_r$ read
\begin{align}
	&Q^{(\alpha)}_{\lambda}(\mathcal{D}, r^2) = \frac{q^{(\alpha)}_{\lambda}}{2\Omega_{2\alpha+1}} (\mathcal{D}-2r^2)
	\prod_{j=1}^{\alpha-1}
	\Bigl[\mathcal{D}-r^2-\Bigl(\frac{\lambda}{2}+j\Bigr)^{\!2\,}\Bigr]
	\Bigl[\Bigl(\frac{\lambda}{2}+j\Bigr)^{\!2\,}-r^2\Bigr],\\
	&\vartheta_r(\tau, x) = \sum_{n\in\frac{\lambda}{2}+\mathbb{Z}} e^{-\tau[(1-x)(n+r)^2+x(n-r)^2]}.
\end{align}
The equality (\ref{eq:vartheta_L0}) is confirmed by the identifications
\begin{equation}
	Q^{(\alpha)}_{0}(-\partial_\tau, 0) = Q^{(\alpha)}(-\partial_\tau), \qquad
	\vartheta_r(\tau, 0) = \vartheta(\tau).
\end{equation}


\section{Effective action form factors} \label{sec:app_ea_ff}

\subsection*{Non-local form factors}
Let us now calculate
\begin{equation}
	\varPhi^{(2)}(\varLambda,\bar{P}) = \int_0^\infty d\tau \, \tau \, e^{-\tau \bar{P}} \varTheta(\tau, \varLambda)
\end{equation}
Substituting the representation (\ref{eq:Theta-pol-repr}) for $\varTheta$, we obtain
\begin{equation} \label{eq:varphi_pol_repr}
	\varPhi^{(2)}(\varLambda,\bar{P}) = \int_0^\infty d\tau \, \tau \, e^{-\tau M^2} \!\! \sum_{r=-\lambda/2}^{\lambda/2} \int_0^1 dx \, Q^{(\alpha)}_{\lambda}(\mathcal{D}, r^2) \,  \vartheta_r(\tau, x)
\end{equation}
where $M^2 = \bar{P} - \alpha^2$. We first take $M>0$. Where
necessary, the proper-time $\tau$-integrals are understood by Mellin
continuation, which justifies cancellation of the boundary arising in integration by parts in $s$.

We first calculate the auxiliary integrals
\begin{align}
	&\int_0^\infty d\tau \, \tau \, e^{-\tau M^2} \!\! \int_0^1 dx \,  \vartheta_r(\tau, x) =
	\frac{\pi}{2M} \frac{\coth{\pi M}}{M^2+r^2}, \qquad r\ne0, \label{eq:vphi_calc_aux_1} \\
	&\int_0^\infty d\tau  \, e^{-\tau M^2}  \vartheta_r(\tau, 0) = \frac{\pi}{M} \coth{\pi M}, \label{eq:vphi_calc_aux_2}
\end{align}
In (\ref{eq:vphi_calc_aux_1}), the $\tau$- and $x$-integrals give
the product of the two resolvent denominators. Partial fractions
reduce the resulting $n$-sum to the single resolvent sum in
(\ref{eq:vphi_calc_aux_2}), since both $n+r$ and $n-r$ run over
the integers.

To account for the insertion of $Q_\lambda^{(\alpha)}(\mathcal{D},r^2)$
in (\ref{eq:varphi_pol_repr}), we consider each monomial $\mathcal{D}^k$
separately. Repeated integration by parts in $x$ gives
\begin{equation}
	\int_0^1 dx \, \mathcal{D}^k \vartheta_r(\tau, x) = \frac1{\tau} (-\partial_\tau)^k \Bigl( \tau \int_0^1 dx \, \vartheta_r(\tau, x) \Bigr) + \frac1{\tau} \sum_{l = 0}^{k-1} (-\partial_\tau)^l \mathcal{D}^{k-l-1} \vartheta_r(\tau, x) \Bigr|_{x=0},
\end{equation}
where the sum over $l$ collects the boundary terms. The endpoint
values of $\mathcal{D}^{k-l-1}\vartheta_r$ are equal because
$\mathcal{D}$ preserves the symmetry under $x\leftrightarrow1-x$.
At $x=0$, pairing the modes $n+r$ and $-(n+r)$ gives
\begin{equation}
	\mathcal{D}^k \vartheta_r(\tau, x) \bigr|_{x=0} = \frac12 \sum_{\pm} \bigl(r^2  + (r \pm i \partial_\tau^{1/2})^2 \bigr)^k \, \vartheta_r(\tau, 0),
\end{equation}
where the sum over signs leaves only integer powers of
$\partial_\tau$. Integrating the recurrence with weight
$\tau e^{-\tau M^2}$ and using the Mellin prescription, we obtain
\begin{align}
	&\int_0^\infty d\tau \, \tau \, e^{-\tau M^2} \int_0^1 dx \, \mathcal{D}^k \vartheta_r(\tau, x) = (-M^2)^k \int_0^\infty d\tau \, \tau \, e^{-\tau M^2}  \int_0^1 dx \, \vartheta_r(\tau, x) \nonumber\\ &\hspace{8em} + \int_0^\infty d\tau \, e^{-\tau M^2} \frac12 \sum_{\pm} \sum_{l = 0}^{k-1} (-M^2)^l \bigl(r^2 + (r \pm i M)^2\bigr)^{k-l-1} \, \vartheta_r(\tau, 0),
\end{align}
where the proper-time integrations by parts replace
$\partial_\tau$ by $-M^2$. For $r\ne0$, we carry out the sum
over $l$ using
\begin{equation}
	\sum_{l=0}^{k-1} x^l y^{k-l-1} = \frac{y^k - x^k}{y - x},
\end{equation}
with $x=-M^2$ and $y=r^2+(r\pm iM)^2$. After inserting
(\ref{eq:vphi_calc_aux_1}) and (\ref{eq:vphi_calc_aux_2}), the terms
proportional to $(-M^2)^k$ cancel by
$\sum_\pm 1/[2r(r\pm iM)]=1/(r^2+M^2)$. This gives
\begin{align} \label{eq:vaphi_int_aux}
	&\int_0^\infty d\tau \, \tau \, e^{-\tau M^2} \!\! \int_0^1 dx \, \mathcal{D}^k \vartheta_r(\tau, x) = \frac{\pi}{2M} \coth(\pi M)  \sum_{\pm} \frac{(r^2 + (r \pm i M)^2)^k}{2 r (r \pm iM)}.
\end{align}
For $r=0$, the function $\vartheta_0(\tau,x)$ is independent of $x$,
so $\mathcal{D}$ reduces to $-\partial_\tau$. We replace the factor
of $\tau$ by $-\partial_{M^2}$ acting on the remaining integral.
Integration by parts then replaces $\mathcal{D}^k$ in that integral
by $(-M^2)^k$. Using (\ref{eq:vphi_calc_aux_2}), we obtain
\begin{align}
	&\int_0^\infty d\tau \, \tau \, e^{-\tau M^2} \!\! \int_0^1 dx \, \mathcal{D}^k \vartheta_0(\tau, x) \Bigr|_{x=0} = -\partial_{M^2} \Bigl(\frac{\pi}{M} \coth(\pi M) \, (-M^2)^k\Bigr)
\end{align}

Summing the monomials of $Q_\lambda^{(\alpha)}(\mathcal{D},r^2)$ gives
\begin{align}
	&\varPhi^{(2)}(\varLambda,\bar{P}) =
	-\delta_{\text{$\lambda$ even}} \partial_{M^2} \Bigl(\frac{\pi}{M} \coth(\pi M)  \, Q_\lambda^{(\alpha)}(-M^2, 0) \Bigr) \nonumber \\&\hspace{5em} + \frac{\pi}{2M} \coth(\pi M) \!\!\sum_{\substack{r=-\lambda/2\\r\ne0}}^{\lambda/2} \sum_{\pm} \frac{Q_\lambda^{(\alpha)}(r^2 +  (r \pm i M)^2, r^2)}{2r(r \pm i M)}
	\label{eq:varphi_finite_r_sum}
\end{align}
The quantity $Q_\lambda^{(\alpha)}(-M^2,-M^2)
=-Q_\lambda^{(\alpha)}(-M^2,0)$ defines the numerator of the
rational remainder. We separate it from the polynomial quotient as
\begin{align}
	&\sum_{\pm} \frac{Q_\lambda^{(\alpha)}(r^2 +  (r \pm i M)^2, r^2)}{2r(r \pm i M)} = -\frac{ Q^{(\alpha)}_\lambda(-M^2, 0)}{r^2+M^2} + \tilde{Q}^{(\alpha)}_\lambda(r^2, M^2), \\
	&\tilde{Q}^{(\alpha)}_\lambda(r^2, M^2) = \sum_{\pm} \frac{Q_\lambda^{(\alpha)}(r^2 +  (r \pm i M)^2, r^2) + Q^{(\alpha)}_\lambda(-M^2, 0)}{2r(r \pm i M)},
\end{align}
In the second line, the numerators vanish at the corresponding
points $r=\mp iM$, while the poles at $r=0$ cancel in the sum
over signs. The resulting quotient is an even polynomial in $r$,
of degree $2\alpha-3$ in $r^2$ for $\alpha\ge2$, and vanishes for
$\alpha=1$.

For even $\lambda$, we add and subtract the $r=0$ value of the
quotient and remainder so that both can be summed over the full
finite range. The quotient value is obtained by expanding at $r=0$
\begin{equation}
	\lim_{r\to 0} \tilde{Q}(r^2, M^2) = -2\partial_{M^2} Q^{(\alpha)}_\lambda(-M^2, 0) + \frac2{M^2} Q^{(\alpha)}_\lambda(-M^2, 0).
	\label{eq:varphi_quotient_at_zero}
\end{equation}
For the rational remainder, we complete the finite sum to the
infinite lattice and express the two subtracted tails through the
digamma function $\psi$
\begin{equation}
	S_\lambda(M^2) = \sum_{r=-\lambda/2}^{\lambda/2} \frac1{r^2 + M^2} = \frac{\pi}{M} \frac{\sinh(2\pi M)}{\cosh(2\pi M) - (-)^\lambda} - \frac1{iM} \bigl[\psi(\tfrac{\lambda}2 + 1 + iM) - \psi(\tfrac{\lambda}2 + 1 - iM)\bigr]
	\label{eq:varphi_remainder_sum}
\end{equation}
To sum the quotient, we expand $\tilde{Q}^{(\alpha)}_\lambda(r^2,M^2)$
in powers of $r^2$ and use the Bernoulli polynomial identity
\begin{equation}
	\sum_{r=-\lambda/2}^{\lambda/2} r^{2n} = \frac{2}{2n+1} B_{2n+1}(\tfrac{\lambda}2 + 1),
\end{equation}
for each monomial. We denote the resulting sum by
\begin{equation}
	\varSigma^{(\alpha)}_\lambda(M^2) = \sum_{r=-\lambda/2}^{\lambda/2} \tilde{Q}^{(\alpha)}_\lambda(r^2, M^2).
\end{equation}
For odd $\lambda$, the infinite-lattice term in
(\ref{eq:varphi_remainder_sum}) gives $\tanh(\pi M)$, which
multiplies the $\coth(\pi M)$ in (\ref{eq:varphi_finite_r_sum})
to give unity. For even $\lambda$, the corresponding product is
$\coth^2(\pi M)$. Combining the subtraction of the added $r=0$
values with the first term of (\ref{eq:varphi_finite_r_sum}),
using (\ref{eq:varphi_quotient_at_zero}), cancels the derivatives of
$Q_\lambda^{(\alpha)}(-M^2,0)$ and subtracts
$1/\sinh^2(\pi M)$ from this factor. Thus the infinite-lattice
contribution gives the same term for both parities. Including the
quotient sum and the digamma tail, we obtain
\begin{align}
	&\varPhi^{(2)}_\lambda(\varLambda, M^2+\alpha^2) = -\frac{\pi^2}{2M^2} Q^{(\alpha)}_\lambda(-M^2, 0) \nonumber\\& \hspace{3em} + \frac{\pi}{2M} \coth(\pi M) \Bigl[ \varSigma^{(\alpha)}_\lambda(M^2) - \frac{i}{M} Q^{(\alpha)}_\lambda(-M^2, 0) \bigl[ \psi(\tfrac{\lambda}2 + 1 + iM) - \psi(\tfrac{\lambda}2 + 1 - iM) \bigr] \Bigr].
\end{align}

\subsection*{Local sums}
Next, let us calculate
\begin{equation} \label{eq:phi_1_int}
	\phi^{(1)}(\bar{P}) = \int_0^\infty d\tau \, e^{-\tau\bar{P}} \theta(\tau) = \int_0^\infty d\tau \, e^{-\tau M^2} Q^{(\alpha)}(-\partial_\tau) \,  \vartheta(\tau)
\end{equation}
where we used the factorized representation (\ref{eq:theta_factor}). Integrating by parts in $\tau$, we immediately obtain
\begin{equation}  \label{eq:rho_0_pre}
	\phi^{(1)}(\bar{P}) = 
	Q^{(\alpha)}(-M^2) \int_0^\infty d\tau \, e^{-\tau M^2}  \,  \vartheta(\tau).
\end{equation}
Observing that $\vartheta(\tau) = \vartheta_0(\tau, 0)$, one reduces the integral to the known one (\ref{eq:vphi_calc_aux_2}), namely
\begin{equation} 
	\phi^{(1)}(\bar{P}) = 
	\frac{\pi}{M} \coth(\pi M) \, Q^{(\alpha)}(-M^2).
\end{equation}

To obtain the expression $\phi^{(0)}$, we should decrease the power of $\tau$ in the integrand in (\ref{eq:phi_1_int}). For this aim we set $M = m$ and integrate both sides of (\ref{eq:rho_0_pre}) with the weight $\int_M^{\infty} dm^2$, that yields
\begin{equation}
	\phi^{(0)}(\bar{P}) = \int_0^\infty \frac{d\tau}{\tau} \, e^{-\tau\bar{P}} \theta(\tau) = 2\pi \int_M^\infty dm \, \coth(\pi m) \, Q^{(\alpha)}(-m^2).
\end{equation}
The integral is divergent and should be treated in the sense of extraction of its finite part. For this purpose, we use the fact that $\int_0^\infty dm \, m^{\beta}$ vanishes for all values of $\beta$ within zeta regularization. Extending the range of integration in the decomposition $\coth(\pi m) = 2/(e^{2\pi m} - 1) + 1$ for the constant term part and subtracting the finite remainder, we get the manifestly convergent representation
\begin{equation}
	\phi^{(0)}(\bar{P})  = -2\pi \int_0^M dm \,  Q^{(\alpha)}(-m^2) + 4\pi \int_M^\infty dm \, \frac{ Q^{(\alpha)}(-m^2)}{e^{2\pi m} - 1}.
\end{equation}
To evaluate the integrals explicitly, we expand the polynomial $Q^{(\alpha)}(-M^2)$ as
\begin{equation}
	Q^{(\alpha)}(-m^2) = \sum_{k=0}^{2\alpha} \frac{(m-M)^k}{k!} \partial_M^k Q^{(\alpha)}(-M^2).
\end{equation}
Substitution to the integral representation yields 
\begin{equation}
	\phi^{(0)}(\bar{P}) = 2\pi\sum_{k=0}^{2\alpha} \frac{1}{k!} \biggl[ - \int_0^M dm \,  (m-M)^k + 2 \int_M^\infty dm \, \frac{ (m-M)^k }{e^{2\pi m} - 1} \biggr] \,  \partial_M^k Q^{(\alpha)}(-M^2).
\end{equation}
Finally using the integral representation of the polylogarithm
\begin{equation}
	\Li_{s}(e^{-\mu}) = \frac1{\Gamma(s)}\int_0^\infty du\,  \frac{u^{s-1}}{e^{u+\mu}-1},
\end{equation}
and taking elementary integral for the in the polynomial part, we get the answer
\begin{equation}
	\phi^{(0)}(\bar{P}) =
	2\pi\sum_{k=0}^{2\alpha} \biggl[ (-)^{k+1} \frac{M^{k+1}}{(k+1)!} + \frac{2}{(2\pi)^{k+1}} \Li_{k+1}(e^{-2\pi M}) \biggr] \,  \partial_M^k Q^{(\alpha)}(-M^2).
\end{equation}

\subsection*{Conformal case}
In the conformal case, corresponding to $\bar{P} \equiv \bar{P}^{\mathrm{c}} = \alpha^2 - 1/4$ the mass parameter becomes imaginary, namely $M = \pm i / 2$. The answers for $\phi^{(0)}$, $\phi^{(1)}$, $\varPhi^{(2)}$ are even in $M$, so that their values do not depend on the choice of sign. The 
\begin{equation}
	\phi^{(0)}(\bar{P}^{\mathrm{c}}) = 4\pi \sum_{k=0}^{\alpha} \frac{\Li_{2k+1}(-1)}{(2\pi)^{2k+1}} \partial_{M}^{2k} Q^{(\alpha)}(M^2)\Bigr|_{M=\pm i/2},
\end{equation}
where polylogarithm can be rewritten via Riemann zeta function as $\Li_{2k+1}(-1) = -(1-2^{-2k})\zeta(2k+1)$.

Moreover, $\coth(\pi M)$ has a zero at these values of $M$. For this reason $\phi^{(1)}$ vanishes identically
\begin{equation}
	\phi^{(1)}(\bar{P}^{\mathrm{c}}) = 0
\end{equation}
whereas the only non-vanishing contribution to $\varPhi^{(2)}$ comes from $r = 0$ for even $\lambda$ and $r = \pm 1/2$ for odd $\lambda$. In both cases the result is the same
\begin{equation}
	\varPhi^{(2)}(\varLambda,\bar{P}^{\mathrm{c}}) = 2\pi^2 Q_\lambda^{(\alpha)}(\tfrac14,0) = -\pi^2 \sum_{r=\pm1/2} Q_\lambda^{(\alpha)}(\tfrac14,\tfrac14).
\end{equation}
Expressing the result in terms of $\varLambda = \lambda(\lambda+2\alpha)$, we get
\begin{equation}
	\varPhi^{(2)}(\varLambda,\bar{P}^{\mathrm{c}}) = \frac18  \frac{(-)^{\alpha-1}}{(16\pi)^{\alpha-1}}
	\frac{1}{(\alpha-1)!} \frac{1}{\sqrt{\varLambda+\alpha^2}} \prod_{k=0}^{\alpha-2} (\varLambda+\alpha^2 - k^2).
\end{equation}

	\bibliography{main}

\end{document}